%% file: main.tex
\RequirePackage{fix-cm}
\PassOptionsToPackage{hyphens}{url}
\PassOptionsToPackage{nohints}{minitoc}
\documentclass[]{valhalla}
\input{math_commands.tex}

\input{styles/epibench_macros.tex}
\input{commands.tex}
\input{styles/cloze_macros.tex}

\paperlogo{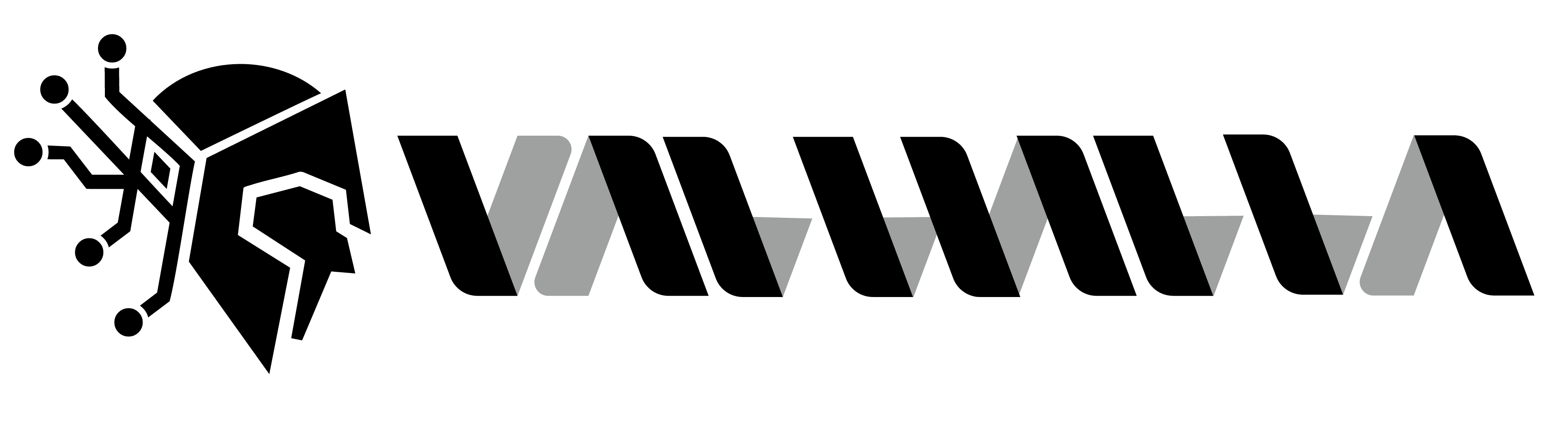}
\papertagline{OFold: Scaling and Balancing Biomolecular Structure Prediction with Geometric MoE}

\title{OFold: Scaling and Balancing Biomolecular Structure Prediction with Geometric MoE}

\author{Valhalla Technology}

\abstract{%
Unified biomolecular structure prediction faces a fundamental challenge: improving accuracy across diverse molecular modalities without sacrificing performance on others.
Biomolecules share fundamental physicochemical interactions at the atomic scale, yet exhibit distinct structural and conformational characteristics at larger scales.
Here, we introduce \ofold{}, a geometric Mixture-of-Experts (MoE) framework for unified biomolecular structure prediction.
At its core, OFormer integrates shared and dynamically routed experts across atomic, token, and pairwise representations, scaling model capacity to $2.5\text{B}$ parameters while activating only $536\text{M}$ parameters per position.
\ofoldhigh{} outperforms all competing methods across all four evaluated interaction categories on both FoldBench and OpenBench under clash-penalized Oracle evaluation.
\ofold{} further achieves state-of-the-art performance on protein--macrocycle complexes and extends to emerging therapeutic modalities, including peptide--drug conjugates, peptide--oligonucleotide conjugates, macrocyclic molecular glues, and macrocyclic PROTACs.
Remarkably, expert specialization emerges at multiple levels of molecular organization, from molecular modalities to local chemical environments and individual functional groups, suggesting that geometric MoE can capture increasingly fine-grained distinctions in molecular structure.
Together, these findings highlight the potential of geometric MoE architectures, exemplified by \ofold{}, for scaling and balancing unified biomolecular structure prediction.%
}

\checkdata[Code]{\url{https://github.com/OTeam-AI4S/OFold}}

\begin{document}
\maketitle

\input{sections/00_preface.tex}

\linespread{1.05}\selectfont

\input{sections/01_introduction.tex}
\input{sections/02_architecture.tex}
\input{sections/03_infrastructure.tex}
\input{sections/04_training.tex}
\input{sections/06_evaluation.tex}
\input{sections/07_conclusion.tex}

\linespread{1.0}\selectfont

\bibliographystyle{unsrtnat}
\bibliography{references}

\clearpage
\hypersetup{bookmarksdepth=3}
\appendix
\EpibenchAppendixHeadingSpacing
\input{appendix/00_preface.tex}
\input{appendix/01_oops_catalog.tex}

\input{appendix/02_foldbench_protocol.tex}
\input{appendix/04_emerging_modalities.tex}

\end{document}

%% file: math_commands.tex
\usepackage{amsmath,amsfonts,bm}

\def\eqref#1{equation~\ref{#1}}

\def\1{\bm{1}}

\DeclareMathAlphabet{\mathsfit}{\encodingdefault}{\sfdefault}{m}{sl}
\SetMathAlphabet{\mathsfit}{bold}{\encodingdefault}{\sfdefault}{bx}{n}



%% file: styles/epibench_macros.tex
\usepackage{iftex}
\unless\ifdefined\iflatexml
  \IfFileExists{latexml.sty}{\usepackage{latexml}}{\expandafter\newif\csname iflatexml\endcsname\latexmlfalse}
\fi
\usepackage{url}
\usepackage{booktabs}
\usepackage{graphicx}
\usepackage{float}
\usepackage{xcolor}
\usepackage{colortbl}
\usepackage{makecell}
\usepackage{pifont}
\usepackage{wrapfig}
\usepackage{hyperref}
\iflatexml\else
\makeatletter
\def\UrlBigBreaks{\do@url@hyp}

\makeatother
\apptocmd{\thebibliography}{\setlength{\emergencystretch}{1.2em}}{}{}
\fi
\usepackage{array}
\usepackage{multirow}
\usepackage{amsmath}
\usepackage{amssymb}
\usepackage{amsfonts}
\usepackage{nicefrac}
\usepackage{microtype}
\usepackage{longtable}
\usepackage{enumitem}
\usepackage{subcaption}
\usepackage{cleveref}
\usepackage[toc,page,header]{appendix}
\usepackage{minitoc}
\usepackage{tcolorbox}
\tcbuselibrary{most}

\makeatletter
\newcommand{\EpibenchAppendixHeadingSpacing}{%
\iflatexml\else
    \renewcommand{\section}{\@startsection{section}{1}{\z@}{-0.8ex plus -0.2ex minus -.1ex}{0.25ex plus .08ex}{\large\sffamily\bfseries\color{valhallaprimary}\raggedright}}%
    \renewcommand{\subsection}{\@startsection{subsection}{2}{\z@}{-0.55ex plus -0.16ex minus -.08ex}{0.16ex plus .05ex}{\normalsize\sffamily\bfseries\color{valhallaprimary}\raggedright}}%
    \renewcommand{\subsubsection}{\@startsection{subsubsection}{3}{\z@}{-0.18ex plus -0.06ex minus -.04ex}{0.05ex plus .02ex}{\normalsize\sffamily\bfseries\color{valhallaprimary}\raggedright}}%
\fi
}
\newcommand{\EpibenchNeedspace}[1]{%
    \par\begingroup
    \dimen@=#1\relax
    \dimen@ii=\pagegoal
    \advance\dimen@ii by -\pagetotal
    \ifdim\dimen@>\dimen@ii
        \pagebreak
    \fi
    \endgroup
}
\makeatother

\newcounter{epialgorithm}

\definecolor{ReasoningBand}{HTML}{F1EAFE}
\definecolor{NonreasoningBand}{HTML}{F7F3EE}
\newsavebox{\exampleboxcontent}
\newsavebox{\systempromptboxcontent}
\newsavebox{\caseboxcontent}
\newlength{\exampleboxwidth}
\newlength{\systempromptboxwidth}
\newlength{\caseboxwidth}

\iflatexml
  \usepackage[numbers,sort&compress]{natbib}
  \usepackage{bm}
  \definecolor{valhallaprimary}{HTML}{3730A3}
  \definecolor{valhallasecondary}{HTML}{4338CA}
  \definecolor{valhallaaccent}{HTML}{0891B2}
  \definecolor{valhallabg}{HTML}{3730A3}
  \providecommand{\valhallaprimarytext}[1]{\textbf{#1}}
  \providecommand{\sectionfont}{}
  \providecommand{\subsectionfont}{}
  \providecommand{\paperlogo}[1]{}
  \providecommand{\papertagline}[1]{}
  \providecommand{\FloatBarrier}{}
  \makeatletter
  \newcommand{\@latexmlcheckdata}{}
  \providecommand{\checkdata}[2][]{\g@addto@macro\@latexmlcheckdata{\par\medskip\noindent\textbf{#1:} #2\par}}

  \let\valhalla@orig@maketitle\maketitle
  \renewcommand{\maketitle}{\valhalla@orig@maketitle\@latexmlcheckdata}
  \makeatother
  \newcommand{\ValhallaRowHighlight}{\rowcolor{RowHighlight}}
  \newcommand{\ValhallaTableContinue}[1]{\par\medskip}
\else
  \newcommand{\ValhallaRowHighlight}{\rowcolor{RowHighlight}[0pt][0pt]}
  \newcommand{\ValhallaTableContinue}[1]{%
    \end{table}

    \begin{table}[htb]
        \ContinuedFloat
        \centering
        \caption{#1}%
        \footnotesize
        \setlength{\tabcolsep}{0pt}%
  }
\fi

%% file: commands.tex
\DeclareRobustCommand{\ofold}{\textsc{OFold}}
\DeclareRobustCommand{\ofoldmedium}{\textsc{OFold}-Medium}
\DeclareRobustCommand{\ofoldhigh}{\textsc{OFold}-High}
\DeclareRobustCommand{\ofoldhighconstraint}{\textsc{OFold}-High-Constraint}

\DeclareRobustCommand{\oops}{\textsc{OOps}}

\DeclareRobustCommand{\cueq}{cuEquivariance}
\DeclareRobustCommand{\fpf}{FlashPairformer}
\DeclareRobustCommand{\edr}{\textsc{EDR}}
\DeclareRobustCommand{\adr}{\textsc{ADR}}
\DeclareRobustCommand{\angstrom}{\text{\normalfont\rmfamily\AA}}

\renewcommand{\eqref}[1]{(\ref{#1})}

\newcommand{\RR}{\mathbb{R}}
\newcommand{\EE}{\mathbb{E}}
\newcommand{\Oo}{\mathcal{O}}

\newcommand{\Vv}{\mathcal{V}}

%% file: styles/cloze_macros.tex
\definecolor{ClozeAnchorBg}{HTML}{FAF5E8}
\definecolor{ClozeAnchorFg}{HTML}{6E5D38}
\definecolor{ClozeTbdBg}{HTML}{F3EFFA}
\definecolor{ClozeTbdFg}{HTML}{3730A3}
\definecolor{ClozeFinalBg}{HTML}{EAF7F6}
\definecolor{ClozeFinalFg}{HTML}{115E59}
\definecolor{OfoldPrimary}{HTML}{32006E}
\definecolor{RowHighlight}{HTML}{F4F3FF}

\newif\ifclozedraft
\newcommand{\clozedraftmode}{\clozedrafttrue}

\clozedrafttrue

\makeatletter
\newcommand{\DefClozeSlot}[4]{%
  \expandafter\gdef\csname cloze@val@#1\endcsname{#3}%
  \expandafter\gdef\csname cloze@tag@#1\endcsname{#2}%
  \expandafter\gdef\csname cloze@st@#1\endcsname{#4}%
}

\DeclareRobustCommand{\ClozeProseRender}[3]{%
  \ifclozedraft
    \begingroup
    \setlength{\fboxsep}{1.2pt}%
    \edef\clozest{#3}%
    \def\clozetbdstr{TBD}%
    \ifx\clozest\clozetbdstr
      \colorbox{ClozeTbdBg}{\textcolor{ClozeTbdFg}{\texttt{[TBD:\,#2]}}}%
    \else
      #1%
    \fi
    \endgroup
  \else
    #1%
  \fi
}

\DeclareRobustCommand{\ClozeTableRender}[3]{%
  \ifclozedraft
    \begingroup
    \setlength{\fboxsep}{1.1pt}%
    \edef\clozest{#3}%
    \def\clozetbdstr{TBD}%
    \ifx\clozest\clozetbdstr
      \colorbox{ClozeTbdBg}{\textcolor{ClozeTbdFg}{\texttt{TBD}}}%
    \else
      \textbf{#1}%
    \fi
    \endgroup
  \else
    \textbf{#1}%
  \fi
}

\DeclareRobustCommand{\cloze}[1]{%
  \@ifundefined{cloze@val@#1}{%
    \colorbox{red!15}{\textcolor{red!80!black}{\texttt{MISSING:\detokenize{#1}}}}%
  }{%
    \expandafter\let\expandafter\clozecurval\csname cloze@val@#1\endcsname
    \expandafter\let\expandafter\clozecurtag\csname cloze@tag@#1\endcsname
    \expandafter\let\expandafter\clozecurst\csname cloze@st@#1\endcsname
    \ClozeProseRender{\clozecurval}{\clozecurtag}{\clozecurst}%
  }%
}

\DeclareRobustCommand{\clozetab}[1]{%
  \@ifundefined{cloze@val@#1}{%
    \colorbox{red!15}{\textcolor{red!80!black}{\texttt{ERR}}}%
  }{%
    \expandafter\let\expandafter\clozecurval\csname cloze@val@#1\endcsname
    \expandafter\let\expandafter\clozecurtag\csname cloze@tag@#1\endcsname
    \expandafter\let\expandafter\clozecurst\csname cloze@st@#1\endcsname
    \ClozeTableRender{\clozecurval}{\clozecurtag}{\clozecurst}%
  }%
}

\DeclareRobustCommand{\clozeraw}[1]{%
  \@ifundefined{cloze@val@#1}{TBD}{\csname cloze@val@#1\endcsname}%
}
\makeatother

\iflatexml\else
\DeclareFontShape{T1}{valhallasans}{b}{n}{<-> s * [1] valhalla/valhallasans}{}
\DeclareFontShape{T1}{valhallasans}{bx}{n}{<-> s * [1] valhalla/valhallasans}{}
\DeclareFontShape{T1}{valhallasans}{m}{sc}{<-> s * [1] valhalla/valhallasans}{}
\DeclareFontShape{T1}{valhallasans}{b}{sc}{<-> s * [1] valhalla/valhallasans}{}
\DeclareFontShape{T1}{valhallasans}{bx}{sc}{<-> s * [1] valhalla/valhallasans}{}
\DeclareTextFontCommand{\texttt}{\normalfont\ttfamily}
\clearcaptionsetup*{sub}
\fi
\iflatexml\else
\titleformat*{\section}{\sectionfont\sffamily\bfseries\color{valhallaprimary}\raggedright}
\titleformat*{\subsection}{\subsectionfont\sffamily\bfseries\color{valhallaprimary}\raggedright}
\titleformat*{\subsubsection}{\normalsize\sffamily\bfseries\color{valhallaprimary}\raggedright}
\fi

\input{styles/cloze_values.tex}

%% file: styles/cloze_values.tex
\clozedraftmode

\DefClozeSlot{AUTHORS_LIST}{AUTHORS\_LIST}{OFold Contributors}{ANCHOR}
\DefClozeSlot{CORRESPONDENCE_EMAIL}{CORRESPONDENCE\_EMAIL}{correspondence@allodesign.ai}{ANCHOR}
\DefClozeSlot{RPDB_AB_MED}{RPDB\_AB\_MED}{TBD}{TBD}
\DefClozeSlot{PB210_BEST_MED}{PB210\_BEST\_MED}{TBD}{TBD}
\DefClozeSlot{FB_BEST_MED_PP}{FB\_BEST\_MED\_PP}{78.55\%}{FINAL}
\DefClozeSlot{FULL_STEP_RESTORED_MUON}{FULL\_STEP\_RESTORED\_MUON}{TBD}{TBD}
\DefClozeSlot{NCU_DRAM_TRAFFIC_TABLE}{NCU\_DRAM\_TRAFFIC\_TABLE}{TBD}{TBD}
\DefClozeSlot{OP_BENCH_TRIMUL_ATTN}{OP\_BENCH\_TRIMUL\_ATTN}{TBD}{TBD}
\DefClozeSlot{OP_BENCH_MOE_SM80_SM90}{OP\_BENCH\_MOE\_SM80\_SM90}{TBD}{TBD}
\DefClozeSlot{DIFF_PRECISION_ABLATION}{DIFF\_PRECISION\_ABLATION}{TBD}{TBD}
\DefClozeSlot{DIFF_SIGMA_ULP_SWEEP}{DIFF\_SIGMA\_ULP\_SWEEP}{TBD}{TBD}
\DefClozeSlot{DIFF_TRAJ_PARETO}{DIFF\_TRAJ\_PARETO}{TBD}{TBD}
\DefClozeSlot{DIFF_VJP_ORACLE_AUDIT}{DIFF\_VJP\_ORACLE\_AUDIT}{TBD}{TBD}
\DefClozeSlot{NCU_L2_CLIFF_SWEEP}{NCU\_L2\_CLIFF\_SWEEP}{TBD}{TBD}
\DefClozeSlot{NCU_ROOFLINE_PIPE_ABLATION}{NCU\_ROOFLINE\_PIPE\_ABLATION}{TBD}{TBD}
\DefClozeSlot{NCU_IRREGULAR_TAIL_BENCH}{NCU\_IRREGULAR\_TAIL\_BENCH}{TBD}{TBD}
\DefClozeSlot{ADR_CALIB_SNAPSHOT}{ADR\_CALIB\_SNAPSHOT}{TBD}{TBD}
\DefClozeSlot{ROUTER_UTIL_SUMMARY}{ROUTER\_UTIL\_SUMMARY}{TBD}{TBD}
\DefClozeSlot{FB_TOP1_MED_PP}{FB\_TOP1\_MED\_PP}{68.00\%}{FINAL}
\DefClozeSlot{PB210_PBVALID_MED}{PB210\_PBVALID\_MED}{TBD}{TBD}
\DefClozeSlot{PREC_PROD_LDDT}{PREC\_PROD\_LDDT}{TBD}{TBD}
\DefClozeSlot{PREC_PROD_DOCKQ}{PREC\_PROD\_DOCKQ}{TBD}{TBD}
\DefClozeSlot{PREC_PROD_BOND}{PREC\_PROD\_BOND}{TBD}{TBD}
\DefClozeSlot{PREC_PROD_CHIRAL}{PREC\_PROD\_CHIRAL}{TBD}{TBD}
\DefClozeSlot{PREC_PROD_CLASH}{PREC\_PROD\_CLASH}{TBD}{TBD}
\DefClozeSlot{PREC_FP32_LDDT}{PREC\_FP32\_LDDT}{TBD}{TBD}
\DefClozeSlot{PREC_FP32_DOCKQ}{PREC\_FP32\_DOCKQ}{TBD}{TBD}
\DefClozeSlot{PREC_FP32_BOND}{PREC\_FP32\_BOND}{TBD}{TBD}
\DefClozeSlot{PREC_FP32_CHIRAL}{PREC\_FP32\_CHIRAL}{TBD}{TBD}
\DefClozeSlot{PREC_FP32_CLASH}{PREC\_FP32\_CLASH}{TBD}{TBD}
\DefClozeSlot{PREC_FP32_SPD}{PREC\_FP32\_SPD}{TBD}{TBD}
\DefClozeSlot{PREC_TF32_LDDT}{PREC\_TF32\_LDDT}{TBD}{TBD}
\DefClozeSlot{PREC_TF32_DOCKQ}{PREC\_TF32\_DOCKQ}{TBD}{TBD}
\DefClozeSlot{PREC_TF32_BOND}{PREC\_TF32\_BOND}{TBD}{TBD}
\DefClozeSlot{PREC_TF32_CHIRAL}{PREC\_TF32\_CHIRAL}{TBD}{TBD}
\DefClozeSlot{PREC_TF32_CLASH}{PREC\_TF32\_CLASH}{TBD}{TBD}
\DefClozeSlot{PREC_TF32_SPD}{PREC\_TF32\_SPD}{TBD}{TBD}
\DefClozeSlot{PREC_TCBF16_LDDT}{PREC\_TCBF16\_LDDT}{TBD}{TBD}
\DefClozeSlot{PREC_TCBF16_DOCKQ}{PREC\_TCBF16\_DOCKQ}{TBD}{TBD}
\DefClozeSlot{PREC_TCBF16_BOND}{PREC\_TCBF16\_BOND}{TBD}{TBD}
\DefClozeSlot{PREC_TCBF16_CHIRAL}{PREC\_TCBF16\_CHIRAL}{TBD}{TBD}
\DefClozeSlot{PREC_TCBF16_CLASH}{PREC\_TCBF16\_CLASH}{TBD}{TBD}
\DefClozeSlot{PREC_TCBF16_SPD}{PREC\_TCBF16\_SPD}{TBD}{TBD}
\DefClozeSlot{PREC_AWBF16_LDDT}{PREC\_AWBF16\_LDDT}{TBD}{TBD}
\DefClozeSlot{PREC_AWBF16_DOCKQ}{PREC\_AWBF16\_DOCKQ}{TBD}{TBD}
\DefClozeSlot{PREC_AWBF16_BOND}{PREC\_AWBF16\_BOND}{TBD}{TBD}
\DefClozeSlot{PREC_AWBF16_CHIRAL}{PREC\_AWBF16\_CHIRAL}{TBD}{TBD}
\DefClozeSlot{PREC_AWBF16_CLASH}{PREC\_AWBF16\_CLASH}{TBD}{TBD}
\DefClozeSlot{PREC_AWBF16_SPD}{PREC\_AWBF16\_SPD}{TBD}{TBD}
\DefClozeSlot{PREC_FP16_LDDT}{PREC\_FP16\_LDDT}{TBD}{TBD}
\DefClozeSlot{PREC_FP16_DOCKQ}{PREC\_FP16\_DOCKQ}{TBD}{TBD}
\DefClozeSlot{PREC_FP16_BOND}{PREC\_FP16\_BOND}{TBD}{TBD}
\DefClozeSlot{PREC_FP16_CHIRAL}{PREC\_FP16\_CHIRAL}{TBD}{TBD}
\DefClozeSlot{PREC_FP16_CLASH}{PREC\_FP16\_CLASH}{TBD}{TBD}
\DefClozeSlot{PREC_FP16_SPD}{PREC\_FP16\_SPD}{TBD}{TBD}
\DefClozeSlot{PREC_STEP_LDDT}{PREC\_STEP\_LDDT}{TBD}{TBD}
\DefClozeSlot{PREC_STEP_DOCKQ}{PREC\_STEP\_DOCKQ}{TBD}{TBD}
\DefClozeSlot{PREC_STEP_BOND}{PREC\_STEP\_BOND}{TBD}{TBD}
\DefClozeSlot{PREC_STEP_CHIRAL}{PREC\_STEP\_CHIRAL}{TBD}{TBD}
\DefClozeSlot{PREC_STEP_CLASH}{PREC\_STEP\_CLASH}{TBD}{TBD}
\DefClozeSlot{PREC_STEP_SPD}{PREC\_STEP\_SPD}{TBD}{TBD}
\DefClozeSlot{FB_TOP1_AF3_PP}{FB\_TOP1\_AF3\_PP}{69.82\%}{FINAL}
\DefClozeSlot{FB_TOP1_AF3_AB}{FB\_TOP1\_AF3\_AB}{46.54\%}{FINAL}
\DefClozeSlot{FB_TOP1_AF3_PDNA}{FB\_TOP1\_AF3\_PDNA}{59.82\%}{FINAL}
\DefClozeSlot{FB_TOP1_AF3_PRNA}{FB\_TOP1\_AF3\_PRNA}{36.76\%}{FINAL}
\DefClozeSlot{FB_TOP1_AF3_PPEP}{FB\_TOP1\_AF3\_PPEP}{78.00\%}{FINAL}
\DefClozeSlot{FB_TOP1_ODDE_PP}{FB\_TOP1\_ODDE\_PP}{70.91\%}{FINAL}
\DefClozeSlot{FB_TOP1_ODDE_AB}{FB\_TOP1\_ODDE\_AB}{59.12\%}{FINAL}
\DefClozeSlot{FB_TOP1_ODDE_PDNA}{FB\_TOP1\_ODDE\_PDNA}{33.74\%}{FINAL}
\DefClozeSlot{FB_TOP1_ODDE_PRNA}{FB\_TOP1\_ODDE\_PRNA}{16.18\%}{FINAL}
\DefClozeSlot{FB_TOP1_ODDE_PPEP}{FB\_TOP1\_ODDE\_PPEP}{68.00\%}{FINAL}
\DefClozeSlot{FB_TOP1_PX_PP}{FB\_TOP1\_PX\_PP}{66.18\%}{FINAL}
\DefClozeSlot{FB_TOP1_PX_AB}{FB\_TOP1\_PX\_AB}{38.36\%}{FINAL}
\DefClozeSlot{FB_TOP1_PX_PDNA}{FB\_TOP1\_PX\_PDNA}{60.74\%}{FINAL}
\DefClozeSlot{FB_TOP1_PX_PRNA}{FB\_TOP1\_PX\_PRNA}{32.35\%}{FINAL}
\DefClozeSlot{FB_TOP1_PX_PPEP}{FB\_TOP1\_PX\_PPEP}{72.00\%}{FINAL}
\DefClozeSlot{FB_TOP1_MOL1_PP}{FB\_TOP1\_MOL1\_PP}{70.91\%}{FINAL}
\DefClozeSlot{FB_TOP1_MOL1_AB}{FB\_TOP1\_MOL1\_AB}{66.04\%}{FINAL}
\DefClozeSlot{FB_TOP1_MOL1_PDNA}{FB\_TOP1\_MOL1\_PDNA}{64.42\%}{FINAL}
\DefClozeSlot{FB_TOP1_MOL1_PRNA}{FB\_TOP1\_MOL1\_PRNA}{39.71\%}{FINAL}
\DefClozeSlot{FB_TOP1_MOL1_PPEP}{FB\_TOP1\_MOL1\_PPEP}{74.00\%}{FINAL}
\DefClozeSlot{FB_TOP1_MED_AB}{FB\_TOP1\_MED\_AB}{29.56\%}{FINAL}
\DefClozeSlot{FB_TOP1_MED_PDNA}{FB\_TOP1\_MED\_PDNA}{69.02\%}{FINAL}
\DefClozeSlot{FB_TOP1_MED_PRNA}{FB\_TOP1\_MED\_PRNA}{32.35\%}{FINAL}
\DefClozeSlot{FB_TOP1_MED_PPEP}{FB\_TOP1\_MED\_PPEP}{70.00\%}{FINAL}
\DefClozeSlot{FB_TOP1_MED_PLIG}{FB\_TOP1\_MED\_PLIG}{59.39\%}{FINAL}
\DefClozeSlot{FB_BEST_MED_AB}{FB\_BEST\_MED\_AB}{52.83\%}{FINAL}
\DefClozeSlot{FB_BEST_MED_PDNA}{FB\_BEST\_MED\_PDNA}{80.06\%}{FINAL}
\DefClozeSlot{FB_BEST_MED_PRNA}{FB\_BEST\_MED\_PRNA}{69.12\%}{FINAL}
\DefClozeSlot{FB_BEST_MED_PPEP}{FB\_BEST\_MED\_PPEP}{94.00\%}{FINAL}
\DefClozeSlot{FB_BEST_MED_PLIG}{FB\_BEST\_MED\_PLIG}{72.74\%}{FINAL}
\DefClozeSlot{RPDB_LOSS_MED}{RPDB\_LOSS\_MED}{TBD}{TBD}
\DefClozeSlot{RPDB_LOSS_DELTA}{RPDB\_LOSS\_DELTA}{TBD}{TBD}
\DefClozeSlot{RPDB_AB_DELTA}{RPDB\_AB\_DELTA}{TBD}{TBD}
\DefClozeSlot{RPDB_PDNA_MED}{RPDB\_PDNA\_MED}{TBD}{TBD}
\DefClozeSlot{RPDB_PDNA_DELTA}{RPDB\_PDNA\_DELTA}{TBD}{TBD}
\DefClozeSlot{RPDB_PLIG_MED}{RPDB\_PLIG\_MED}{TBD}{TBD}
\DefClozeSlot{RPDB_PLIG_DELTA}{RPDB\_PLIG\_DELTA}{TBD}{TBD}
\DefClozeSlot{RPDB_PP_MED}{RPDB\_PP\_MED}{TBD}{TBD}
\DefClozeSlot{RPDB_PP_DELTA}{RPDB\_PP\_DELTA}{TBD}{TBD}
\DefClozeSlot{RPDB_PRNA_MED}{RPDB\_PRNA\_MED}{TBD}{TBD}
\DefClozeSlot{RPDB_PRNA_DELTA}{RPDB\_PRNA\_DELTA}{TBD}{TBD}
\DefClozeSlot{RPDB_MONO_MED}{RPDB\_MONO\_MED}{TBD}{TBD}
\DefClozeSlot{RPDB_MONO_DELTA}{RPDB\_MONO\_DELTA}{TBD}{TBD}
\DefClozeSlot{PB210_BEST_DELTA}{PB210\_BEST\_DELTA}{TBD}{TBD}
\DefClozeSlot{PB210_MEAN_MED}{PB210\_MEAN\_MED}{TBD}{TBD}
\DefClozeSlot{PB210_MEAN_DELTA}{PB210\_MEAN\_DELTA}{TBD}{TBD}
\DefClozeSlot{PB210_CPLX_MED}{PB210\_CPLX\_MED}{TBD}{TBD}
\DefClozeSlot{PB210_CPLX_DELTA}{PB210\_CPLX\_DELTA}{TBD}{TBD}
\DefClozeSlot{PB210_LIG_MED}{PB210\_LIG\_MED}{TBD}{TBD}
\DefClozeSlot{PB210_LIG_DELTA}{PB210\_LIG\_DELTA}{TBD}{TBD}
\DefClozeSlot{PB210_PBVALID_DELTA}{PB210\_PBVALID\_DELTA}{TBD}{TBD}
\DefClozeSlot{ADR_PT_Q_PMONO}{ADR\_PT\_Q\_PMONO}{TBD}{TBD}
\DefClozeSlot{ADR_PT_A_PMONO}{ADR\_PT\_A\_PMONO}{TBD}{TBD}
\DefClozeSlot{ADR_PT_M_PMONO}{ADR\_PT\_M\_PMONO}{TBD}{TBD}
\DefClozeSlot{ADR_MT_Q_PMONO}{ADR\_MT\_Q\_PMONO}{TBD}{TBD}
\DefClozeSlot{ADR_MT_A_PMONO}{ADR\_MT\_A\_PMONO}{TBD}{TBD}
\DefClozeSlot{ADR_MT_M_PMONO}{ADR\_MT\_M\_PMONO}{TBD}{TBD}
\DefClozeSlot{ADR_PT_Q_DMONO}{ADR\_PT\_Q\_DMONO}{TBD}{TBD}
\DefClozeSlot{ADR_PT_A_DMONO}{ADR\_PT\_A\_DMONO}{TBD}{TBD}
\DefClozeSlot{ADR_PT_M_DMONO}{ADR\_PT\_M\_DMONO}{TBD}{TBD}
\DefClozeSlot{ADR_MT_Q_DMONO}{ADR\_MT\_Q\_DMONO}{TBD}{TBD}
\DefClozeSlot{ADR_MT_A_DMONO}{ADR\_MT\_A\_DMONO}{TBD}{TBD}
\DefClozeSlot{ADR_MT_M_DMONO}{ADR\_MT\_M\_DMONO}{TBD}{TBD}
\DefClozeSlot{ADR_PT_Q_RMONO}{ADR\_PT\_Q\_RMONO}{TBD}{TBD}
\DefClozeSlot{ADR_PT_A_RMONO}{ADR\_PT\_A\_RMONO}{TBD}{TBD}
\DefClozeSlot{ADR_PT_M_RMONO}{ADR\_PT\_M\_RMONO}{TBD}{TBD}
\DefClozeSlot{ADR_MT_Q_RMONO}{ADR\_MT\_Q\_RMONO}{TBD}{TBD}
\DefClozeSlot{ADR_MT_A_RMONO}{ADR\_MT\_A\_RMONO}{TBD}{TBD}
\DefClozeSlot{ADR_MT_M_RMONO}{ADR\_MT\_M\_RMONO}{TBD}{TBD}
\DefClozeSlot{ADR_PT_Q_PP}{ADR\_PT\_Q\_PP}{TBD}{TBD}
\DefClozeSlot{ADR_PT_A_PP}{ADR\_PT\_A\_PP}{TBD}{TBD}
\DefClozeSlot{ADR_PT_M_PP}{ADR\_PT\_M\_PP}{TBD}{TBD}
\DefClozeSlot{ADR_MT_Q_PP}{ADR\_MT\_Q\_PP}{TBD}{TBD}
\DefClozeSlot{ADR_MT_A_PP}{ADR\_MT\_A\_PP}{TBD}{TBD}
\DefClozeSlot{ADR_MT_M_PP}{ADR\_MT\_M\_PP}{TBD}{TBD}
\DefClozeSlot{ADR_PT_Q_PPEP}{ADR\_PT\_Q\_PPEP}{TBD}{TBD}
\DefClozeSlot{ADR_PT_A_PPEP}{ADR\_PT\_A\_PPEP}{TBD}{TBD}
\DefClozeSlot{ADR_PT_M_PPEP}{ADR\_PT\_M\_PPEP}{TBD}{TBD}
\DefClozeSlot{ADR_MT_Q_PPEP}{ADR\_MT\_Q\_PPEP}{TBD}{TBD}
\DefClozeSlot{ADR_MT_A_PPEP}{ADR\_MT\_A\_PPEP}{TBD}{TBD}
\DefClozeSlot{ADR_MT_M_PPEP}{ADR\_MT\_M\_PPEP}{TBD}{TBD}
\DefClozeSlot{ADR_PT_Q_AB}{ADR\_PT\_Q\_AB}{TBD}{TBD}
\DefClozeSlot{ADR_PT_A_AB}{ADR\_PT\_A\_AB}{TBD}{TBD}
\DefClozeSlot{ADR_PT_M_AB}{ADR\_PT\_M\_AB}{TBD}{TBD}
\DefClozeSlot{ADR_MT_Q_AB}{ADR\_MT\_Q\_AB}{TBD}{TBD}
\DefClozeSlot{ADR_MT_A_AB}{ADR\_MT\_A\_AB}{TBD}{TBD}
\DefClozeSlot{ADR_MT_M_AB}{ADR\_MT\_M\_AB}{TBD}{TBD}
\DefClozeSlot{ADR_PT_Q_PDNA}{ADR\_PT\_Q\_PDNA}{TBD}{TBD}
\DefClozeSlot{ADR_PT_A_PDNA}{ADR\_PT\_A\_PDNA}{TBD}{TBD}
\DefClozeSlot{ADR_PT_M_PDNA}{ADR\_PT\_M\_PDNA}{TBD}{TBD}
\DefClozeSlot{ADR_MT_Q_PDNA}{ADR\_MT\_Q\_PDNA}{TBD}{TBD}
\DefClozeSlot{ADR_MT_A_PDNA}{ADR\_MT\_A\_PDNA}{TBD}{TBD}
\DefClozeSlot{ADR_MT_M_PDNA}{ADR\_MT\_M\_PDNA}{TBD}{TBD}
\DefClozeSlot{ADR_PT_Q_PRNA}{ADR\_PT\_Q\_PRNA}{TBD}{TBD}
\DefClozeSlot{ADR_PT_A_PRNA}{ADR\_PT\_A\_PRNA}{TBD}{TBD}
\DefClozeSlot{ADR_PT_M_PRNA}{ADR\_PT\_M\_PRNA}{TBD}{TBD}
\DefClozeSlot{ADR_MT_Q_PRNA}{ADR\_MT\_Q\_PRNA}{TBD}{TBD}
\DefClozeSlot{ADR_MT_A_PRNA}{ADR\_MT\_A\_PRNA}{TBD}{TBD}
\DefClozeSlot{ADR_MT_M_PRNA}{ADR\_MT\_M\_PRNA}{TBD}{TBD}
\DefClozeSlot{ADR_PT_Q_PLIG}{ADR\_PT\_Q\_PLIG}{TBD}{TBD}
\DefClozeSlot{ADR_PT_A_PLIG}{ADR\_PT\_A\_PLIG}{TBD}{TBD}
\DefClozeSlot{ADR_PT_M_PLIG}{ADR\_PT\_M\_PLIG}{TBD}{TBD}
\DefClozeSlot{ADR_MT_Q_PLIG}{ADR\_MT\_Q\_PLIG}{TBD}{TBD}
\DefClozeSlot{ADR_MT_A_PLIG}{ADR\_MT\_A\_PLIG}{TBD}{TBD}
\DefClozeSlot{ADR_MT_M_PLIG}{ADR\_MT\_M\_PLIG}{TBD}{TBD}
\DefClozeSlot{PREC_STEP02_LDDT}{PREC\_STEP02\_LDDT}{TBD}{TBD}
\DefClozeSlot{PREC_STEP02_DOCKQ}{PREC\_STEP02\_DOCKQ}{TBD}{TBD}
\DefClozeSlot{PREC_STEP02_BOND}{PREC\_STEP02\_BOND}{TBD}{TBD}
\DefClozeSlot{PREC_STEP02_CHIRAL}{PREC\_STEP02\_CHIRAL}{TBD}{TBD}
\DefClozeSlot{PREC_STEP02_CLASH}{PREC\_STEP02\_CLASH}{TBD}{TBD}
\DefClozeSlot{PREC_STEP02_SPD}{PREC\_STEP02\_SPD}{TBD}{TBD}
\DefClozeSlot{PREC_SHIFT_FP32_LDDT}{PREC\_SHIFT\_FP32\_LDDT}{TBD}{TBD}
\DefClozeSlot{PREC_SHIFT_FP32_DOCKQ}{PREC\_SHIFT\_FP32\_DOCKQ}{TBD}{TBD}
\DefClozeSlot{PREC_SHIFT_FP32_BOND}{PREC\_SHIFT\_FP32\_BOND}{TBD}{TBD}
\DefClozeSlot{PREC_SHIFT_FP32_CHIRAL}{PREC\_SHIFT\_FP32\_CHIRAL}{TBD}{TBD}
\DefClozeSlot{PREC_SHIFT_FP32_CLASH}{PREC\_SHIFT\_FP32\_CLASH}{TBD}{TBD}
\DefClozeSlot{PREC_SHIFT_BF16_LDDT}{PREC\_SHIFT\_BF16\_LDDT}{TBD}{TBD}
\DefClozeSlot{PREC_SHIFT_BF16_DOCKQ}{PREC\_SHIFT\_BF16\_DOCKQ}{TBD}{TBD}
\DefClozeSlot{PREC_SHIFT_BF16_BOND}{PREC\_SHIFT\_BF16\_BOND}{TBD}{TBD}
\DefClozeSlot{PREC_SHIFT_BF16_CHIRAL}{PREC\_SHIFT\_BF16\_CHIRAL}{TBD}{TBD}
\DefClozeSlot{PREC_SHIFT_BF16_CLASH}{PREC\_SHIFT\_BF16\_CLASH}{TBD}{TBD}
\DefClozeSlot{SUBSYS_SCALING_CROSSOVER}{SUBSYS\_SCALING\_CROSSOVER}{TBD}{TBD}
\DefClozeSlot{RPDB_LOSS_MT}{RPDB\_LOSS\_MT}{TBD}{TBD}
\DefClozeSlot{RPDB_AB_MT}{RPDB\_AB\_MT}{TBD}{TBD}
\DefClozeSlot{RPDB_PDNA_MT}{RPDB\_PDNA\_MT}{TBD}{TBD}
\DefClozeSlot{RPDB_PLIG_MT}{RPDB\_PLIG\_MT}{TBD}{TBD}
\DefClozeSlot{RPDB_PP_MT}{RPDB\_PP\_MT}{TBD}{TBD}
\DefClozeSlot{RPDB_PRNA_MT}{RPDB\_PRNA\_MT}{TBD}{TBD}
\DefClozeSlot{RPDB_MONO_MT}{RPDB\_MONO\_MT}{TBD}{TBD}
\DefClozeSlot{PB210_BEST_MT}{PB210\_BEST\_MT}{TBD}{TBD}
\DefClozeSlot{PB210_MEAN_MT}{PB210\_MEAN\_MT}{TBD}{TBD}
\DefClozeSlot{PB210_CPLX_MT}{PB210\_CPLX\_MT}{TBD}{TBD}
\DefClozeSlot{PB210_LIG_MT}{PB210\_LIG\_MT}{TBD}{TBD}
\DefClozeSlot{PB210_PBVALID_MT}{PB210\_PBVALID\_MT}{TBD}{TBD}
\DefClozeSlot{FB_TOP1_MED_PDNA}{FB\_TOP1\_MED\_PDNA}{69.02\%}{FINAL}
\DefClozeSlot{FB_TOP1_MED_PRNA}{FB\_TOP1\_MED\_PRNA}{32.35\%}{FINAL}
\DefClozeSlot{FB_TOP1_MED_PPEP}{FB\_TOP1\_MED\_PPEP}{70.00\%}{FINAL}
\DefClozeSlot{FB_TOP1_MED_PLIG}{FB\_TOP1\_MED\_PLIG}{59.39\%}{FINAL}
\DefClozeSlot{FB_BEST_BASE_PP}{FB\_BEST\_BASE\_PP}{TBD}{TBD}
\DefClozeSlot{FB_BEST_BASE_AB}{FB\_BEST\_BASE\_AB}{TBD}{TBD}
\DefClozeSlot{FB_BEST_BASE_PDNA}{FB\_BEST\_BASE\_PDNA}{TBD}{TBD}
\DefClozeSlot{FB_BEST_BASE_PRNA}{FB\_BEST\_BASE\_PRNA}{TBD}{TBD}
\DefClozeSlot{FB_BEST_BASE_PPEP}{FB\_BEST\_BASE\_PPEP}{TBD}{TBD}
\DefClozeSlot{FB_BEST_BASE_PLIG}{FB\_BEST\_BASE\_PLIG}{TBD}{TBD}
\DefClozeSlot{FB_BEST_MED_AB}{FB\_BEST\_MED\_AB}{52.83\%}{FINAL}
\DefClozeSlot{FB_BEST_MED_PDNA}{FB\_BEST\_MED\_PDNA}{80.06\%}{FINAL}
\DefClozeSlot{FB_BEST_MED_PRNA}{FB\_BEST\_MED\_PRNA}{69.12\%}{FINAL}
\DefClozeSlot{FB_BEST_MED_PPEP}{FB\_BEST\_MED\_PPEP}{94.00\%}{FINAL}
\DefClozeSlot{FB_BEST_MED_PLIG}{FB\_BEST\_MED\_PLIG}{72.74\%}{FINAL}
\DefClozeSlot{RPDB_LOSS_BASE}{RPDB\_LOSS\_BASE}{TBD}{TBD}
\DefClozeSlot{RPDB_LOSS_MED}{RPDB\_LOSS\_MED}{TBD}{TBD}
\DefClozeSlot{RPDB_LOSS_DELTA}{RPDB\_LOSS\_DELTA}{TBD}{TBD}
\DefClozeSlot{RPDB_AB_BASE}{RPDB\_AB\_BASE}{TBD}{TBD}
\DefClozeSlot{RPDB_AB_DELTA}{RPDB\_AB\_DELTA}{TBD}{TBD}
\DefClozeSlot{RPDB_PDNA_BASE}{RPDB\_PDNA\_BASE}{TBD}{TBD}
\DefClozeSlot{RPDB_PDNA_MED}{RPDB\_PDNA\_MED}{TBD}{TBD}
\DefClozeSlot{RPDB_PDNA_DELTA}{RPDB\_PDNA\_DELTA}{TBD}{TBD}
\DefClozeSlot{RPDB_PLIG_BASE}{RPDB\_PLIG\_BASE}{TBD}{TBD}
\DefClozeSlot{RPDB_PLIG_MED}{RPDB\_PLIG\_MED}{TBD}{TBD}
\DefClozeSlot{RPDB_PLIG_DELTA}{RPDB\_PLIG\_DELTA}{TBD}{TBD}
\DefClozeSlot{RPDB_PP_BASE}{RPDB\_PP\_BASE}{TBD}{TBD}
\DefClozeSlot{RPDB_PP_MED}{RPDB\_PP\_MED}{TBD}{TBD}
\DefClozeSlot{RPDB_PP_DELTA}{RPDB\_PP\_DELTA}{TBD}{TBD}
\DefClozeSlot{RPDB_PRNA_BASE}{RPDB\_PRNA\_BASE}{TBD}{TBD}
\DefClozeSlot{RPDB_PRNA_MED}{RPDB\_PRNA\_MED}{TBD}{TBD}
\DefClozeSlot{RPDB_PRNA_DELTA}{RPDB\_PRNA\_DELTA}{TBD}{TBD}
\DefClozeSlot{RPDB_MONO_BASE}{RPDB\_MONO\_BASE}{TBD}{TBD}
\DefClozeSlot{RPDB_MONO_MED}{RPDB\_MONO\_MED}{TBD}{TBD}
\DefClozeSlot{RPDB_MONO_DELTA}{RPDB\_MONO\_DELTA}{TBD}{TBD}
\DefClozeSlot{PB210_BEST_BASE}{PB210\_BEST\_BASE}{TBD}{TBD}
\DefClozeSlot{PB210_BEST_DELTA}{PB210\_BEST\_DELTA}{TBD}{TBD}
\DefClozeSlot{PB210_MEAN_BASE}{PB210\_MEAN\_BASE}{TBD}{TBD}
\DefClozeSlot{PB210_MEAN_MED}{PB210\_MEAN\_MED}{TBD}{TBD}
\DefClozeSlot{PB210_MEAN_DELTA}{PB210\_MEAN\_DELTA}{TBD}{TBD}
\DefClozeSlot{PB210_CPLX_BASE}{PB210\_CPLX\_BASE}{TBD}{TBD}
\DefClozeSlot{PB210_CPLX_MED}{PB210\_CPLX\_MED}{TBD}{TBD}
\DefClozeSlot{PB210_CPLX_DELTA}{PB210\_CPLX\_DELTA}{TBD}{TBD}
\DefClozeSlot{PB210_LIG_BASE}{PB210\_LIG\_BASE}{TBD}{TBD}
\DefClozeSlot{PB210_LIG_MED}{PB210\_LIG\_MED}{TBD}{TBD}
\DefClozeSlot{PB210_LIG_DELTA}{PB210\_LIG\_DELTA}{TBD}{TBD}
\DefClozeSlot{PB210_PBVALID_BASE}{PB210\_PBVALID\_BASE}{TBD}{TBD}
\DefClozeSlot{PB210_PBVALID_DELTA}{PB210\_PBVALID\_DELTA}{TBD}{TBD}
\DefClozeSlot{ADR_PT_Q_PMONO}{ADR\_PT\_Q\_PMONO}{TBD}{TBD}
\DefClozeSlot{ADR_PT_A_PMONO}{ADR\_PT\_A\_PMONO}{TBD}{TBD}
\DefClozeSlot{ADR_PT_M_PMONO}{ADR\_PT\_M\_PMONO}{TBD}{TBD}
\DefClozeSlot{ADR_MT_Q_PMONO}{ADR\_MT\_Q\_PMONO}{TBD}{TBD}
\DefClozeSlot{ADR_MT_A_PMONO}{ADR\_MT\_A\_PMONO}{TBD}{TBD}
\DefClozeSlot{ADR_MT_M_PMONO}{ADR\_MT\_M\_PMONO}{TBD}{TBD}
\DefClozeSlot{ADR_PT_Q_DMONO}{ADR\_PT\_Q\_DMONO}{TBD}{TBD}
\DefClozeSlot{ADR_PT_A_DMONO}{ADR\_PT\_A\_DMONO}{TBD}{TBD}
\DefClozeSlot{ADR_PT_M_DMONO}{ADR\_PT\_M\_DMONO}{TBD}{TBD}
\DefClozeSlot{ADR_MT_Q_DMONO}{ADR\_MT\_Q\_DMONO}{TBD}{TBD}
\DefClozeSlot{ADR_MT_A_DMONO}{ADR\_MT\_A\_DMONO}{TBD}{TBD}
\DefClozeSlot{ADR_MT_M_DMONO}{ADR\_MT\_M\_DMONO}{TBD}{TBD}
\DefClozeSlot{ADR_PT_Q_RMONO}{ADR\_PT\_Q\_RMONO}{TBD}{TBD}
\DefClozeSlot{ADR_PT_A_RMONO}{ADR\_PT\_A\_RMONO}{TBD}{TBD}
\DefClozeSlot{ADR_PT_M_RMONO}{ADR\_PT\_M\_RMONO}{TBD}{TBD}
\DefClozeSlot{ADR_MT_Q_RMONO}{ADR\_MT\_Q\_RMONO}{TBD}{TBD}
\DefClozeSlot{ADR_MT_A_RMONO}{ADR\_MT\_A\_RMONO}{TBD}{TBD}
\DefClozeSlot{ADR_MT_M_RMONO}{ADR\_MT\_M\_RMONO}{TBD}{TBD}
\DefClozeSlot{ADR_PT_Q_PP}{ADR\_PT\_Q\_PP}{TBD}{TBD}
\DefClozeSlot{ADR_PT_A_PP}{ADR\_PT\_A\_PP}{TBD}{TBD}
\DefClozeSlot{ADR_PT_M_PP}{ADR\_PT\_M\_PP}{TBD}{TBD}
\DefClozeSlot{ADR_MT_Q_PP}{ADR\_MT\_Q\_PP}{TBD}{TBD}
\DefClozeSlot{ADR_MT_A_PP}{ADR\_MT\_A\_PP}{TBD}{TBD}
\DefClozeSlot{ADR_MT_M_PP}{ADR\_MT\_M\_PP}{TBD}{TBD}
\DefClozeSlot{ADR_PT_Q_PPEP}{ADR\_PT\_Q\_PPEP}{TBD}{TBD}
\DefClozeSlot{ADR_PT_A_PPEP}{ADR\_PT\_A\_PPEP}{TBD}{TBD}
\DefClozeSlot{ADR_PT_M_PPEP}{ADR\_PT\_M\_PPEP}{TBD}{TBD}
\DefClozeSlot{ADR_MT_Q_PPEP}{ADR\_MT\_Q\_PPEP}{TBD}{TBD}
\DefClozeSlot{ADR_MT_A_PPEP}{ADR\_MT\_A\_PPEP}{TBD}{TBD}
\DefClozeSlot{ADR_MT_M_PPEP}{ADR\_MT\_M\_PPEP}{TBD}{TBD}
\DefClozeSlot{ADR_PT_Q_AB}{ADR\_PT\_Q\_AB}{TBD}{TBD}
\DefClozeSlot{ADR_PT_A_AB}{ADR\_PT\_A\_AB}{TBD}{TBD}
\DefClozeSlot{ADR_PT_M_AB}{ADR\_PT\_M\_AB}{TBD}{TBD}
\DefClozeSlot{ADR_MT_Q_AB}{ADR\_MT\_Q\_AB}{TBD}{TBD}
\DefClozeSlot{ADR_MT_A_AB}{ADR\_MT\_A\_AB}{TBD}{TBD}
\DefClozeSlot{ADR_MT_M_AB}{ADR\_MT\_M\_AB}{TBD}{TBD}
\DefClozeSlot{ADR_PT_Q_PDNA}{ADR\_PT\_Q\_PDNA}{TBD}{TBD}
\DefClozeSlot{ADR_PT_A_PDNA}{ADR\_PT\_A\_PDNA}{TBD}{TBD}
\DefClozeSlot{ADR_PT_M_PDNA}{ADR\_PT\_M\_PDNA}{TBD}{TBD}
\DefClozeSlot{ADR_MT_Q_PDNA}{ADR\_MT\_Q\_PDNA}{TBD}{TBD}
\DefClozeSlot{ADR_MT_A_PDNA}{ADR\_MT\_A\_PDNA}{TBD}{TBD}
\DefClozeSlot{ADR_MT_M_PDNA}{ADR\_MT\_M\_PDNA}{TBD}{TBD}
\DefClozeSlot{ADR_PT_Q_PRNA}{ADR\_PT\_Q\_PRNA}{TBD}{TBD}
\DefClozeSlot{ADR_PT_A_PRNA}{ADR\_PT\_A\_PRNA}{TBD}{TBD}
\DefClozeSlot{ADR_PT_M_PRNA}{ADR\_PT\_M\_PRNA}{TBD}{TBD}
\DefClozeSlot{ADR_MT_Q_PRNA}{ADR\_MT\_Q\_PRNA}{TBD}{TBD}
\DefClozeSlot{ADR_MT_A_PRNA}{ADR\_MT\_A\_PRNA}{TBD}{TBD}
\DefClozeSlot{ADR_MT_M_PRNA}{ADR\_MT\_M\_PRNA}{TBD}{TBD}
\DefClozeSlot{ADR_PT_Q_PLIG}{ADR\_PT\_Q\_PLIG}{TBD}{TBD}
\DefClozeSlot{ADR_PT_A_PLIG}{ADR\_PT\_A\_PLIG}{TBD}{TBD}
\DefClozeSlot{ADR_PT_M_PLIG}{ADR\_PT\_M\_PLIG}{TBD}{TBD}
\DefClozeSlot{ADR_MT_Q_PLIG}{ADR\_MT\_Q\_PLIG}{TBD}{TBD}
\DefClozeSlot{ADR_MT_A_PLIG}{ADR\_MT\_A\_PLIG}{TBD}{TBD}
\DefClozeSlot{ADR_MT_M_PLIG}{ADR\_MT\_M\_PLIG}{TBD}{TBD}
\DefClozeSlot{PREC_STEP02_LDDT}{PREC\_STEP02\_LDDT}{TBD}{TBD}
\DefClozeSlot{PREC_STEP02_DOCKQ}{PREC\_STEP02\_DOCKQ}{TBD}{TBD}
\DefClozeSlot{PREC_STEP02_BOND}{PREC\_STEP02\_BOND}{TBD}{TBD}
\DefClozeSlot{PREC_STEP02_CHIRAL}{PREC\_STEP02\_CHIRAL}{TBD}{TBD}
\DefClozeSlot{PREC_STEP02_CLASH}{PREC\_STEP02\_CLASH}{TBD}{TBD}
\DefClozeSlot{PREC_STEP02_SPD}{PREC\_STEP02\_SPD}{TBD}{TBD}
\DefClozeSlot{PREC_SHIFT_FP32_LDDT}{PREC\_SHIFT\_FP32\_LDDT}{TBD}{TBD}
\DefClozeSlot{PREC_SHIFT_FP32_DOCKQ}{PREC\_SHIFT\_FP32\_DOCKQ}{TBD}{TBD}
\DefClozeSlot{PREC_SHIFT_FP32_BOND}{PREC\_SHIFT\_FP32\_BOND}{TBD}{TBD}
\DefClozeSlot{PREC_SHIFT_FP32_CHIRAL}{PREC\_SHIFT\_FP32\_CHIRAL}{TBD}{TBD}
\DefClozeSlot{PREC_SHIFT_FP32_CLASH}{PREC\_SHIFT\_FP32\_CLASH}{TBD}{TBD}
\DefClozeSlot{PREC_SHIFT_BF16_LDDT}{PREC\_SHIFT\_BF16\_LDDT}{TBD}{TBD}
\DefClozeSlot{PREC_SHIFT_BF16_DOCKQ}{PREC\_SHIFT\_BF16\_DOCKQ}{TBD}{TBD}
\DefClozeSlot{PREC_SHIFT_BF16_BOND}{PREC\_SHIFT\_BF16\_BOND}{TBD}{TBD}
\DefClozeSlot{PREC_SHIFT_BF16_CHIRAL}{PREC\_SHIFT\_BF16\_CHIRAL}{TBD}{TBD}
\DefClozeSlot{PREC_SHIFT_BF16_CLASH}{PREC\_SHIFT\_BF16\_CLASH}{TBD}{TBD}
\DefClozeSlot{SUBSYS_SCALING_CROSSOVER}{SUBSYS\_SCALING\_CROSSOVER}{TBD}{TBD}

%% file: sections/00_preface.tex
\begingroup
\vspace{-4pt}
\centering
\hypertarget{overview}{\includegraphics[trim=0 10pt 0 13pt,clip,width=\linewidth]{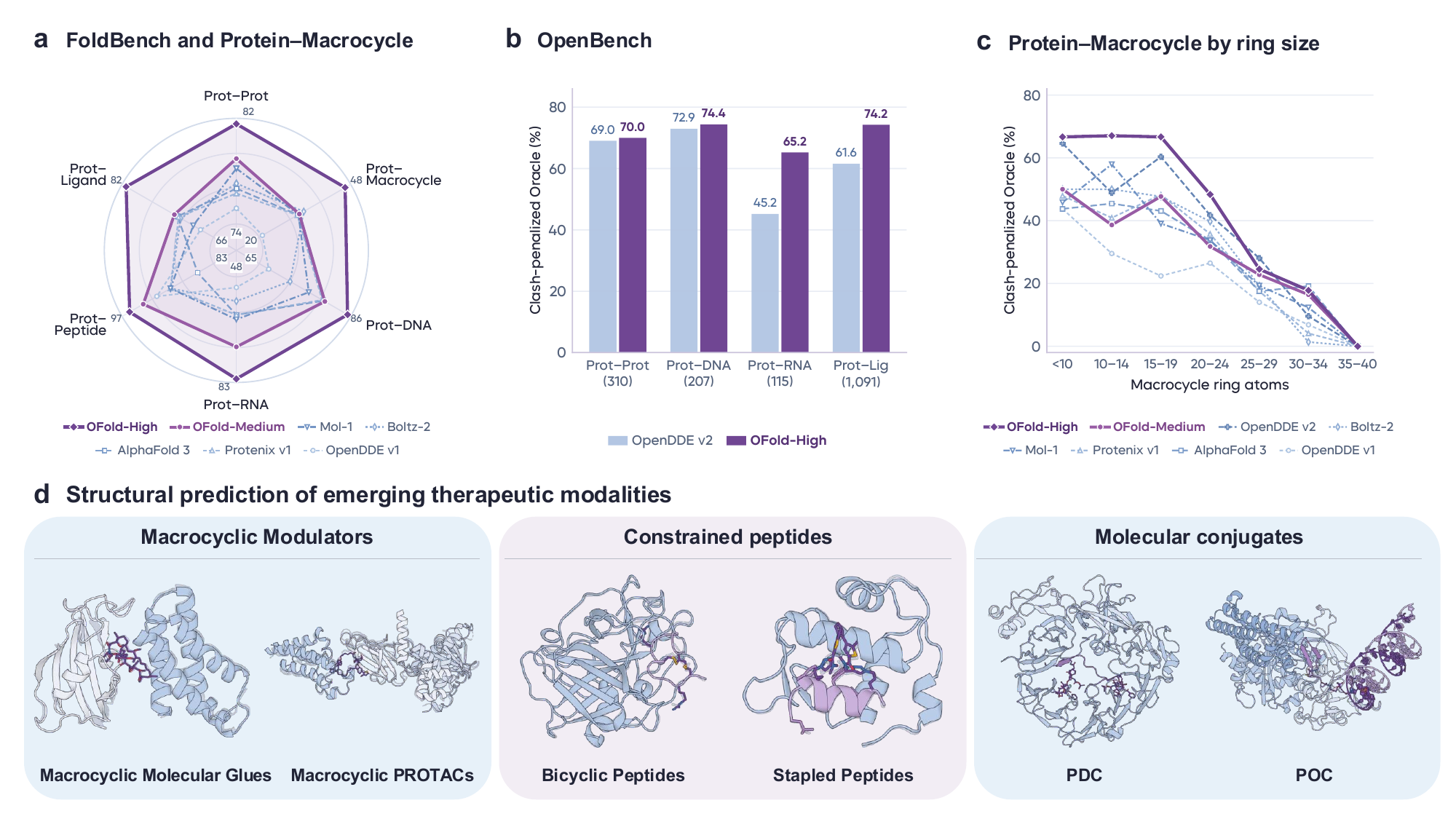}}\par
\endgroup
\tableofcontents
\clearpage

%% file: sections/01_introduction.tex
\section{Introduction}
\label{sec:intro}

Accurate prediction of three-dimensional biomolecular structures is fundamental to understanding biological processes and enabling rational drug discovery.
Historically, biomolecular structure prediction has relied on specialized approaches tailored to individual tasks, such as AutoDock~Vina~\citep{trott2010autodock} for protein--ligand docking and ClusPro~\citep{kozakov2017cluspro} for protein--protein docking.
The emergence of deep learning models, exemplified by AlphaFold~2~\citep{jumper2021alphafold} and RoseTTAFold~\citep{baek2021rosettafold}, marked a major advance in protein structure prediction.
More recently, RoseTTAFold All-Atom~\citep{krishna2024rfaa} and AlphaFold~3~\citep{abramson2024alphafold3} have extended structure prediction toward a unified framework for modeling proteins, nucleic acids, small molecules, and their interactions.
Subsequent efforts, including Boltz~\citep{wohlwend2024boltz1,passaro2025boltz2}, Protenix~\citep{bytedance2025protenix,zhang2026protenixv1,bytedance2026protenixv2}, SeedFold~\citep{zhou2025seedfold}, and OpenDDE~\citep{opendde2026,openddev2_2026}, have further explored the AlphaFold~3 paradigm through open-source implementations and continued experimentation with model architectures, training strategies, and data scaling.
Despite these advances, improvements in predictive performance remain uneven across molecular modalities, with gains in certain tasks often accompanied by limited improvements or even deterioration in others~\citep{buttenschoen2024posebusters,xu2026foldbench,skrinjar2026generalization}.
From a multi-task learning perspective, progress in biomolecular structure prediction increasingly resembles a search along a Pareto frontier~\citep{sener2018multitask}.
Can we push this frontier outward and simultaneously advance predictive capabilities across diverse molecular modalities?

To understand the challenges underlying multimodal structure prediction, we revisit the physical principles governing biomolecular structures across different spatial scales.
At the atomic scale, diverse biomolecular systems are governed by common physicochemical interactions, including electrostatic interactions, hydrogen bonding, and van der Waals forces.
At the mesoscopic scale, however, they exhibit distinct structural and conformational characteristics.
Proteins adopt diverse folds through the packing of secondary structural elements such as $\alpha$-helices and $\beta$-sheets, nucleic acids form hierarchical structures through base pairing and stacking, while small-molecule conformations are influenced by ring rigidity, torsional flexibility, and electronic effects.
The challenge in scaling biomolecular structure prediction therefore lies in balancing knowledge sharing and specialization across molecular modalities.

A similar challenge has been encountered in the development of general-purpose artificial intelligence.
Large language models are increasingly expected to perform diverse tasks, including natural language understanding, mathematical reasoning, code generation, and multilingual translation, each requiring a combination of shared and specialized knowledge.
Mixture-of-Experts (MoE) architectures have emerged as an effective approach to scaling model capacity through conditional computation, enabling substantial increases in model size without a proportional increase in inference costs~\citep{shazeer2017moe,lepikhin2021gshard,fedus2022switch,dai2024deepseekmoe,liu2024deepseekv3}.
DeepSeek-V3~\citep{liu2024deepseekv3}, for example, scales to $671$ billion parameters while activating only $37$ billion parameters per token.
Beyond computational efficiency, the combination of shared and routed experts in MoE architectures enables both knowledge sharing and specialization~\citep{rajbhandari2022deepspeedmoe,dai2024deepseekmoe}.
This architectural principle is particularly appealing for biomolecular structure prediction, where shared experts could capture fundamental physicochemical interactions and routed experts could specialize in distinct chemical environments and structural regularities within and across molecular modalities.

Here, we introduce \ofold{}, to our knowledge the first all-atom biomolecular structure prediction framework built upon a Mixture-of-Experts architecture.
At its core, we develop OFormer, a geometric Mixture-of-Experts transformer that extends conditional computation to both single and pair representations through modality-aware expert routing.
By incorporating shared and dynamically routed experts across multiple levels of molecular representation, \ofold{} scales to $2.5$ billion parameters while activating only $536$ million parameters per position.
To enable efficient scaling of geometric MoE architectures, \oops{}~\citep{chen2026oops}, a differentiable operator engine, was developed to address the computational and memory challenges associated with sparse expert routing over quadratic pair representations, cubic triangular operations, and all-atom diffusion.
To accommodate the heterogeneous learning dynamics of different molecular systems, Adaptive Domain Rebalancing (\adr{}) was introduced, adapting variance-aware sampling and ERM-aware weighting~\citep{salmani2025vaerma} to dynamically adjust training data proportions and domain-specific loss weights according to gradient statistics and learning progress.
Furthermore, motivated by the observation that independent atomic perturbations disproportionately disrupt local molecular geometry while largely preserving global intermolecular arrangements across much of the training noise distribution, we introduce Early Diffusion Recycling (\edr{}) to allocate additional computation to global structural refinement during the early stages of diffusion.

We systematically evaluate \ofold{} across a diverse range of biomolecular structure prediction tasks (\hyperlink{overview}{see page~1}).
\mbox{\ofoldhigh{}} consistently outperforms all competing methods across all four major interaction categories on both FoldBench~\citep{xu2026foldbench} and OpenBench~\citep{openbench2026} under clash-penalized Oracle evaluation, with particularly pronounced improvements in protein--nucleic acid and protein--ligand structure prediction.
These improvements extend to structurally dissimilar binding pockets, where the performance advantage of \ofold{} becomes increasingly pronounced as similarity to previously characterized binding environments decreases.
Notably, \ofold{} also achieves state-of-the-art performance in predicting protein--macrocycle complexes~\citep{yang2026macrocycle}, a challenging class of systems that bridges the chemical diversity of small molecules and the conformational complexity of macromolecules.
We further explore the applicability of \ofold{} to emerging therapeutic modalities, including peptide--drug conjugates, peptide--oligonucleotide conjugates, macrocyclic molecular glues, and macrocyclic PROTACs.
Finally, analysis of expert routing reveals that specialization extends beyond molecular modalities to local chemical environments, while chemically related functional groups across distinct molecular modalities exhibit shared expert preferences.
Collectively, these findings suggest that geometric Mixture-of-Experts architectures provide a natural framework for learning both shared physicochemical principles and specialized structural knowledge across diverse molecular systems.

%% file: sections/02_architecture.tex
\section{Architecture}
\label{sec:arch}

\begin{figure}[!ht]
    \centering
    \includegraphics[width=\linewidth]{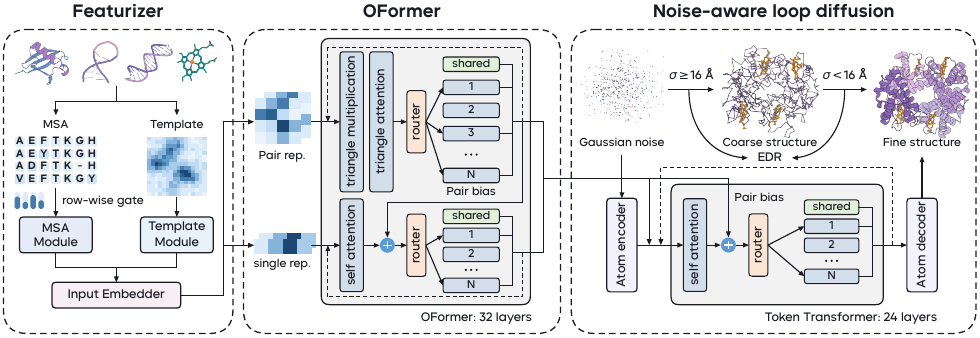}
    \caption{\textbf{Overview of the \ofold{} architecture.}
    \textbf{Left (Featurizer):} The featurizer integrates molecular inputs (proteins, RNA, DNA, and small-molecule ligands), structural templates, and row-wise gated MSA features to construct the input representations for OFormer.
    \textbf{Center (OFormer):} OFormer is a geometric Mixture-of-Experts transformer that integrates shared and dynamically routed experts across single and pair representations.
    \textbf{Right (Noise-aware loop diffusion):} \edr{} adaptively allocates computation between global structural refinement and local geometric refinement according to noise levels.}
    \label{fig:architecture}
\end{figure}

To balance atomic-scale knowledge sharing with mesoscopic modality specialization while scaling model capacity through conditional computation, \ofold{} mainly introduces three core architectural designs (Figure~\ref{fig:architecture}):
(i) a geometric Mixture-of-Experts (\textbf{OFormer layer}) architecture extending shared and routed expert computation across atom, token, MSA, and pairwise representations with loss-free modality-aware expert routing (Section~\ref{sec:ofoldmoe});
(ii) a multi-track \textbf{OFormer} backbone that enhances the representation of molecular interactions through query-conditioned aggregation of evolutionary information and enriched pairwise representations (Section~\ref{sec:basic_arch}); and
(iii) an all-atom diffusion denoiser equipped with \textbf{Early Diffusion Recycling (EDR)} that adaptively allocates computation between global structural refinement and local geometric detail across different noise regimes (Section~\ref{sec:edr}).

\subsection{OFormer: A Geometric Mixture-of-Experts Transformer}
\label{sec:ofoldmoe}

\subsubsection{Shared and Routed Experts}
Conventional Mixture-of-Experts (MoE) architectures in large language models perform conditional computation at the token level, dynamically selecting a subset of experts for each token based on its contextual representation~\citep{shazeer2017moe,fedus2022switch,jiang2024mixtral,liu2024deepseekv3}.
In biomolecular structure prediction, however, molecular information is represented across multiple levels, ranging from individual atoms and residues to pairwise relationships that encode the geometric and chemical context of molecular interactions~\citep{jumper2021alphafold,krishna2024rfaa,abramson2024alphafold3}.
This hierarchy provides an opportunity to extend conditional computation from individual molecular entities to their interactions.

We therefore develop \textbf{OFormer}, a geometric Mixture-of-Experts transformer that incorporates shared and dynamically routed experts across 1D (atom, token, and MSA) and 2D (token-pair and local atom-pair) representations through sparse feed-forward transitions (\textbf{OFormer layers}).
Shared experts are activated for every input to capture common physicochemical patterns, whereas routed experts are selectively activated according to the input representation~\citep{rajbhandari2022deepspeedmoe,dai2024deepseekmoe}.
Specifically, different entities and entity pairs can activate distinct combinations of experts depending on their chemical identities and structural contexts; for example, the same amino acid residue may engage different combinations of pair-level experts when interacting with another amino acid, a nucleotide, or a small-molecule ligand.

Formally, each OFormer layer comprises $E_s$ shared expert networks $\{f_{\text{shared},s}\}_{s=1}^{E_s}$ and $E_r$ routed expert networks $\{f_e\}_{e=1}^{E_r}$.
At each valid position $u$ (e.g., a token $i$, an atom $a$, or a token pair $(i, j)$), all $E_s$ shared experts and $k$ routed experts are activated, with each expert's hidden dimension set to $d_{\text{expert}} = d_{\text{ff}} / (E_s + k)$ to match the aggregate active width $d_{\text{ff}}$ of a standard dense transition.
Given a normalized input representation $\bm{h}_u$, the router first scores each routed expert via a learned centroid $\bm{w}_e$ to obtain sigmoid affinities $a_{u,e}$, and adds a detached load-balancing bias $b_{u,e}$~\citep{wang2024noaux,liu2024deepseekv3} (Section~\ref{sec:modality_balance}) to select the active top-$k$ index set $T_u$:
\begin{equation}
    a_{u,e} = \sigma\!\left(\bm{w}_e^\top \bm{h}_u\right), \qquad T_u = \operatorname{TopK}_{e,k}\!\left(a_{u,e} + b_{u,e}\right). \label{eq:moe_select}
\end{equation}
The selected routed experts are then weighted by normalizing their unbiased affinities $a_{u,e}$ into gating weights $p_{u,e}$ and summed with the shared expert outputs to form the layer output $\bm{y}_u$:
\begin{equation}
    p_{u,e} = \frac{a_{u,e}}{\sum_{j \in T_u} a_{u,j}} \;\; (e \in T_u), \qquad \bm{y}_u = \sum_{s=1}^{E_s} f_{\text{shared},s}(\bm{h}_u) + \sum_{e \in T_u} p_{u,e}\, f_e(\bm{h}_u). \label{eq:moe_combine}
\end{equation}
Because $b_{u,e}$ enters only the discrete selection operator in Eq.~\eqref{eq:moe_select} while the continuous gating weights $p_{u,e}$ in Eq.~\eqref{eq:moe_combine} depend solely on learned affinities $a_{u,e}$, load balancing requires no auxiliary loss ($\lambda_{\text{bal}} = 0$).

In \ofold{}, all $112$ structure-path feed-forward transitions across the featurizer, OFormer trunk, and diffusion denoiser are implemented as OFormer layers with $E_s = 1$ shared expert and $\text{top-}k = 7$ of $E_r = 64$ routed experts ($d_{\text{expert}} = d_{\text{ff}} / 8$), scaling total capacity to $2.46\text{B}$ parameters while activating $536\text{M}$ parameters ($21.8\%$) per position (Table~\ref{tab:module_ledger}).

\subsubsection{Modality-Aware Expert Routing}
\label{sec:modality_balance}
A common challenge in training MoE models is expert load balancing~\citep{shazeer2017moe,lepikhin2021gshard,fedus2022switch}.
Without appropriate regularization, a small subset of experts may receive a disproportionate fraction of inputs, leaving the remaining experts underutilized.
Conventional approaches address this issue by introducing an auxiliary loss that encourages balanced expert utilization~\citep{lepikhin2021gshard,fedus2022switch}.
More recently, auxiliary-loss-free load balancing~\citep{wang2024noaux,liu2024deepseekv3} has been proposed to dynamically adjust expert selection biases according to historical routing statistics, avoiding potential interference with the primary training objective.

In multimodal biomolecular structure prediction, however, globally balanced expert utilization does not necessarily imply balanced expert utilization within individual molecular modalities.
Protein residues typically outnumber nucleotides and small-molecule atoms in biomolecular structure datasets, allowing the overall distribution of expert assignments to be dominated by protein representations.
For example, a router may achieve nearly uniform expert utilization across an entire training batch while consistently assigning nucleic acid or ligand representations to the same small subset of experts.
Conversely, enforcing uniform expert utilization within each modality would unnecessarily constrain modality-specific specialization, which inherently relies on non-uniform routing preferences.

To address this challenge, we introduce a modality-aware expert routing mechanism that combines global load balancing with a modality-specific \textbf{diversity floor}---a minimum level of expert diversity enforced within each molecular modality.
This design allows different modalities to develop distinct expert utilization patterns while preventing expert collapse in underrepresented modalities.

Formally, we decompose the routing bias in Eq.~\eqref{eq:moe_select} into a global component and a modality-specific component:
\begin{equation}
    b_{u,e} = b_e^{\text{global}} + b_{g(u),e}^{\text{group}}, \label{eq:bias_decomp}
\end{equation}
where $g(u) \in \mathcal{G}$ denotes the modality group associated with position $u$.
The global component balances expert utilization across all valid positions, whereas the modality-specific component regulates expert diversity within each group.
Following auxiliary-loss-free load balancing~\citep{wang2024noaux,liu2024deepseekv3}, let $n_e$ denote the number of assignments received by expert $e$ across the step ($M = \sum_{e=1}^{E_r} n_e$, $\bm{n} = (n_1, \dots, n_{E_r})^\top$); the global routing bias $\bm{b}^{\text{global}} \in \RR^{E_r}$ is updated as
\begin{equation}
    \bm{b}^{\text{global}} \leftarrow \operatorname{center}\!\left(\bm{b}^{\text{global}} + \gamma_{\text{global}} \operatorname{sign}(M\mathbf{1} - E_r \bm{n})\right), \label{eq:global_bias}
\end{equation}
where $\operatorname{center}(\cdot)$ subtracts the mean bias across experts and $\gamma_{\text{global}}$ controls the update magnitude, increasing the selection probability of underutilized experts and decreasing that of overutilized experts.

For each modality group $g \in \mathcal{G}$, we maintain an exponential moving average of expert assignment counts normalized into smoothed routing frequencies $\bm{q}_g = (q_{g,1}, \dots, q_{g,E_r})$, and quantify expert diversity using the effective number of experts derived from Shannon entropy~\citep{shannon1948mathematical,hill1973diversity}:
\begin{equation}
    D_g = \exp\!\left(-\sum_{e=1}^{E_r} q_{g,e}\log q_{g,e}\right). \label{eq:effective_experts}
\end{equation}
Intuitively, $D_g \in [k, E_r]$ measures the number of equally utilized experts that would yield the same routing entropy; for instance, if all positions within a modality consistently select the same seven experts, $D_g = 7$, whereas uniform utilization across all $64$ routed experts yields $D_g = 64$.
Rather than enforcing uniform utilization, we specify a minimum diversity threshold $D_{\min}$ and selectively suppress overutilized experts only when $D_g < D_{\min}$:
\begin{align}
    v_{g,e} &= \beta_{\text{leak}}\, b_{g,e}^{\text{group}} - \gamma_{\text{group}}\, \mathbb{I}[D_g < D_{\min}]\, \operatorname{clip}(D_{\min}\, q_{g,e} - 1, 0, 1), \\
    \bm{c}_g &= \operatorname{center}(\bm{v}_g), \qquad
    \bm{b}_g^{\text{group}} \leftarrow \frac{\bm{c}_g}{\max(1, \|\bm{c}_g\|_\infty / \tau_{\text{group}})}. \label{eq:floor_update}
\end{align}
Once expert diversity reaches $D_{\min}$, the corrective bias gradually decays via $\beta_{\text{leak}} \in (0, 1)$; because $\bm{b}_g^{\text{group}}$ is invariant across positions within group $g$, fine-grained routing remains governed by learned representation affinities $a_{u,e}$.

In \ofold{}, we define four modality groups for 1D token, MSA, and atom representations (protein, DNA, RNA, and ligand) and $14$ modality-pair groups ($4$ intra-chain and $10$ unordered inter-chain modality pairs) for 2D token-pair and local atom-pair tracks, setting the diversity floor to $D_{\min} = 12$ among $E_r = 64$ routed experts (controller hyperparameters in Table~\ref{tab:module_ledger}).

Finally, we maintain an exponential moving average (EMA)~\citep{polyak1992acceleration,karras2022edm} of model parameters for validation, inference, and training-stage transitions.
Because EMA parameters aggregate historical states over time, pairing them directly with instantaneous online routing biases introduces a parameter--router mismatch that causes severe performance jitter.
We therefore apply the same EMA update to all global and modality-group routing biases:
\begin{equation}
    \bar{\bm{b}}_t = \mu\,\bar{\bm{b}}_{t-1} + (1 - \mu)\,\bm{b}_t, \qquad \mu = 0.999, \label{eq:ema_bias}
\end{equation}
ensuring consistency between smoothed model parameters and routing decisions.

\input{tables/module_ledger.tex}

\subsection{Enriching Molecular Representations}
\label{sec:basic_arch}

\subsubsection{Query-Conditioned MSA Gating}
Multiple sequence alignments (MSAs) provide evolutionary information about the structural and functional constraints of biomolecules~\citep{rao2021msatransformer,jumper2021alphafold,abramson2024alphafold3}.
However, the relevance of individual homologous sequences to structure prediction can vary substantially depending on their evolutionary distance, alignment quality, and the molecular context of the query; for example, homologous proteins that share a conserved structural fold may exhibit distinct binding preferences for different interaction partners~\citep{evans2021multimer}.
Conventional Outer-Product Mean ($\text{OPM}$) aggregation~\citep{jumper2021alphafold,abramson2024alphafold3} assigns equal weights to all valid MSA rows when constructing pair representations, irrespective of their relevance to the query.

We therefore introduce query-conditioned MSA gating, allowing the model to adaptively determine the contribution of each homologous sequence to the pair representation (Figure~\ref{fig:architecture}, left).
Specifically, each MSA block incorporates a learnable row-wise gate that integrates pair-conditioned MSA features, query representations, and alignment quality statistics to estimate the relevance of individual sequences.
Formally, for each valid row $r \in \Vv$, the gate pools pair-weighted row features and query representations across valid columns alongside per-row alignment quality statistics to predict a scalar logit $\ell_r$ and floor-regularized row weight $w_r$ ($\lambda \in [0, 1)$), which directly reweights the $\text{OPM}$ pair update (validity mask $m_{ri} \in \{0, 1\}$; projected columns $\bm{a}_{ri}, \bm{b}_{rj} \in \RR^{c_{\text{opm}}}$):
\begin{align}
    w_r &= \lambda + (1 - \lambda)\,|\Vv|\,\frac{\exp(\ell_r)}{\sum_{r' \in \Vv} \exp(\ell_{r'})}, \label{eq:msa_row_weights} \\
    \Delta \bm{z}_{ij}^{\text{opm}} &= \bm{W}_{\text{opm}} \operatorname{Flatten}\!\left(\frac{\sum_{r \in \Vv} w_r\, m_{ri}\, m_{rj}\, (\bm{a}_{ri} \otimes \bm{b}_{rj})}{\varepsilon + \sum_{r \in \Vv} w_r\, m_{ri}\, m_{rj}}\right). \label{eq:gated_opm}
\end{align}
Zero-initializing the gate output projection yields $w_r = 1$ at onset for exact equivalence to standard $\text{OPM}$.

In \ofold{}, each gate combines pooled row and query representations with four alignment quality statistics---sequence identity, coverage, gap fraction, and mean deletion---and sets $\lambda = 0.1$ to preserve a baseline contribution from distant homologs and prevent premature alignment collapse (remaining MSA hyperparameters in Table~\ref{tab:module_ledger}).

\subsubsection{Scaling Pairwise Representations}
In multimodal structure prediction, pairwise representations serve as the central interface integrating molecular inputs, structural templates, MSAs, and cross-modal intermolecular relationships~\citep{jumper2021alphafold,baek2021rosettafold,abramson2024alphafold3}.
Prior architectures such as AlphaFold~3~\citep{jumper2021alphafold,abramson2024alphafold3} attain high effective sequential depth ($N_{\text{cycle}} \times L_{\text{trunk}}$ updates) through iterative recycling while keeping pairwise representations narrow.
More recently, expanding pairwise representation width has proven effective for modeling diverse biomolecular interactions~\citep{zhou2025seedfold,molence2026mol1,opendde2026}.
However, naively scaling the pair dimension $c_z$ across $N$ tokens incurs prohibitive computational cost: dense pairwise feed-forward transitions grow as $\Oo(N^2 c_z^2)$, while three-body triangular operations~\citep{jumper2021alphafold} scale cubically with sequence length as $\Oo(N^3 c_z)$ when their internal dimensions scale proportionally with $c_z$.

To scale pairwise capacity efficiently, \ofold{} expands the persistent pair dimension $c_z$ while reducing trunk depth $L_{\text{trunk}}$, replacing dense $\Oo(N^2)$ transitions with sparse OFormer layers (Section~\ref{sec:ofoldmoe}), and decoupling representation width from cubic geometric contractions (Figure~\ref{fig:architecture}, center).
Specifically, both Triangle Multiplication and Triangle Attention project pairwise representations into a lower-dimensional internal subspace before performing three-body contractions and project the resulting updates back into the persistent representation space:
\begin{equation}
    \RR^{c_z} \longrightarrow \RR^{c_h} \longrightarrow \RR^{c_z}, \qquad c_h < c_z. \label{eq:tri_bottleneck}
\end{equation}
This design maintains high-dimensional pairwise representations along the residual stream while bounding cubic triangular contractions to $\Oo(N^3 c_h)$.

In \ofold{}, we expand the pair dimension fourfold to $c_z = 512$ with a $4{:}1$ triangular bottleneck ($c_h = 128$) while reducing trunk depth from $48$ to $L_{\text{trunk}} = 32$ blocks, achieving a $4\times$ wider pairwise representation while lowering cubic triangular contraction FLOPs by $33\%$ (remaining trunk settings in Table~\ref{tab:module_ledger}).

\subsection{Early Diffusion Recycling}
\label{sec:edr}

\subsubsection{All-Atom Diffusion}
Predicting the structure of a biomolecular complex requires simultaneously resolving the local geometry of individual atoms and the global arrangement of interacting molecules.
In diffusion-based structure prediction, both aspects of molecular geometry are learned through a common atomic denoising objective~\citep{abramson2024alphafold3,karras2022edm}.

The all-atom denoiser consists of three components operating across these spatial scales~\citep{abramson2024alphafold3} (Figure~\ref{fig:architecture}, right): a local atom encoder, a global token transformer, and a local atom decoder.
The atom encoder captures local chemical and geometric environments from noisy atomic coordinates and aggregates atomic features into token representations.
Conditioned on the single and pair representations from OFormer, the token transformer models long-range dependencies and geometric relationships within and across molecules.
The atom decoder subsequently integrates the updated token representations with local atomic features through skip connections to predict denoised atomic coordinates.

In \ofold{}, we implement all denoiser feed-forward transitions as OFormer layers and expand local atom and atom-pair dimensions fourfold to $c_{\text{atom}} = 512$ and $c_{\text{atompair}} = 64$ to enhance fine-grained stereochemical capacity under an EDM denoising schedule~\citep{karras2022edm} anchored at $\sigma_{\text{data}} = 16\,\angstrom$ (remaining denoiser settings in Table~\ref{tab:module_ledger}).

\subsubsection{Geometric Imbalance in Diffusion Training}
\begin{figure}[!ht]
    \centering
    \includegraphics[width=\linewidth]{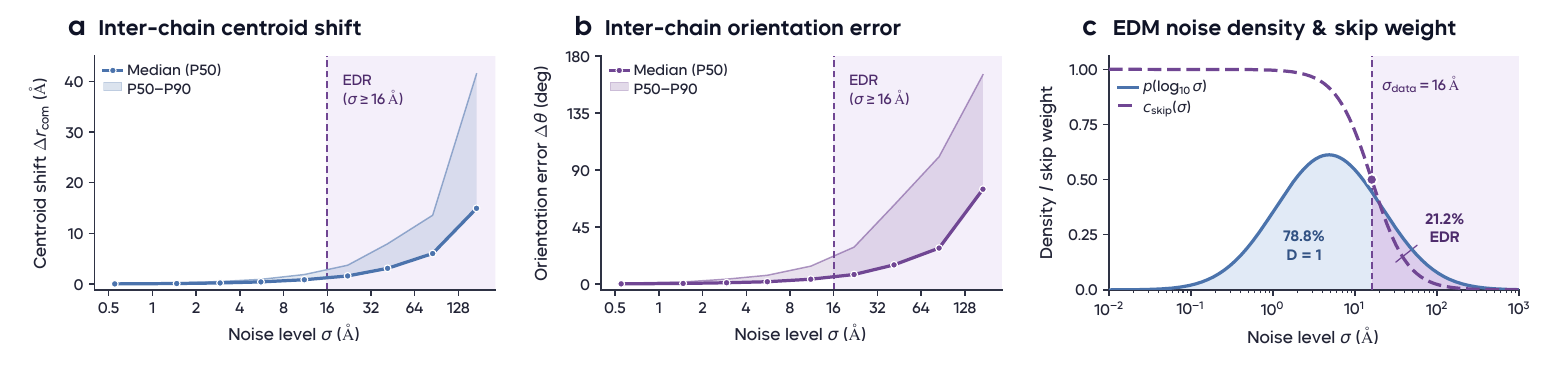}
    \caption{\textbf{Inter-chain pose corruption across noise scales and Early Diffusion Recycling (EDR).}
    \textbf{a, b,} Inter-chain centroid displacement $\Delta r_{\text{com}}$ (\textbf{a}) and orientation error $\Delta\theta$ (\textbf{b}) versus noise level $\sigma$ after per-chain Kabsch alignment~\citep{kabsch1976rotation} ($10{,}240$ contacting chain-pair draws across $100$ PDB complexes~\citep{berman2000pdb}); curves and shading denote medians and $\text{P50}\text{--}\text{P90}$ ranges.
    \textbf{c,} EDM training noise density $p(\log_{10}\sigma)$ and clean-coordinate skip weight $c_{\text{skip}}(\sigma)$, partitioned at $\sigma = 16\,\angstrom$ into single-pass ($D = 1$) and recurrent \edr{} ($D > 1$) regimes.}
    \label{fig:edr}
\end{figure}
Although local and global molecular geometry are learned through the same denoising objective, adding independent isotropic Gaussian noise $\bm{\epsilon}_a \sim \mathcal{N}(\mathbf{0}, \sigma^2 \bm{I}_3)$ to atomic coordinates at a given noise scale $\sigma$ perturbs these two spatial scales very differently.
For neighboring covalently bonded atoms, pairwise relative displacements scale directly as $\Oo(\sigma)$, rapidly distorting local bond lengths and valence angles even at modest noise levels.
Across a molecular chain of $A_c$ atoms with radius of gyration $R_g$, however, independent per-atom perturbations partially cancel when averaged over the chain: rigid-body center-of-mass displacement is attenuated by chain size as $\Oo(\sigma / \sqrt{A_c})$, and overall rotational perturbation scales as $\Oo(\sigma / (R_g \sqrt{A_c}))$.
Consequently, across low and moderate noise levels where local stereochemistry is already disrupted, global intermolecular positions and orientations remain largely preserved.

Empirical statistics across $100$ multi-chain PDB complexes illustrate this scale separation (Figure~\ref{fig:edr}).
Whereas noise around $\sigma \sim 1\,\angstrom$ is already comparable to covalent bond lengths ($1.3\text{--}1.5\,\angstrom$) and disrupts local atomic geometry, residual inter-chain centroid displacement $\Delta r_{\text{com}}$ and orientation error $\Delta\theta$ after per-chain Kabsch alignment~\citep{kabsch1976rotation} remain minimal below $\sigma = 16\,\angstrom$ (median $\Delta r_{\text{com}} \le 0.86\,\angstrom$ and $\Delta\theta \le 3.84^\circ$; Figure~\ref{fig:edr}a,b), spanning $78.8\%$ of EDM training draws (Figure~\ref{fig:edr}c).
Substantial rigid-body translation and orientation scrambling emerge only in the remaining $21.2\%$ high-noise regime ($\sigma \ge 16\,\angstrom$), which corresponds directly to the early stages of reverse-diffusion sampling where global intermolecular assembly must be resolved.

Motivated by this regime split, we introduce \textbf{Early Diffusion Recycling (EDR)} to allocate additional relational computation selectively to the high-noise regime ($\sigma \ge \sigma_{\text{edr}}$).
Because structural ambiguity at high noise is governed by global molecular arrangement rather than local covalent detail, \edr{} executes the local atom encoder and decoder only once per denoising step and recycles \emph{only} the global token transformer $T_{\bm{\theta}}$ (Figure~\ref{fig:architecture}, right).
Given pooled token features $\bm{h}_0 \in \RR^{N \times c_{\text{token}}}$, conditioning $(\bm{s}, \bm{z}, \sigma)$, and initial state $\bm{r}_0 = \mathbf{0}$, $T_{\bm{\theta}}$ executes $D(\sigma)$ passes ($j = 1, \dots, D(\sigma)$):
\begin{align}
    D(\sigma) &= \begin{cases} D, & \sigma \ge \sigma_{\text{edr}}, \\ 1, & \sigma < \sigma_{\text{edr}}, \end{cases} \label{eq:edr_pass} \\
    \bm{u}_j &= T_{\bm{\theta}}\!\left(\bm{h}_0 + \bm{W}_{\text{edr}} \operatorname{LN}_{\text{edr}}(\bm{r}_{j-1});\, \bm{s},\, \bm{z},\, \sigma\right), \qquad
    \bm{r}_j = \operatorname{stopgrad}(\bm{u}_j) \;\; (1 \le j < D(\sigma)), \label{eq:edr_stopgrad}
\end{align}
forwarding the final output $\bm{u}_{D(\sigma)}$ to the atom decoder, where $\operatorname{LN}_{\text{edr}}$ is a bias-free LayerNorm and $\bm{W}_{\text{edr}} \in \RR^{c_{\text{token}} \times c_{\text{token}}}$ is a zero-initialized feedback projection that guarantees exact single-pass equivalence ($D = 1$) at initialization, while executing passes $1 \le j < D(\sigma)$ without activation caching so backpropagation memory matches a single pass.

In \ofold{}, we set $\sigma_{\text{edr}} = \sigma_{\text{data}} = 16\,\angstrom$, with $D \sim \mathcal{U}\{1, \dots, 10\}$ during mid-training and $D = 2$ at inference (Section~\ref{sec:stage2_edr} and Table~\ref{tab:module_ledger}).
Because \edr{} activates only on the $21.2\%$ high-noise training draws (Section~\ref{sec:stage2_edr}) and recycles solely the token transformer rather than the local atom blocks during early-stage inference, it strengthens global intermolecular assembly with minimal training overhead and modest inference cost.

\subsection{Confidence Module}
\label{sec:arch_confidence}

Diffusion sampling generates an ensemble of candidate structures for a query complex, requiring reliable confidence estimation to rank predictions and filter out physically invalid poses.
Unlike structure generation---where conditional expert routing expands representational capacity---cross-sample candidate ranking requires a deterministic scoring function free from sample-dependent routing shifts or dropout variance, alongside explicit penalties on steric clashes.
Conditioned on detached OFormer representations $(\operatorname{stopgrad}(\bm{s}), \operatorname{stopgrad}(\bm{z}))$ and discretized pairwise distances between representative token atoms of a sampled pose, we attach a dense (non-MoE) Confidence module~\citep{abramson2024alphafold3} that predicts per-atom pLDDT~\citep{mariani2013lddt,jumper2021alphafold}, pairwise distance error (PDE), pairwise aligned error (PAE)~\citep{jumper2021alphafold,abramson2024alphafold3}, and resolved-atom probabilities, aggregating global pTM~\citep{zhang2004tmscore,jumper2021alphafold} and interface ipTM~\citep{evans2021multimer} into a clash-penalized ranking score~\citep{abramson2024alphafold3,bytedance2025protenix}:
\begin{equation}
    s_{\text{rank}} = w_{\text{ipTM}}\,\text{ipTM} + (1 - w_{\text{ipTM}})\,\text{pTM} - \gamma_{\text{clash}}\,\mathbb{I}_{\text{clash}}, \label{eq:confidence_rank}
\end{equation}
where $\mathbb{I}_{\text{clash}} \in \{0, 1\}$ indicates inter-chain polymer steric clashes (falling back to $\text{pTM}$ for single-chain targets and using the ligand--pocket chain-pair $\text{ipTM}$ for ligand ranking).

In \ofold{} (Table~\ref{tab:module_ledger}), the Confidence module comprises four dense blocks ($c_s = 384, c_z = 512, c_h = 128$, zero dropout) embedding pairwise distances across $39$ bins ($[3.25, 50.75)\,\angstrom$ in $1.25\,\angstrom$ steps plus an overflow bin $\ge 50.75\,\angstrom$), with \texttt{FP32} heads for pLDDT ($50$ bins), PDE ($64$ bins), PAE ($64$ bins), and resolved-atom classification ($2$ bins) trained on online $20$-step diffusion rollouts and evaluated with $w_{\text{ipTM}} = 0.8$ and $\gamma_{\text{clash}} = 100$.

%% file: tables/module_ledger.tex
\begin{table}[t]
    \centering
    \caption{\textbf{Architectural configuration of \ofold{}.}
    \ofold{} combines $112$ modality-balanced OFormer layers ($E_s = 1$ shared expert plus $\text{top-}k = 7$ of $E_r = 64$ routed experts) across the featurizer, \textbf{OFormer} trunk, and diffusion denoiser with widened persistent pair ($c_z = 512$) and denoiser-atom ($c_{\text{atom}} = 512$) representations, $4{:}1$ internal triangular bottlenecks ($c_h = 128$), an MSA row-wise gate, and high-noise Early Diffusion Recycling (\edr{}).}
    \label{tab:module_ledger}
    \footnotesize
    \begin{tabular}{@{}l l@{}}
        \toprule
        \textbf{Architectural Dimension} & \textbf{\ofold{} Setting} \\
        \midrule
        Feed-forward architecture & OFormer layer ($1$ shared $+$ $\text{top-}7$ of $64$ routed experts; $112$ layers) \\
        Modality-aware routing & $D_{\min} = 12$, $\gamma_{\text{global}} = 10^{-3}$, $\gamma_{\text{group}} = 10^{-4}$, $\beta_{\text{leak}} = 0.99$, $\tau_{\text{group}} = 0.05$ \\
        Input atom encoder & $3$ blocks, $c_{\text{atom,in}} = 128$, $c_{\text{ap,in}} = 16$ ($4$ OFormer layers) \\
        Template stack & $2$ blocks, $c_t = 64 \to c_z = 512$ ($2$ OFormer layers) \\
        MSA stack & $4$ blocks ($S \le 16{,}384$), $c_m = 64$, $c_{\text{opm}} = 32$, $c_z = 512$ ($7$ OFormer layers) \\
        MSA alignment weighting & Row-wise gate ($d_{\text{gate}} = 36$, $\lambda = 0.1$, $\varepsilon = 10^{-3}$) \\
        OFormer trunk & $32$ blocks ($N_{\text{cycle}} = 10$), $c_s = 384$, $c_z = 512$ ($64$ OFormer layers) \\
        Triangular contraction & $4{:}1$ bottleneck ($512 \to 128 \to 512$; $c_h = 128$, $4$ heads $\times 32$) \\
        \midrule
        Denoiser conditioning & $2$-layer single \& pair conditioning ($4$ OFormer layers) \\
        Denoiser atom encoder \& decoder & $3 + 3$ blocks, $c_{\text{atom}} = 512$, $c_{\text{atompair}} = 64$ ($7$ OFormer layers) \\
        Denoiser token transformer & $24$ blocks, $c_{\text{token}} = 768$, $16$ heads $\times 48$ ($24$ OFormer layers) \\
        Reverse-diffusion schedule & EDM ($\sigma_{\text{data}} = 16\,\angstrom$, $200$ steps); \edr{} ($D > 1$ at $\sigma \ge 16\,\angstrom$) \\
        Confidence module & $4$-block dense Pairformer, $c_s = 384$, $c_z = 512$ (non-MoE) \\
        \midrule
        \ValhallaRowHighlight
        \textbf{Total parameters} & $2.46\text{B}$ ($2.43\text{B}$ structure $+$ $30.9\text{M}$ confidence) \\
        \ValhallaRowHighlight
        \textbf{Active parameters per position} & $536\text{M}$ ($21.8\%$ of total) \\
        \bottomrule
    \end{tabular}
\end{table}

%% file: sections/03_infrastructure.tex
\section{Infrastructure for Scaling Geometric Models}
\label{sec:infra}

Although MoE architectures scale model capacity through conditional computation, all-atom biomolecular structure prediction introduces system challenges absent from 1D language modeling.
Unlike language models operating on uniform token sequences, structure predictors jointly process evolutionary alignments, pairwise residue representations, and 3D atomic coordinates.
Scaling \ofold{} to $2.46\text{B}$ parameters with widened pair ($c_z = 512$) and atomic ($c_{\text{atom}} = 512$) representations surfaces two primary bottlenecks:
(i)~\textbf{Activation memory.} Coupled multi-scale intermediate tensors for a single biomolecular complex exceed the capacity of an $80\text{-GB}$ GPU under standard eager or compiled execution; and
(ii)~\textbf{Numerical precision.} All-atom diffusion refines Cartesian coordinates directly in \AA{}ngstr\"oms across six orders of magnitude in noise scale without auxiliary bond penalties ($\lambda_{\text{bond}} = 0$), demanding coordinate precision that standard low-precision matrix arithmetic fails to preserve.
This section details our compute cluster (Section~\ref{sec:cluster}), memory-efficient training design (Section~\ref{sec:memory_opt}), \oops{} operator engine (Section~\ref{sec:oops}), numerical precision policy (Section~\ref{sec:precision}), and resulting hardware design insights (Section~\ref{sec:hw_suggestions}).

\subsection{Compute Clusters}
\label{sec:cluster}

\ofold{} is trained on a $16$-node cluster of $128$ NVIDIA H200 GPUs ($8$ GPUs per node) interconnected via intra-node NVLink and cross-node InfiniBand.

\subsection{Memory-Efficient Training}
\label{sec:memory_opt}
\label{sec:recomp_offload}

\input{tables/cost_memory.tex}

Across current biomolecular structure predictors, model weights and optimizer states occupy only a small fraction of single-GPU memory.
At $2.46\text{B}$ parameters across $112$ OFormer layers, \ofold{} requires under $4.8\,\text{GiB}$ for \texttt{BF16} weights and under $15\,\text{GiB}$ including head-wise Muon--AdamW states (${\sim}9.7$ vs.\ ${\sim}19.4\,\text{GiB}$ for \texttt{AdamW}; Section~\ref{sec:muon} and Table~\ref{tab:cost_memory}a), in contrast to hundred-billion-parameter language MoEs whose weights alone exceed single-GPU capacity~\citep{lepikhin2021gshard,fedus2022switch,liu2024deepseekv3}.
Peak memory is governed instead by single-complex activations: $\Oo(SN)$ alignments of depth $S$, $\Oo(N^2 c_z)$ pair and triangular buffers, sequence-local $(32, 128)$ query--key atom windows, and $\Oo(A^2)$ geometric losses over $A$ atoms.
As recent predictors widen $c_z$ from $128$~\citep{abramson2024alphafold3,bytedance2025protenix,wohlwend2024boltz1,passaro2025boltz2} to $320\text{--}512$~\citep{molence2026mol1,opendde2026,openddev2_2026,zhou2025seedfold}, compact $c_z = 128$ models train at $N = 512$ within $30.7\text{--}43.8\,\text{GiB}$ under native PyTorch, whereas widened models exhaust an $80\text{-GB}$ A100 GPU at $N = 256\text{--}512$ (OpenDDE-v2, Mol-1, and \ofold{}; Table~\ref{tab:model_backend_matrix}).

We therefore keep all $64$ routed experts local to each GPU under Distributed Data Parallelism (\texttt{DDP}, one complex per GPU atop \texttt{OFoldX} and \texttt{DanLing}~\citep{chen2026ofoldx,chen2026danling}) and profile phase-level memory on GroEL (PDB: 1AON; Table~\ref{tab:cost_memory}b).
At $N = 512$, increasing the unchunked diffusion rollout batch size $B_d$ from $1$ to $8$ leaves denoiser forward memory unchanged ($18.58\,\text{GiB}$, below the $26.91\,\text{GiB}$ trunk), whereas $\Oo(A^2)$ auxiliary losses ($20.56 \to 40.17\,\text{GiB}$, OOM at $B_d = 64$) and coordinate backpropagation ($47.77 \to 66.92\,\text{GiB}$) dominate peak usage.
Combining block-level activation checkpointing (\texttt{blocks\_per\_ckpt = 1}) and streamed MSA chunks with diffusion micro-batching ($4$- and $8$-sample chunks across the denoiser, auxiliary losses, and coordinate vector--Jacobian products, VJP) and \oops{} kernel fusion (Section~\ref{sec:oops}) fits both Stage~1 ($\text{crop} = 512, B_d = 64$, $76.48\,\text{GiB}$ peak) and Stage~2 ($\text{crop} = 768, B_d = 32$) within an $80\text{-GB}$ GPU without CPU offloading.

\subsection{\texorpdfstring{\oops{} Operator Engine}{OOps Operator Engine}}
\label{sec:oops}
\label{sec:inference_sparse}
\label{sec:traffic_analysis}

\begin{figure}[t]
    \centering
    \includegraphics[width=\linewidth]{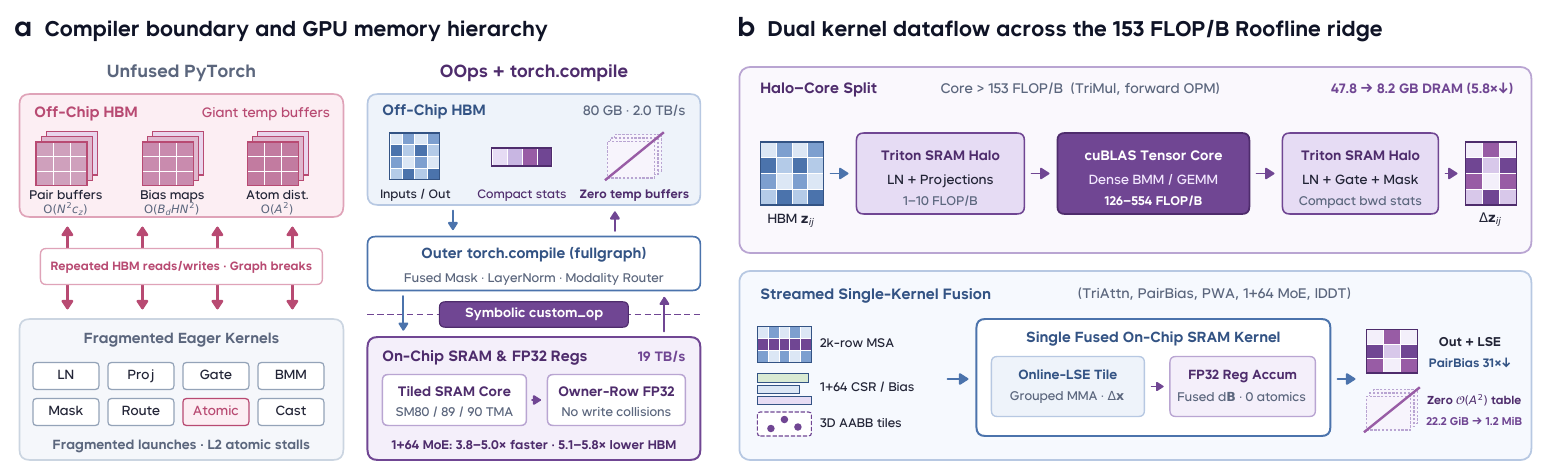}
    \caption{\textbf{Compiler boundary, GPU memory hierarchy, and dual kernel dataflow of \oops{}.}
    \textbf{a,} Memory-hierarchy execution contrasting unfused PyTorch---which materializes $\Oo(N^2 c_z)$, $\Oo(B_d H N^2)$, and $\Oo(A^2)$ temporary buffers across repeated HBM round-trips and fragmented launches---against \oops{} under \texttt{torch.compile(fullgraph=True)}, where outer lightweight ops fuse around symbolic \texttt{custom\_op} nodes while tiled contractions and owner-row \texttt{FP32} reductions remain on chip ($3.8\text{--}5.0\times$ faster and $5.1\text{--}5.8\times$ lower HBM on $N = 512$ Pair/MSA MoE; $93 \to 36$ launches on \texttt{TriMul}).
    \textbf{b,} Dual execution dataflow across A100's $153\,\text{FLOP/B}$ Roofline ridge: \textbf{Halo\textendash{}Core Split} fuses low-intensity prologue and epilogue halos in Triton SRAM around dense cuBLAS Tensor Cores (\texttt{TriMul}, forward \texttt{OPM}), whereas \textbf{Streamed Single-Kernel Fusion} tiles non-materializable alignments, $1{+}64$ CSR grouped GEMMs, pair-biased and triangle attention, and 3D tile-AABB Euclidean losses entirely on chip.}
    \label{fig:oops_hierarchy}
\end{figure}

Micro-batching and block-level checkpointing bound memory across execution phases and between layers, yet attaining the footprints in Table~\ref{tab:cost_memory}a also requires eliminating multi-gigabyte temporary buffers \emph{within} individual layers.
Existing LLM kernel libraries~\citep{dao2024flashattention2,liu2024deepseekv3} target a single normalized 1D token stream with $10^3\text{--}10^4$ routed tokens per sample and uniform low-precision arithmetic.
Operator execution in all-atom MoE structure prediction differs in four respects:
(i)~low-intensity broadcasts, gates, and normalizations ($1\text{--}10\,\text{FLOP/B}$) surround dense matrix contractions across 2D pair and 3D triangular tensors;
(ii)~per-layer MoE routers dispatch up to $2.9\times 10^7$ top-$7$ expert assignments across pair representations ($N = 2{,}048$) and $2.3\times 10^8$ across MSA representations ($S = 16{,}384, N = 2{,}048$);
(iii)~overlapping $(32, 128)$ atom windows require many-to-one gradient reductions across irregular neighborhoods; and
(iv)~mixed-precision dataflow couples \texttt{BF16} trunk states directly to \texttt{FP32} atomic coordinates.
To meet these requirements, we co-design \ofold{} with \oops{}~\citep{chen2026oops}, a differentiable operator engine for large-scale geometric modeling (Figure~\ref{fig:oops_hierarchy} and Appendix~\ref{app:oops_catalog}).

\subsubsection{Compiler Integration and Kernel Fusion Design}
\label{sec:oops_design}
\label{sec:oops_lowering}
At the computation-graph level, neither general-purpose compilation nor standalone custom kernels suffice in isolation.
By itself, \texttt{torch.compile} stalls on data-dependent $64$-expert routing ($>420\,\text{s}$ Dynamo tracing timeout) and fails to fuse multi-axis broadcasts or overlapping atom windows.
Conversely, eager invocation of custom kernels leaves thousands of surrounding masking, normalization, and modality-routing operations fragmented across HBM round-trips.
\oops{} bridges both regimes by registering heavy contractions as opaque, synchronization-free \texttt{torch.library.custom\_op} nodes with symbolic shape rules, allowing \texttt{torch.compile(fullgraph=True)} and CUDA Graphs to fuse outer lightweight arithmetic around \oops{} kernels (Figure~\ref{fig:oops_hierarchy}a).

Within each custom operator, dense contractions follow one of two execution paths governed by arithmetic intensity relative to A100's $153\,\text{FLOP/B}$ Roofline ridge (Figure~\ref{fig:oops_hierarchy}b):
(i)~\textbf{Halo\textendash{}Core Split.} When the core matrix product already saturates Tensor Cores (\texttt{TriMul} and forward \texttt{OPM}, $126\text{--}554\,\text{FLOP/B}$), Triton fuses only the bandwidth-bound prologue and epilogue normalizations, projections, and gates in on-chip SRAM around cuBLAS GEMMs; and
(ii)~\textbf{Streamed Single-Kernel Fusion.} Whenever materializing an intermediate tensor would overflow HBM, a single kernel streams and accumulates tiles on chip---covering online-softmax \texttt{TriAttn} and \texttt{PairBias} attention with fused prologue \texttt{LayerNorm}-projections, $2{,}048$-row chunked \texttt{OPM} and MSA pair-weighted averaging (\texttt{PWA}) with on-chip row gates $m_{ri}\sqrt{w_r}$, and grouped SwiGLU GEMMs across $1{+}64$ experts.

Beyond dense contractions, discrete sequence inputs and irregular 3D neighborhoods introduce memory amplification and backward write contention, which \oops{} resolves in portable pure-Triton kernels.
First, categorical MSA projections index vocabulary weights directly from integer tokens rather than materializing one-hot tensors.
Second, during backpropagation across overlapping $(32, 128)$ atom windows and sparse graphs, assigning each output atom or compressed-sparse-row (CSR) segment to a dedicated reduction group eliminates contended atomic scatter-adds.
Third, in \texttt{Smooth-lDDT}, 3D reference tile axis-aligned bounding boxes (AABBs) prune non-contacting atom blocks in $\Oo(1)$ time so only interacting $16 \times 16$ atom tiles are reduced in \texttt{FP32} registers.

\input{tables/oops_contracts.tex}

\subsubsection{Operator Efficiency and Module-Level Scaling}
Table~\ref{tab:oops_contracts} and Figure~\ref{fig:oops_benchmarks}a,b summarize Nsight Compute DRAM traffic and multi-scale training performance across operator families, yielding three main findings:
(i)~\textbf{Bandwidth reduction and long-context scaling.} Fusing low-intensity halos and online softmax cuts $N = 512$ training DRAM traffic by $5.8\times$ on \texttt{TriMul} and $4.8\times$ on \texttt{TriAttn} relative to an unfused materialized-logit control ($2.9\times$ relative to PyTorch SDPA; Table~\ref{tab:oops_contracts}b), shifting \texttt{TriMul} into the compute-bound regime (Figure~\ref{fig:oops_benchmarks}a). At long contexts, fusion reduces $N = 2{,}048$ \texttt{PairBias} forward HBM by $31\times$ and extends \texttt{PairBias} and $2{,}048$-row streamed \texttt{PWA}/\texttt{OPM} backward passes to $N = 4{,}096$, where compiled PyTorch runs out of memory (Figure~\ref{fig:oops_benchmarks}b).
(ii)~\textbf{Dynamic MoE routing and 3D spatial pruning.} Compiler-coupled $1{+}64$ grouped GEMMs eliminate \texttt{torch.compile} tracing timeouts while accelerating $N = 512$ Pair and MSA MoE training by $3.8\text{--}5.0\times$ at $>5\times$ lower HBM. For geometric supervision, 3D tile-AABB pruning reduces $8{,}192$-atom \texttt{Smooth-lDDT} memory from $22.2\,\text{GiB}$ to $1.2\,\text{MiB}$ ($607\times$ faster).
(iii)~\textbf{Complete trainable modules versus isolated forward cores.} Although \fpf{}~\citep{anthropic2026flashpairformer} is faster on forward-only dense \texttt{Transition} and on the bare \texttt{TriAttn} attention core ($36.1$ vs.\ $51.2\,\text{ms}$ at $N = 2{,}048$, without backward support), including \texttt{TriAttn}'s prologue \texttt{LayerNorm} and projections reverses full-module latency at every scale ($80.7$ vs.\ $124.1\,\text{ms}$ at $N = 2{,}048$) while providing full backward passes (where core-only \cueq{}~\citep{nvidia2025cuequivariance} trails \oops{} by $1.8\text{--}2.1\times$). On $S = 16{,}384$ \texttt{OPM}, \oops{} matches tuned \fpf{} (\texttt{zt=256}) in latency at $2.3\times$ lower HBM ($24.3$ vs.\ $56.2\,\text{GiB}$) with full VJP support (Appendix~\ref{app:oops_design}, Table~\ref{tab:app_oops_design}a,b).

\subsubsection{End-to-End Scaling Across Models}
Because external libraries cover only partial subsets of trunk kernels---often forward-only---and biomolecular memory grows jointly with token length $N$, alignment depth $S$, and modality atom density $A/N$, leaving any single track unfused bottlenecks the entire network.
For instance, raising alignment depth from $S = 1{,}024$ to $16{,}384$ doubles \oops{} \texttt{PWA} memory savings to $6.1\times$, while fused atom windows reduce HBM by $2.2\times$ on atom-dense ribosomal RNA (PDB: 1FFK).

\begin{figure}[t]
    \centering
    \includegraphics[width=\linewidth]{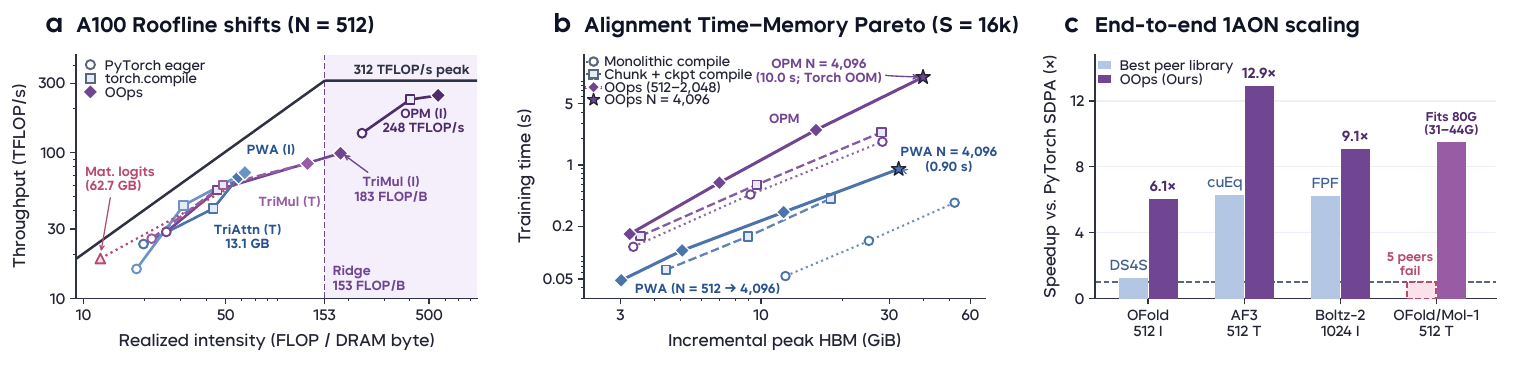}
    \caption{\textbf{Roofline shifts, alignment Time\textendash{}Memory Pareto, and end-to-end scaling of \oops{} on A100-80GB.}
    \textbf{a,} Empirical Roofline trajectories at $N = 512, S = 16{,}384$ (\texttt{BF16} peak $312\,\text{TFLOP/s}$, HBM2e $2{,}039\,\text{GB/s}$, ridge $153\,\text{FLOP/B}$), including a controlled \texttt{TriAttn} online-\texttt{LSE} vs.\ materialized-logit ablation.
    \textbf{b,} Training (forward+VJP) Time\textendash{}Memory Pareto for $S = 16{,}384$ \texttt{PWA} and \texttt{OPM} across $N \in \{512, 1{,}024, 2{,}048, 4{,}096\}$ against precision-matched monolithic and chunked+checkpointed \texttt{torch.compile} baselines.
    \textbf{c,} End-to-end 1AON ($S = 13{,}017$) speedups over PyTorch SDPA for OOps and for the best peer library per model, and $N = 512$ $80\text{-GB}$ training feasibility (Table~\ref{tab:model_backend_matrix}).}
    \label{fig:oops_benchmarks}
\end{figure}

We quantify this end-to-end effect across a $6 \times 6$ model--backend benchmark on 1AON ($S = 13{,}017$, $80\text{-GB}$ A100, no CPU offload; Figure~\ref{fig:oops_benchmarks}c and Appendix~\ref{app:cross_model_matrix}, Table~\ref{tab:model_backend_matrix}).
Under the standardized single-sample forward+VJP training probe (Table~\ref{tab:model_backend_matrix}a), all five external backends run out of memory or fail on \ofold{} and Mol-1 at $N = 512$ (where \oops{} runs in $43.8$ and $31.1\,\text{GiB}$), while \oops{} accelerates $N = 512$ training by $7.3\text{--}12.9\times$ over PyTorch across compact models and trains AlphaFold~3, Protenix-v1, and Boltz-2 at $N = 1{,}024$ ($1.7\text{--}2.1\times$ faster and $19.4\text{--}34.2\,\text{GiB}$ lower HBM than \cueq{}).
In inference, \oops{} accelerates \ofold{} by $6.1\times$ at $N = 512$ ($221.8 \to 36.6\,\text{s}$; up to $9.1\times$ on Boltz-2 at $N = 1{,}024$) and is the only backend completing $N = 1{,}024$ on \ofold{} ($113.1\,\text{s}, 27.0\,\text{GiB}$) and OpenDDE-v2 ($248.4\,\text{s}, 45.8\,\text{GiB}$).
Operator-family ablations on \ofold{} at $N = 512$ ($32.9\,\text{s}$, $43.8\,\text{GiB}$; Table~\ref{tab:app_oops_design}c) confirm this weakest-link behavior: reverting fused \texttt{Triangle} kernels raises step time to $89.8\,\text{s}$, and reverting \texttt{MoE} kernels exceeds $80\text{-GB}$ memory.

\subsection{Numerical Precision for All-Atom Geometry}
\label{sec:precision}

Normalized, rigid-motion-invariant trunk, template, and MSA representations tolerate \texttt{BF16} storage with \texttt{FP32} accumulation ($0.27\%\text{--}0.91\%$ backward error), while \texttt{BF16}'s $8$-bit exponent avoids the $17.5\%$ gradient underflow observed with unscaled \texttt{FP16} on $\Oo(N^{-2})$-averaged \texttt{Distogram CE} losses at $N = 4{,}096$.
In contrast, all-atom EDM diffusion~\citep{karras2022edm,abramson2024alphafold3} updates Cartesian coordinates $\bm{x} \in \RR^{A \times 3}$ directly in \AA{}ngstr\"oms across six orders of magnitude in noise scale without auxiliary bond penalties ($\lambda_{\text{bond}} = 0$).
We therefore enforce a domain-split \texttt{BF16}-trunk / \texttt{FP32}-diffusion policy with global \texttt{TF32} disabled (Appendix~\ref{app:oops_catalog}, Figure~\ref{fig:precision_abi} and Tables~\ref{tab:operator_precision}--\ref{tab:diffusion_precision}), eliminating two failure modes in 3D coordinate refinement:
(i)~\textbf{Coordinate storage quantization.} At $|\bm{x}| \approx 64\,\angstrom$, \texttt{BF16}'s $0.5\,\angstrom$ ULP spacing ($64 \times 2^{-7}\,\angstrom$, roughly one-third of a covalent bond) is $78\times$ coarser than low-noise output scales ($c_{\text{out}} \approx 6.4\times 10^{-3}\,\angstrom$), inflating 1AON \texttt{edm\_denoising\_loss} gradient error to $572\%$ when coordinates are stored in \texttt{BF16} versus $0.12\%$ in \texttt{FP32}; and
(ii)~\textbf{Gram-matrix and \texttt{TF32} distance cancellation.} Above $25$ points, \texttt{torch.cdist} switches to the Gram expansion $\|\bm{x}_i\|^2 + \|\bm{x}_j\|^2 - 2\bm{x}_i \cdot \bm{x}_j$, where subtracting ${\sim}10^4\,\angstrom^2$ squared norms under CUTLASS \texttt{TF32} rounding induces $78.5\%\text{--}143.8\%$ \texttt{Smooth-lDDT} gradient error on 1AON crops, whereas direct \texttt{FP32} pairwise differences $\Delta\bm{x}_{ij} = \bm{x}_i - \bm{x}_j$ in \oops{} maintain $0.00\%$ error across $N \in [128, 4{,}096]$.
Keeping thin reduction boundaries---\allowbreak\texttt{LayerNorm}/\allowbreak\texttt{AdaLN} statistics, top-$7$ router affinities, and detached Kabsch SVD alignment---in deterministic \texttt{FP32} completes this numerical contract.

\subsection{Hardware Design Insights for Geometric Modeling}
\label{sec:hw_suggestions}

Recent AI accelerators scale low-precision Tensor Cores (\texttt{BF16}, \texttt{FP8}, and \texttt{FP4}) far faster than \texttt{FP32} vector and special-function (\texttt{MUFU}) pipelines, widening the low-precision matrix-to-\texttt{FP32}-vector throughput ratio from $16{:}1$ on A100 to ${\sim}30{:}1\text{--}60{:}1$ on Blackwell (\texttt{BF16}/\texttt{FP8})---a balance tuned for wide-head ($d_h = 128$) 1D language attention.
In 3D biomolecular modeling, hardware counters on \oops{} \texttt{TriMul} across $N \in [128, 1{,}024]$ first rule out an L2 capacity cliff when $512$-channel \texttt{BF16} pair grids outgrow A100's $40\,\text{MiB}$ L2 (L2 hit rate $85.87\% \to 85.53\%$ from $N = 192$ to $256$, $36 \to 64\,\text{MiB}$; $<0.3\%$ wall-time shift under cold L2) because 2D tiling localizes reuse on chip.
Once HBM traffic is fused, execution is instead bottlenecked by two compute-datapath asymmetries:
(i)~\textbf{On-the-fly operand slicing for \texttt{FP32} matrix emulation.} Because coordinate denoising ($\lambda_{\text{bond}} = 0$) precludes raw \texttt{BF16} or single-pass \texttt{TF32} (Section~\ref{sec:precision}), $\text{crop}=768$ atom blocks spend $71.9\%$ of GPU time in \texttt{FP32} projections at $97.3\%$ ($18.97\,\text{TFLOP/s}$) of A100's SIMT ceiling. Multi-slice decompositions (\texttt{TF32}$\times$3 and \texttt{BF16}$\times$9~\citep{ozaki2012error,ootomo2022recovering}) already match or exceed IEEE \texttt{FP32} accuracy on existing Tensor Core accumulators ($3.32\times 10^{-7}$ error; Table~\ref{tab:diffusion_precision}b). Across $48$ projections in three \texttt{Atom Window} blocks, however, multi-pass MMA and software mantissa staging raise projection time from $9.48\,\text{ms}$ (\texttt{1}$\times$\texttt{TF32}) to $17.56\,\text{ms}$ (\texttt{TF32}$\times$3); the resulting $1.36\times$ margin over cuBLAS IEEE \texttt{FP32} ($23.89\,\text{ms}$) vanishes in full-block forward+VJP ($37.6\text{--}37.7\,\text{ms}$ for \texttt{TF32}$\times$3 vs.\ $36.3\text{--}37.6\,\text{ms}$ for cuBLAS IEEE \texttt{FP32}). Hardware mantissa bit-slicing in the Tensor Core operand feeder would eliminate software splitting and $3\text{--}4\times$ slice bandwidth expansion; and
(ii)~\textbf{Balanced \texttt{MUFU} and \texttt{FP32} vector throughput.} Whereas $d_h = 128$ LLM attention amortizes each \texttt{exp2} over $4 d_h = 512$ Tensor Core FLOPs ($2 d_h$ FMAs), biomolecular trunks rely on narrow heads ($d_h = 8\text{--}32$ across $QK^\top$-free \texttt{PWA}, \texttt{PairBias}, and \texttt{TriAttn}) with in-loop 2D pair biases and gates, while Gram cancellation forces Euclidean distances onto direct \texttt{FP32} $\Delta\bm{x}_{ij}$ norms (\texttt{rsqrt} and multi-threshold sigmoids)---requiring \texttt{MUFU} and \texttt{FP32} vector issue rates to scale alongside Tensor Cores.

%% file: tables/cost_memory.tex
\begin{table}[t]
    \centering
    \caption{\textbf{Single-GPU memory breakdown and disjoint-phase HBM scaling of \ofold{} ($2.46\text{B}$ total / $536\text{M}$ active parameters).}
    \textbf{a,} Static parameter, optimizer-state, and single-GPU memory configuration under replicated \texttt{DDP} ($\text{TP} = 1, \text{EP} = 1$, zero CPU offload; full curriculum hyperparameters in Table~\ref{tab:training_schedule}).
    \textbf{b,} Instrumented disjoint-phase allocator peaks (\texttt{GiB}) across nested PDB 1AON crops ($13{,}017$ MSA rows, $10$ recycles, \texttt{BF16} trunk, \texttt{TF32=off}, no CPU offload) on an 80-GB A100 GPU.}
    \label{tab:cost_memory}
    \footnotesize
    \setlength{\tabcolsep}{0pt}
    \renewcommand{\arraystretch}{1.15}
    {\raggedright\textbf{a} \textbf{Single-GPU parameter, optimizer, and full-step HBM footprint ($\text{TP} = 1, \text{EP} = 1$, 80-GB A100)}\par}
    \begin{tabular*}{\linewidth}{@{\extracolsep{\fill}}l c c@{}}
        \toprule
        \textbf{Memory / Optimization Policy} & \textbf{Stage 1 ($\text{crop}=512, B_d{=}64$)} & \textbf{Stage 2 ($\text{crop}=768, B_d{=}32$)} \\
        \midrule
        Model weights (\texttt{BF16} / \texttt{FP32} denoiser) & $4.6\text{--}4.8\,\text{GiB}$ (Confidence frozen) & $4.6\text{--}4.8\,\text{GiB}$ (Confidence joint) \\
        Optimizer state (head-wise \texttt{Muon} vs.\ \texttt{AdamW}) & ${\sim}9.7\,\text{GiB}$ (vs.\ ${\sim}19.4\,\text{GiB}$ \texttt{AdamW}) & ${\sim}9.8\,\text{GiB}$ (vs.\ ${\sim}19.6\,\text{GiB}$ \texttt{AdamW}) \\
        Diffusion micro-batch \& activation policy & $B_d = 64$, $\text{chunk} = 4$, block ckpt & $B_d = 32$, $\text{chunk} = 8$, block ckpt \\
        \rowcolor{RowHighlight}
        Host offloading \& $80\text{-GB}$ GPU execution & Zero offload ($\mathbf{76.48\,\text{GiB}}$ full-step peak) & Zero offload (fits $80\text{-GB}$ A100) \\
        \bottomrule
    \end{tabular*}
    \par\vspace{5pt} 
    
    {\raggedright\textbf{b} \textbf{Disjoint-phase HBM peaks across nested 1AON crops (GiB, 80-GB A100, unchunked $B_d$)$^{\ast}$}\par}
    \begin{tabular*}{\linewidth}{@{\extracolsep{\fill}}l r r r r r@{}}
        \toprule
        \textbf{Phase Probe} & \textbf{Atoms} & \textbf{Trunk} & \textbf{Diff.\ Fwd} & \textbf{Aux Heads} & \textbf{Coord VJP} \\
        \midrule
        $N{=}256,\; B_d{=}1 \to 8$ & $1{,}872$ & $17.61 \to 17.61$ & $12.65 \to 12.65$ & $13.29 \to 18.57$ & $31.87 \to 37.01$ \\
        $N{=}256,\; B_d{=}64$ & $1{,}872$ & $17.59$ & $15.88$ & $\mathbf{61.26}$ & \texttt{OOM} ($73.93$) \\
        $N{=}512,\; B_d{=}1 \to 8$ & $3{,}756$ & $26.91 \to 26.91$ & $18.58 \to 18.58$ & $20.56 \to \mathbf{40.17}$ & $47.77 \to \mathbf{66.92}$ \\
        $N{=}512,\; B_d{=}64$ & $3{,}756$ & $26.91$ & $18.58$ & \texttt{OOM} ($78.00$) & --- \\
        $N{=}768,\; B_d{=}1$ & $5{,}685$ & $37.77$ & $28.58$ & $32.72^{\dagger}$ & $66.57^{\dagger}$ \\
        \bottomrule
    \end{tabular*}
    {\raggedright\scriptsize $^{\ast}$Absolute PyTorch allocated HBM (\texttt{GiB}) on initialized \ofold{} weights excluding loss and optimizer state (net entry-to-peak deltas at $N = 512, B_d = 1$: $+16.64\,\text{GiB}$ Trunk vs.\ $+3.33\,\text{GiB}$ Diffusion).
    $^{\dagger}$At $N = 768$, unchunked $B_d = 8$ OOMs in Coordinate VJP and $B_d = 64$ OOMs in Auxiliary Heads.\par}
\end{table}

%% file: tables/oops_contracts.tex
\begin{table}[tp]
    \centering
    \caption{\textbf{Representative operator training scaling and $N = 512$ Nsight Compute DRAM audit on an 80-GB A100 GPU.}
    \textbf{a,} Synchronized Forward+VJP latency and incremental peak HBM at standard training crop ($N = 512$) and long-context capacity limits ($N \in \{2{,}048, 4{,}096\}$; 1AON atom counts $A \in \{4{,}096, 8{,}192\}$ at $B_d = 8$ for 3D tile-AABB \texttt{Smooth-lDDT}; full multi-length sweep in Figure~\ref{fig:oops_benchmarks}b and peer-library benchmarks in Appendix~\ref{app:oops_design}, Table~\ref{tab:app_oops_design}).
    \textbf{b,} Whole-call DRAM traffic and realized Roofline arithmetic intensity ($\text{FLOP/B}$; Figure~\ref{fig:oops_benchmarks}a) at $N = 512, S = 16{,}384$.}
    \label{tab:oops_contracts}
    \footnotesize
    \renewcommand{\arraystretch}{1.15}
    \setlength{\tabcolsep}{0pt}
    {\raggedright\textbf{a} \textbf{Training latency and incremental peak HBM across standard and long-context scales}\par}
    \begin{tabular*}{\linewidth}{@{\extracolsep{\fill}}l r r r r r r r@{}}
        \toprule
        & & \multicolumn{3}{c}{\textbf{Forward+VJP Latency (ms)}} & \multicolumn{3}{c}{\textbf{Incremental Peak HBM (GiB)}} \\
        \cmidrule(lr){3-5} \cmidrule(lr){6-8}
        \textbf{Operator} & \textbf{Scale} & \textbf{Eager} & \textbf{Compile} & \textbf{\oops{}} & \textbf{Eager} & \textbf{Compile} & \textbf{\oops{}} \\
        \midrule
        \multirow{2}{*}{Asymmetric \texttt{TriMul} ($c_z{=}512, c_h{=}128$)}
         & $512$  & $40.06$ & $16.36$ & $\mathbf{11.50}^{\ast}$ & $3.69$ & $2.00$ & $\mathbf{1.38}$ \\
         & $2048$ & $814.90$ & $342.39$ & $\mathbf{189.91}^{\ast}$ & $59.06$ & $32.03$ & $\mathbf{22.03}$ \\
        \addlinespace
        \multirow{2}{*}{Full \texttt{TriAttn} ($c_z{=}512, 4\text{h}{\times}32$)}
         & $512$  & $32.08$ & $18.31$ & $\mathbf{13.57}^{\ast}$ & $5.44$ & $3.39$ & $\mathbf{1.38}$ \\
         & $2048$ & OOM & OOM & $\mathbf{379.54}^{\ast}$ & OOM & OOM & $\mathbf{22.03}$ \\
        \addlinespace
        \multirow{2}{*}{\texttt{PairBias Attn} ($c_s{=}384, c_z{=}512, B_d{=}4$)}
         & $512$  & $6.75$ & $\mathbf{2.60}$ & $5.45^{\dagger}$ & $1.52$ & $0.52$ & $\mathbf{0.30}$ \\
         & $2048$ & $89.06$ & $23.65$ & $\mathbf{23.17}^{\dagger}$ & $24.06$ & $8.27$ & $\mathbf{4.21}^{\dagger}$ \\
        \addlinespace
        \multirow{2}{*}{MSA \texttt{PWA} ($S{=}16{,}384, c_m{=}64$)}
         & $2048$ & OOM & $336.82$ & $\mathbf{289.35}$ & OOM & $36.41$ & $\mathbf{12.13}$ \\
         & $4096$ & OOM & OOM & $\mathbf{897.30}$ & OOM & OOM & $\mathbf{32.46}$ \\
        \addlinespace
        \multirow{2}{*}{MSA \texttt{OPM} ($S{=}16{,}384, c_{\text{opm}}{=}32$)}
         & $2048$ & OOM & $\mathbf{1{,}836.0}$ & $2{,}505.2$ & OOM & $28.25$ & $\mathbf{16.00}$ \\
         & $4096$ & OOM & OOM & $\mathbf{10{,}000}$ & OOM & OOM & $\mathbf{40.00}$ \\
        \addlinespace
        \multirow{2}{*}{\texttt{Categorical MSA} ($S{=}16{,}384, V{=}72$)}
         & $512$  & $19.29$ & $13.19$ & $\mathbf{11.89}$ & $5.00$ & $3.13$ & $\mathbf{1.35}$ \\
         & $2048$ & $71.50$ & $48.91$ & $\mathbf{39.07}$ & $20.00$ & $12.50$ & $\mathbf{5.41}$ \\
        \addlinespace
        \multirow{2}{*}{\texttt{Pair MoE} ($1{+}64$, $\text{top-}7, c_z{=}512$)}
         & $512$  & $245.62$ & Timeout & $\mathbf{65.11}^{\ddagger}$ & $15.60$ & Timeout & $\mathbf{3.07}^{\ddagger}$ \\
         & $2048$ & OOM & Timeout & $\mathbf{1{,}056.1}^{\ddagger}$ & OOM & Timeout & $\mathbf{36.31}^{\ddagger}$ \\
        \addlinespace
        \multirow{2}{*}{\texttt{MSA MoE} ($1{+}64$, $S{=}16{,}384, c_m{=}64$)}
         & $512$  & $1{,}185.3$ & Timeout & $\mathbf{236.58}^{\ddagger}$ & $69.42$ & Timeout & $\mathbf{12.05}^{\ddagger}$ \\
         & $2048$ & OOM & Timeout & $\mathbf{945.11}^{\ddagger}$ & OOM & Timeout & $\mathbf{48.03}^{\ddagger}$ \\
        \addlinespace
        \multirow{2}{*}{\texttt{Smooth-lDDT} (1AON, 3D tile-AABB)}
         & $4\text{k}\;(8)$ & $867.64$ & $845.56$ & $\mathbf{2.11}^{\S}$ & $5.64$ & $5.69$ & $\mathbf{0.001}$ \\
         & $8\text{k}\;(8)$ & $3{,}491.8$ & $3{,}403.0$ & $\mathbf{5.61}^{\S}$ & $22.56$ & $22.19$ & $\mathbf{0.001}$ \\
        \bottomrule
    \end{tabular*}
    \par\vspace{5pt}

    {\raggedright\textbf{b} \textbf{Nsight Compute whole-call DRAM traffic and Roofline intensity ($N = 512, S = 16{,}384$)}\par}
    \begin{tabular*}{\linewidth}{@{\extracolsep{\fill}}l r r r r r r r@{}}
        \toprule
        & \multicolumn{3}{c}{\textbf{Forward DRAM (GB)}} & \multicolumn{3}{c}{\textbf{Training DRAM (GB)}} & \textbf{Intensity (FLOP/B)} \\
        \cmidrule(lr){2-4} \cmidrule(lr){5-7} \cmidrule(l){8-8}
        \textbf{Operator} & \textbf{Eager} & \textbf{Compile} & \textbf{\oops{}} & \textbf{Eager} & \textbf{Compile} & \textbf{\oops{}} & \textbf{Eager $\to$ \oops{}} \\
        \midrule
        Asymmetric \texttt{TriMul} & $13.45$ & $7.57$ & $\mathbf{1.88}$ & $47.80$ & $21.30$ & $\mathbf{8.18}$ & $25.5 \to \mathbf{183.0}$ (I) \,/\, $\mathbf{126.0}$ (T) \\
        Full \texttt{TriAttn}$^{\parallel}$ & $10.76$ & $6.32$ & $\mathbf{3.09}$ & $38.58$ & $17.48$ & $\mathbf{13.12}$ & $19.7 \to \mathbf{57.8}$ (T) \\
        MSA \texttt{PWA} & $41.71$ & $24.44$ & $\mathbf{12.22}$ & $112.37$ & $\mathbf{58.66}$ & $72.15$ & $18.2 \to \mathbf{62.0}$ (I) \\
        MSA \texttt{OPM} & $39.09$ & $22.63$ & $\mathbf{16.50}$ & $106.44$ & $\mathbf{65.09}$ & $84.59$ & $233.8 \to \mathbf{553.8}$ (I) \\
        \bottomrule
    \end{tabular*}
    {\raggedright\scriptsize $^{\ast}$Peer training: \cueq{} runs \texttt{TriMul} in $14.83/260.58\,\text{ms}$ ($N{=}512/2{,}048$), and OpenDDE-Kernel runs full \texttt{TriAttn} in $27.08\,\text{ms}$ ($N{=}512$; Graph \oops{} $11.94\,\text{ms}$) and OOMs at $N{=}2{,}048$.
    $^{\dagger}$\texttt{PairBias} $N{=}512$ CUDA Graph time is $\mathbf{2.00\,\text{ms}}$ ($5.96\,\text{ms}$ at $N{=}1{,}024$); $N{=}2{,}048$ forward HBM is $+0.137$ vs.\ $+4.13\,\text{GiB}$ \texttt{compile} ($30.1\times$ lower), scaling to $N{=}4{,}096$ ($90.41\,\text{ms}, +16.75\,\text{GiB}$).
    $^{\ddagger}$\oops{} with \texttt{fullgraph} compilation (uncompiled \oops{} eager: $75.79/1{,}236.5\,\text{ms}$ Pair MoE, $328.06/1{,}330.5\,\text{ms}$ MSA MoE; native \texttt{compile} $>420\,\text{s}$ timeout).
    $^{\S}$Scale $A\;(B_d)$ on 1AON; 2D-tiled \texttt{Atom Window} ($C{=}64$) trains $1.68{\times}\text{--}2.97{\times}$ faster than \texttt{compile} ($0.67/1.06/2.46\,\text{ms}$ at $N{=}512/1{,}024/2{,}048$).
    $^{\parallel}$Materialized-logit \texttt{TriAttn} control transfers $22.96\,\text{GB}$ forward and $62.73\,\text{GB}$ training DRAM ($12.1\,\text{FLOP/B}$).\par}
\end{table}

%% file: sections/04_training.tex
\section{Training}
\label{sec:training}
\label{sec:pretrain}
\label{sec:stage2}
\label{sec:midtrain}

Training a unified biomolecular structure prediction model presents unique challenges arising from differences in data availability and learning dynamics across molecular modalities~\citep{abramson2024alphafold3,bytedance2025protenix,zhou2025seedfold}.
In addition to the architectural considerations discussed in Section~\ref{sec:arch}, we develop an adaptive training strategy that dynamically adjusts the contribution of different molecular systems throughout training.
This section details our data construction and adaptive sampling pipeline (Section~\ref{sec:data_adr}), head-wise Muon--AdamW optimizer (Section~\ref{sec:objectives_optim}), two-stage training curriculum (Section~\ref{sec:curriculum}), and resulting token-learning efficiency (Section~\ref{sec:token_efficiency}).

\subsection{Data Construction and Sampling}
\label{sec:data_adr}
\label{sec:data_firewall}

\subsubsection{Data Construction}
Training examples are curated from four complementary experimental and distillation corpora with base mixture shares of $70\%$, $20\%$, $5\%$, and $5\%$ prior to adaptive domain reweighting (Table~\ref{tab:training_data_adr}):
\begin{itemize}[leftmargin=1.5em, topsep=2pt, itemsep=2.5pt]
    \item \textbf{Experimental PDB (70\% base share):} Curated biological assemblies~\citep{berman2000pdb,bytedance2025protenix} spanning three monomer and six biomolecular interface domains, filtered by experimental resolution and chain count, with free ions and PoseBusters~\citep{buttenschoen2024posebusters} benchmark entries excluded and direct receptor contact required on single-chain ligand complexes.
    \item \textbf{MGnify-long (20\% base share):} Quality-audited metagenomic monomer structures~\citep{jumper2021alphafold,richardson2023mgnify,openfold3preview2_2026} bundled with precomputed MSAs and up to four structural templates to broaden sequence and fold coverage beyond experimentally resolved families.
    \item \textbf{AFDB Swiss-Prot (5\% base share):} High-confidence monomer predictions from AlphaFoldDB~\citep{varadi2024afdb} clustered at $40\%$ sequence identity~\citep{steinegger2017mmseqs2}, with locally uncertain residues ($\text{pLDDT} < 50$) masked as unresolved during coordinate supervision.
    \item \textbf{BindingDB-core (5\% base share):} High-affinity single-chain protein--ligand complexes ($\le 100\,\text{nM}$)~\citep{liu2025bindingdb} filtered by global interface confidence and RDKit~\citep{landrum2024rdkit} steric-clash validity, masking low-confidence receptor residues ($\text{pLDDT} < 50$) while retaining intact ligand coordinates.
\end{itemize}

\input{tables/training_data_adr.tex}

\subsubsection{Data Sampling}
\label{sec:adr}

\textbf{Cropping.}
Within each sampled assembly, token windows are cropped to $512$ tokens in Stage~1 and $768$ tokens in Stage~2 using contiguous, spatial, and spatial-interface ($< 15\,\angstrom$ inter-chain contact center) cropping strategies~\citep{abramson2024alphafold3,bytedance2025protenix}.
Prior to featurization, a deterministic dynamic-programming alignment pass rounds underfilled crops down to multiples of $16$ tokens for Tensor Core efficiency while preserving short peptide chains ($< 16$ residues), intact ligands, spatial crop centers, and at least five resolved atoms.

\textbf{Adaptive Domain Rebalancing (ADR).}
Across biomolecular modalities, training domains differ substantially in both data abundance and convergence speed.
Static data weights cannot adapt to this dynamic multi-task learning process~\citep{xie2023doremi,salmani2025vaerma}: fixed sampling mixtures either under-update slower-converging or lower-resource modalities---preventing routed expert pathways from specializing---or distort the empirical risk objective when rare domains are naively oversampled.

To accommodate these heterogeneous learning dynamics without biasing optimization, \ofold{} employs closed-loop \textbf{Adaptive Domain Rebalancing} (\adr{}), instantiating Variance-Aware (VA) sampling and ERM-Aware (ERMA) weighting~\citep{salmani2025vaerma} across structural domains $d \in \{1, \dots, 9\}$ (mapping Experimental PDB across all nine domains, MGnify-long and AFDB Swiss-Prot to protein monomers, and BindingDB-core to protein--ligand interfaces under native base proportions $\pi_d$ with $\sum_{d=1}^9 \pi_d = 1$) to dynamically adjust both training data proportions and domain-specific loss weights according to gradient statistics and learning progress.
\adr{} separates \emph{how often a domain is sampled} ($q_d$) from \emph{how much weight it carries in the training objective} ($a_d$): VA increases the sampling probability $q_d$ of domains whose samples induce high step-to-step parameter-update variance, while ERMA smoothly adjusts domain risk multipliers $w_d$ and rescales each sample's loss by the importance ratio $a_d / q_d$ so gradient expectations remain strictly unbiased with respect to target objective share $a_d$:
\begin{equation}
    a_d = \frac{\pi_d w_d}{\sum_{j=1}^9 \pi_j w_j}, \qquad L_d(x) = \frac{a_d}{q_d} L_{\text{str}}(x). \label{eq:adr_importance}
\end{equation}
After one warmup epoch ($128$ updates, $16{,}384$ complexes) at $w_d = 1$ and $q_d = \pi_d$, \adr{} runs a read-only calibration probe every $128$ steps over $446$ held-out complexes strictly PDB-disjoint from all training sets, allocated across domains via Neyman variance allocation~\citep{neyman1934allocation} ($3\text{--}4$ read-only forward--backward passes per GPU across $128$ ranks, or $2.7\%$ sample overhead).

Measuring update variance under our matrix-orthogonalized Muon optimizer (Eq.~\eqref{eq:muon_update}) requires looking at \emph{actual parameter steps} rather than raw gradient norms $\|\bm{g}_x\|_2^2$: because Newton--Schulz orthogonalization normalizes singular values toward unity, a large gradient aligned with the existing running momentum $\bm{M}_0 = \bm{B}_{t-1}$ produces little change in the post-orthogonalization step, whereas a rare-domain sample introducing a new geometric direction orthogonal to $\bm{M}_0$ induces a large parameter update even when its raw gradient norm is modest.
Holding model and optimizer states read-only, VA therefore measures how much adding a probe sample's gradient $\bm{g}_x = \nabla_{\bm{\theta}}L_{\text{str}}(x)$ perturbs the actual one-step Muon--AdamW parameter update $\Delta_\omega$ around $\bm{M}_0$ at global batch $B = 128$:
\begin{equation}
    v_x = \left\|\Delta_\omega\!\left(\bm{M}_0 + \frac{\bm{g}_x}{B}\right) - \Delta_\omega(\bm{M}_0)\right\|_2^2, \qquad
    q_d = (1 - \rho)\frac{a_d \sqrt{\max(m_d, \varepsilon)}}{\sum_{j=1}^9 a_j \sqrt{\max(m_j, \varepsilon)}} + \rho \pi_d, \label{eq:va_probe}
\end{equation}
where $m_d \leftarrow 0.9 m_d + 0.1 \bar{v}_d$ tracks smoothed domain step variance and $\rho = 0.1$ ($\varepsilon = 10^{-12}$) preserves a $10\%$ native-prior sampling floor.
On the same probe statistics, ERMA balances within-domain loss variance $s_d^2$ against global ERM risk drift $G$ (driven by domain mean losses $\mu_d$) in \texttt{FP64} precision:
\begin{equation}
    G = \sum_{j=1}^9 \pi_j (1 - w_j)\mu_j, \qquad
    u_d = w_d \exp\!\left(\gamma_1 \pi_d G \mu_d - \gamma_2 \pi_d w_d s_d^2\right), \qquad
    w_d^{\text{new}} = \operatorname{clip}\!\left(\frac{u_d}{Z},\, 0.25,\, 4.0\right), \label{eq:erma_update}
\end{equation}
where normalizer $Z > 0$ is solved so that $\sum_{d=1}^9 \pi_d w_d^{\text{new}} = 1$ holds after clipping;
we set $(\gamma_1, \gamma_2) = (0.01, 0.05)$ in Stage~1 and increase adaptation speed tenfold to $(0.10, 0.50)$ in Stage~2 so domain weights rapidly re-equilibrate when $\text{crop} = 768$ shifts multi-chain interface loss scales.

\subsection{Optimizer}
\label{sec:objectives_optim}
\label{sec:pretrain_hparams}
\label{sec:muon}
\label{sec:routing_discussion}
\label{sec:stage2_confidence}

To halve structure optimizer-state HBM from ${\sim}19.4\,\text{GiB}$ to ${\sim}9.7\,\text{GiB}$ while improving spectral conditioning across widened pair, atom, and routed expert matrices, we optimize \ofold{} with a hybrid \textbf{head-wise Muon\textendash{}AdamW} scheme~\citep{jordan2024muon,liu2025muonscaling,loshchilov2019adamw}.
Trainable parameters ($2{,}425.9\text{M}$ on the structure path in Stage~1; $2{,}456.8\text{M}$ in Stage~2 including the $30.9\text{M}$ Confidence module) are partitioned into two disjoint groups sharing learning rate $\eta$, decoupled weight decay $\lambda = 10^{-8}$, and global gradient-norm clipping at $10.0$:
\begin{enumerate}[leftmargin=1.6em, topsep=2pt, itemsep=2.5pt]
    \item \textbf{Head-Wise Muon Group (95.3\% of structure parameters, 2,311.7M):} Covers all shared and routed expert weight matrices and hidden 2D linear projections (triangle multiplication, OPM, pair-bias, recycle, atom--token transfer, conditioning, attention $V$ and $O$, and single-key GlobalAttention $K$, with Stage~2 Confidence Pairformer hidden matrices partitioned analogously).
    Rather than orthogonalizing fused multi-head query and key projections as monolithic matrices---which mixes singular vectors across attention heads---we slice multi-head $Q$ and $K$ weights along output rows into independent $(d_h, d_{\text{model}})$ per-head submatrices ($2{,}520$ subspaces across the structure path) so each attention head maintains an orthogonal geometric subspace.
    Each matrix $\bm{\Theta}$ stores only a single first-moment Nesterov buffer $\bm{B}_t$ and updates via
    \begin{align}
        \bm{B}_t &= \mu_m \bm{B}_{t-1} + (1 - \mu_m)\bm{G}_t, \qquad \tilde{\bm{B}}_t = (1 - \mu_m)\bm{G}_t + \mu_m \bm{B}_t, \nonumber \\
        \bm{\Theta}_t &= (1 - \eta \lambda)\bm{\Theta}_{t-1} - \eta s_{m,n}\,\operatorname{NS}_5\!\left(\tilde{\bm{B}}_t\right), \label{eq:muon_update}
    \end{align}
    where $\mu_m = 0.95$, $s_{m,n} = 0.2\sqrt{\max(m, n)}$ matches update RMS across rectangular $(m, n)$ shapes~\citep{liu2025muonscaling}, and $\operatorname{NS}_5(\cdot)$ runs five quintic Newton--Schulz iterations $(3.4445, -4.7750, 2.0315)$~\citep{jordan2024muon} with FP32-accumulated Gram products independently per expert and per head (skipping routed experts with zero global-batch assignments).
    \item \textbf{Auxiliary AdamW Group (4.7\% of structure parameters, 114.2M):} Updates non-matrix and scale-sensitive parameters---MoE routers, AdaptiveLayerNorm projections~\citep{peebles2023dit,abramson2024alphafold3}, sigmoid and MSA row-wise gates, scalar normalization parameters, input embeddings, and output heads---via two-moment FP32 AdamW with $(\beta_1, \beta_2) = (0.9, 0.95)$ and $\varepsilon = 10^{-8}$.
\end{enumerate}

\subsection{Training Stages}
\label{sec:curriculum}
\label{sec:stage2_context}
\label{sec:stage2_msa_gate}
\label{sec:stage2_edr}

\ofold{} follows a two-stage training curriculum consisting of pre-training and mid-training~\citep{abramson2024alphafold3,bytedance2025protenix} (Table~\ref{tab:training_schedule}).
During pre-training, the model learns multimodal structural representations and develops expert specialization across diverse molecular environments.
Mid-training extends the context length and introduces additional mechanisms for adaptive evolutionary information aggregation, global structural refinement, and confidence estimation.
Both stages are conducted on $128$ NVIDIA H200 GPUs with a global batch size of $128$ complexes (one complex per GPU).
Across both training stages, \adr{} dynamically regulates the contribution of each molecular domain to the training objective through importance weighting (Eq.~\eqref{eq:adr_importance}).
The model is optimized without auxiliary bond-length~\citep{abramson2024alphafold3} or expert load-balancing~\citep{fedus2022switch} losses.

\input{tables/training_schedule.tex}

\textbf{Stage~1: Foundational Structure and Expert Specialization (crop = 512).}
Stage~1 trains the widened OFormer backbone and all $112$ OFormer layers from scratch at $N_{\text{crop}} = 512$ with a large per-complex diffusion batch ($B_d = 64$, evaluated in $4$-sample micro-chunks), warming up linearly over $1{,}000$ steps to $\eta = 10^{-3}$ and branching to Stage~2 at update~$17{,}600$ ($1.15\text{B}$ trunk tokens).
During Stage~1, $\text{OPM}$ row weights remain uniform ($w_r = 1$), the diffusion token transformer runs in a single pass ($D = 1$), and the Confidence module remains frozen.
Deferring these three modules serves three purposes: (i)~keeping uniform alignment weights until query--homolog trunk representations stabilize prevents noisy early residuals from suppressing distant homologs; (ii)~omitting recurrent $24$-block token-core passes avoids extra denoiser FLOPs while local covalent stereochemistry is forming; and (iii)~freezing Confidence avoids running $20$-step online label rollouts against non-stationary early denoiser trajectories.

\textbf{Stage~2: Long-Context Assembly and Joint Module Activation (crop = 768).}
Stage~2 initializes from the Stage~1 checkpoint at update~$17{,}600$, expands context length to $N_{\text{crop}} = 768$ ($B_d = 32$), resets optimizer moments, and trains for $8{,}000$ updates ($0.79\text{B}$ trunk tokens) under a $750$-step linear warmup to $10^{-3}$ followed by cosine decay~\citep{loshchilov2017sgdr} toward $10^{-4}$.
To preserve expert specialization across the stage boundary, we transfer the Stage~1 EMA model weights ($\mu = 0.999$) \emph{jointly} with all $224$ synchronized EMA router bias buffers ($\bar{\bm{b}}^{\text{global}}$ and $\bar{\bm{b}}^{\text{group}}$ across all $112$ OFormer layers) and \adr{} domain state, and activate three modules simultaneously:
\begin{itemize}[leftmargin=1.5em, topsep=2pt, itemsep=2.5pt]
    \item \textbf{Query-conditioned MSA gating:} Activated with a zero-initialized final scoring projection so $w_r = 1$ identically at step~$0$ (Eqs.~\eqref{eq:msa_row_weights}--\eqref{eq:gated_opm}); row and query descriptors are mean-pooled across valid polymer columns in $128$-row activation-checkpointed~\citep{chen2016checkpointing} micro-chunks with FP32 accumulation to avoid materializing an $S \times N \times 32$ buffer.
    \item \textbf{Early Diffusion Recycling (\edr{}):} Activated in the high-noise docking regime ($\sigma \ge 16\,\angstrom$) with zero-initialized feedback weights $\bm{W}_{\text{edr}} = \mathbf{0}$ (Eqs.~\eqref{eq:edr_pass}--\eqref{eq:edr_stopgrad}), ensuring exact step-$0$ functional equivalence to the Stage~1 EMA predictor and preventing transient gradient spikes into converged MoE routers.
    At each step, all DDP ranks sample a shared high-noise loop depth $D_t \sim \mathcal{U}\{1, \dots, 10\}$ ($\EE[D_t] = 5.5$) and sort each complex's $B_d = 32$ noise draws into $[\sigma_b < 16\,\angstrom,\; \sigma_b \ge 16\,\angstrom]$ order before slicing four tail-merged $8$-sample micro-chunks---keeping $512$-channel atom-encoder and decoder calls fixed at $4$, running pure low-noise chunks in a single pass ($D = 1$), and bounding expected token-core passes to $1 + 0.212 \times 4.5 = 1.95$ per draw.
    \item \textbf{Confidence module:} Unfrozen and trained jointly on online $20$-step diffusion mini-rollouts ($D_{\text{mini}} = 4$ at $\hat{\sigma}_t \ge 16\,\angstrom$ and $D = 1$ below $16\,\angstrom$), detaching trunk states and rollout coordinates via $\operatorname{stopgrad}$ so ranking supervision never perturbs structure representations, and scaling confidence cross-entropy by $10^{-4}$ so freshly initialized heads do not dominate global gradient clipping.
\end{itemize}

\subsection{Token Efficiency}
\label{sec:token_efficiency}

Training efficiency is an important consideration in scaling biomolecular structure prediction models~\citep{hoffmann2022chinchilla,zhou2025seedfold,opendde2026}.
However, direct comparisons across existing models are complicated by differences in batch size, crop length, and training schedules.
To facilitate comparison, we quantify the cumulative number of molecular tokens presented to the representation backbone throughout training.
For a multi-stage training procedure, the total training token budget is estimated as
\begin{equation}
    T_{\text{trunk}} = \sum_{s} N_{\text{samples},s}\, N_{\text{crop},s} = \sum_{s} B_s\, S_s\, N_{\text{crop},s}, \label{eq:trunk_tokens}
\end{equation}
where $B_s$ denotes the global batch size (complexes per update), $S_s$ the number of optimizer steps, and $N_{\text{crop},s}$ the token crop budget in stage~$s$ ($N_{\text{samples},s} = B_s S_s$).
Under Eq.~\eqref{eq:trunk_tokens}, \ofold{} consumes $1.15\text{B}$ trunk tokens in Stage~1 ($B = 128$, $17{,}600$ steps at $N_{\text{crop}} = 512$) and $0.79\text{B}$ trunk tokens in Stage~2 ($B = 128$, $8{,}000$ steps at $N_{\text{crop}} = 768$), totaling \textbf{1.94B} trunk tokens across $25{,}600$ updates ($3.28\text{M}$ cropped complexes; Table~\ref{tab:training_schedule}).

\begin{figure}[!htb]
    \centering
    \includegraphics[width=0.98\linewidth]{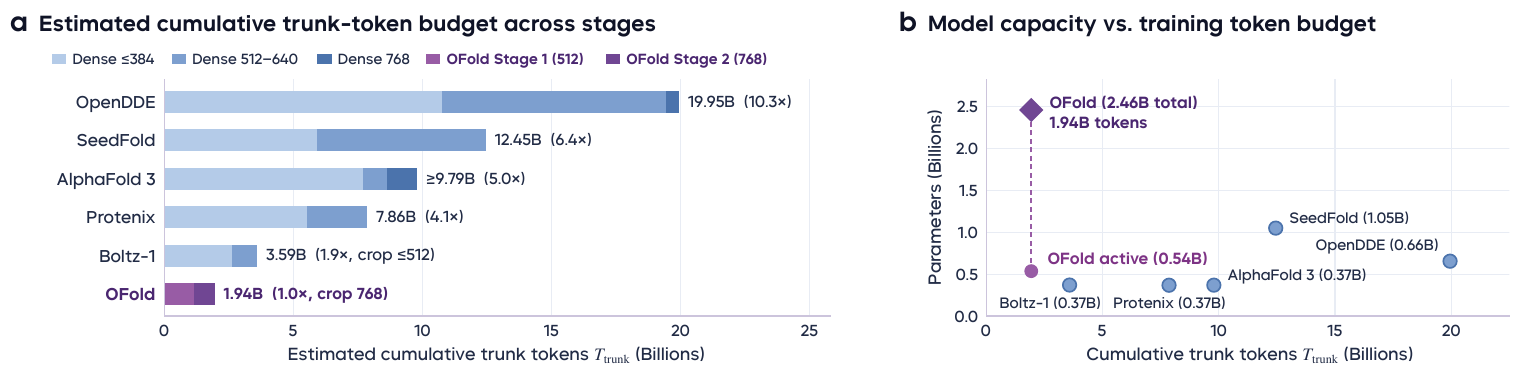}
    \caption{\textbf{Model capacity and training token efficiency.}
    \textbf{a}, Estimated cumulative training tokens across six all-atom structure prediction models, stratified by crop length and calculated from publicly reported training schedules~\citep{abramson2024alphafold3,wohlwend2024boltz1,bytedance2025protenix,zhou2025seedfold,opendde2026}.
    \textbf{b}, Total model parameters versus cumulative training tokens. \ofold{} scales to $2.46$ billion parameters, with $536$ million active parameters per position, while requiring a training budget of only $1.94$ billion tokens.}
    \label{fig:token_efficiency}
\end{figure}

We compare the training token budget of \ofold{} with those of five representative all-atom structure prediction models, including AlphaFold~3~\citep{abramson2024alphafold3}, Boltz-1~\citep{wohlwend2024boltz1}, Protenix~\citep{bytedance2025protenix}, SeedFold~\citep{zhou2025seedfold}, and OpenDDE~\citep{opendde2026}, based on their publicly reported training schedules (Figure~\ref{fig:token_efficiency}a).
Despite having $2.46$ billion parameters and supporting training contexts of up to $768$ tokens, \ofold{} achieves competitive or superior predictive performance using substantially fewer training tokens than existing models (Figure~\ref{fig:token_efficiency}b).
In particular, \ofold{} uses approximately $25\%$ of the training tokens of Protenix, $16\%$ of SeedFold, and $10\%$ of OpenDDE.

These results suggest that increasing model capacity can be compatible with improved training token efficiency in biomolecular structure prediction.
The co-design of OFormer, \adr{}, \edr{}, and \oops{} provides a promising approach to scaling biomolecular foundation models through adaptive resource allocation and efficient geometric computation.

%% file: tables/training_data_adr.tex
\begin{table}[t]
    \centering
    \caption{\textbf{Training data composition and filtering criteria.}
    Base sampling shares, corpus scale, and key filtering rules across the four training datasets of \ofold{}.}
    \label{tab:training_data_adr}
    \footnotesize
    \begin{tabular}{@{}l r l l@{}}
        \toprule
        \textbf{Training Data} & \textbf{Base Share} & \textbf{Scale} & \textbf{Key Filtering Criteria} \\
        \midrule
        Experimental PDB~\citep{berman2000pdb} & $70.0\%$ & $166{,}066$ assemblies &
        \begin{tabular}[t]{@{}l@{}}
            Resolution $\le 4.5\,\angstrom$, $\le 20$ chains; \\
            Date-cutoff filtered, PoseBusters excluded
        \end{tabular} \\
        \addlinespace
        MGnify-long~\citep{richardson2023mgnify,openfold3preview2_2026} & $20.0\%$ & $16.07\text{M}$ monomers &
        \begin{tabular}[t]{@{}l@{}}
            Quality-audited AF2 MGYP distillation; \\
            Bundled with MSA and $\le 4$ pre-cutoff templates
        \end{tabular} \\
        \addlinespace
        AFDB Swiss-Prot~\citep{varadi2024afdb} & $5.0\%$ & $503{,}461$ monomers &
        \begin{tabular}[t]{@{}l@{}}
            $40\%$ sequence-clustered, global $\text{pLDDT} \ge 70$; \\
            Residues with local $\text{pLDDT} < 50$ loss-masked
        \end{tabular} \\
        \addlinespace
        BindingDB-core~\citep{liu2025bindingdb} & $5.0\%$ & $121{,}863$ complexes &
        \begin{tabular}[t]{@{}l@{}}
            Affinity $\le 100\,\text{nM}$, $\text{pTM} > 0.80$, $\le 1{,}536$ tokens; \\
            RDKit $\text{vdW} \ge 0.75$, local $\text{pLDDT} < 50$ loss-masked
        \end{tabular} \\
        \bottomrule
    \end{tabular}
\end{table}

%% file: tables/training_schedule.tex
\begin{table}[htb]
    \centering
    \caption{\textbf{Two-stage training curriculum and hyperparameters of \ofold{}.}
    Pre-training establishes the structural representations and expert routing patterns at a crop length of $512$ tokens. Mid-training extends the crop length to $768$ tokens and activates query-conditioned MSA gating, Early Diffusion Recycling (\edr{}), and the confidence module.}
    \label{tab:training_schedule}
    \footnotesize
    \begin{tabular}{@{}l c c@{}}
        \toprule
        \textbf{Hyperparameter / Module} & \textbf{Stage 1 (Pre-training)} & \textbf{Stage 2 (Mid-training)} \\
        \midrule
        Initialization & Random & Stage~1 EMA weights \& router biases \\
        Token crop length ($N_{\text{crop}}$) & $512$ & $768$ \\
        Global batch size ($B$) & $128$ ($1$ complex / GPU) & $128$ ($1$ complex / GPU) \\
        Diffusion samples per complex ($B_d$) & $64$ & $32$ \\
        Trunk recycles ($N_{\text{cycle}}$) & $\mathcal{U}\{1, \dots, 10\}$ & $\mathcal{U}\{1, \dots, 10\}$ \\
        Maximum MSA depth ($S$) & $16{,}384$ & $16{,}384$ \\
        Training steps (schedule horizon) & $17{,}600$ ($20{,}000$) & $8{,}000$ ($15{,}000$) \\
        Training complexes & $2.25\text{M}$ & $1.02\text{M}$ \\
        Trunk-token budget & $1.15\text{B}$ & $0.79\text{B}$ ($1.94\text{B}$ cumulative) \\
        \midrule
        Optimizer & \multicolumn{2}{c}{Head-wise Muon ($\mu_m = 0.95$) $+$ AdamW ($\beta_1 = 0.9, \beta_2 = 0.95$)} \\
        Weight decay / grad clip / EMA & \multicolumn{2}{c}{$\lambda = 10^{-8}$ \,/\, global norm $10.0$ \,/\, $\mu = 0.999$} \\
        Learning-rate schedule & Constant $10^{-3}$ & Cosine $10^{-3} \to 10^{-4}$ \\
        Linear warmup steps & $1{,}000$ & $750$ \\
        \adr{} adaptation rates $(\gamma_1, \gamma_2)$ & $(0.01, 0.05)$ & $(0.10, 0.50)$ \\
        \adr{} probe interval \& floor & \multicolumn{2}{c}{Every $128$ steps, smoothing floor $\rho = 0.1$} \\
        \midrule
        MSA row-wise gate & Disabled ($w_r = 1$) & Enabled ($\lambda = 0.1$) \\
        Early Diffusion Recycling (\edr{}) & Disabled ($D = 1$) & Enabled at $\sigma \ge 16\,\angstrom$ ($D_t \sim \mathcal{U}\{1, \dots, 10\}$) \\
        Confidence module (loss weight) & Frozen ($0$) & Jointly trained ($20$-step rollout, $10^{-4}$) \\
        Structure \& router losses & \multicolumn{2}{c}{$\alpha_{\text{diff}} = 4.0$, $\alpha_{\text{dist}} = 0.03$, $\lambda_{\text{bond}} = 0$, $\lambda_{\text{bal}} = 0$} \\
        \bottomrule
    \end{tabular}
\end{table}

%% file: sections/06_evaluation.tex
\section{Evaluation}
\label{sec:eval}
\label{sec:stage1_eval}
\label{sec:stage2_eval}
\label{sec:stage2_discussion}

We systematically evaluate \ofold{} across three complementary benchmarks, examining its predictive accuracy across molecular modalities, generalization to novel molecular environments, and performance on macrocyclic complexes.
We compare two variants of \ofold{}, \ofoldmedium{} and \ofoldhigh{}, with representative all-atom biomolecular structure predictors, including AlphaFold~3~\citep{abramson2024alphafold3}, Boltz-1/2~\citep{wohlwend2024boltz1,passaro2025boltz2}, Protenix~v1~\citep{zhang2026protenixv1}, Mol-1~\citep{molence2026mol1}, and OpenDDE~v1/v2~\citep{opendde2026,openddev2_2026}.
To ensure fair head-to-head comparison across models, all methods within each benchmark are scored on the identical shared set of target interfaces for which every compared predictor produced valid structures (excluding targets omitted due to out-of-memory errors or unsupported chemical components in one or more baselines; Appendix~\ref{app:foldbench_protocol}):
\begin{itemize}[leftmargin=1.5em, topsep=2pt, itemsep=2.5pt]
    \item \textbf{FoldBench~v1.0}~\citep{xu2026foldbench} evaluates $1{,}203$ shared low-homology interfaces (out of $1{,}237$ official targets) spanning four major interaction categories: protein--protein, protein--DNA, protein--RNA, and protein--ligand interactions.
    \item \textbf{OpenBench~v1.0.0}~\citep{openbench2026,openddev2_2026} extends the evaluation to $1{,}723$ shared interfaces (out of $1{,}762$ official targets) from recently released experimental structures across the same four interaction categories.
    \item \textbf{Protein\textendash{}Macrocycle Benchmark}~\citep{yang2026macrocycle} evaluates $663$ shared post-2021 complexes (out of $683$ official targets) encompassing both nonpeptidic macrocycles and cyclic peptides, with primary ring sizes ranging from fewer than $10$ to $40$ atoms.
\end{itemize}

\subsection{Steric-Clash Evaluation Protocol}
\label{sec:eval_setup}

\begin{figure}[!htb]
    \centering
    \includegraphics[width=0.98\linewidth]{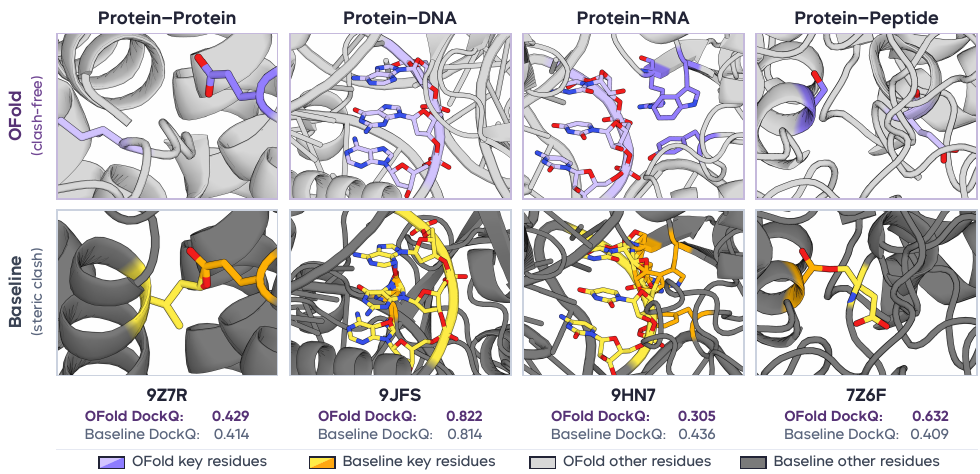}
    \caption{\textbf{Representative examples of interfacial steric clash hacking.}
    Comparison of Top-1 predictions from \ofold{} (top) and baseline models (bottom) across four classes of biomolecular complexes.
    Despite severe inter-chain atomic collisions, baseline predictions satisfy the conventional $\text{DockQ} \ge 0.23$ criterion---and in the case of 9HN7, even achieve a higher $\text{DockQ}$ score than the clash-free prediction by \ofold{}.}
    \label{fig:clash_examples}
\end{figure}

Accurate prediction of biomolecular complexes requires both the recovery of native intermolecular interactions and the preservation of physically plausible atomic geometry.
However, conventional structural accuracy metrics do not explicitly account for steric clashes between interacting molecules~\citep{buttenschoen2024posebusters}.
For example, $\text{DockQ}$~\citep{basu2016dockq,mirabello2024dockq}, a widely adopted metric for evaluating protein--protein docking, measures the fraction of native contacts ($f_{\text{nat}}$) using an upper interatomic distance cutoff of $5\,\angstrom$ without imposing a lower distance bound.
Consequently, physically unrealistic atomic overlaps can still be counted as successfully recovered native contacts, a phenomenon we refer to as \emph{steric clash hacking}.
As illustrated in Figure~\ref{fig:clash_examples}, several structures predicted by existing models exhibit severe interfacial steric clashes yet are still considered successful predictions under the conventional $\text{DockQ} \ge 0.23$ criterion.
In the case of the protein--RNA complex 9HN7, the baseline prediction even achieves a higher $\text{DockQ}$ score ($0.436$) than the clash-free prediction by \ofold{} ($0.305$), despite substantial atomic overlaps between protein side chains and RNA nucleotides.

To account for both structural accuracy and steric validity, we incorporate explicit steric-clash checks into the success criteria for each prediction task.
For polymer interfaces, we require $\text{DockQ} \ge 0.23$~\citep{basu2016dockq,mirabello2024dockq} and zero inter-chain heavy-atom clashes as assessed by OpenStructure~2.8~\citep{biasini2013openstructure}.
For protein--ligand and protein--macrocycle complexes, we require $\text{RMSD}$ (or $\text{BiSyRMSD}$) $< 2.0\,\angstrom$ and $\text{lDDT-PLI} > 0.8$~\citep{mariani2013lddt,xu2026foldbench,skrinjar2026generalization}; PoseBusters receptor-clash checks~\citep{buttenschoen2024posebusters} are additionally applied to OpenBench protein--ligand complexes and the Protein--Macrocycle Benchmark, whereas FoldBench protein--ligand complexes retain the original benchmark criteria~\citep{xu2026foldbench}.

For each target, we generate $25$ candidate structures per model using five random seeds and five diffusion samples per seed.
We report two complementary metrics to evaluate structure generation and confidence-based ranking.
Oracle evaluates the best-performing structure among the $25$ candidates, whereas Top-1 evaluates the highest-confidence structure selected by each model.
Detailed sampling configurations, chain-mapping procedures, steric-clash thresholds, and unfiltered-versus-clash-penalized comparisons are provided in Appendix~\ref{app:foldbench_protocol} (Figures~\ref{fig:app_foldbench_clash}--\ref{fig:app_macrocycle_clash}).

\subsection{OFold achieves high accuracy across molecular modalities}
\label{sec:eval_foldbench}

\begin{figure}[!htb]
    \centering
    \includegraphics[width=\linewidth]{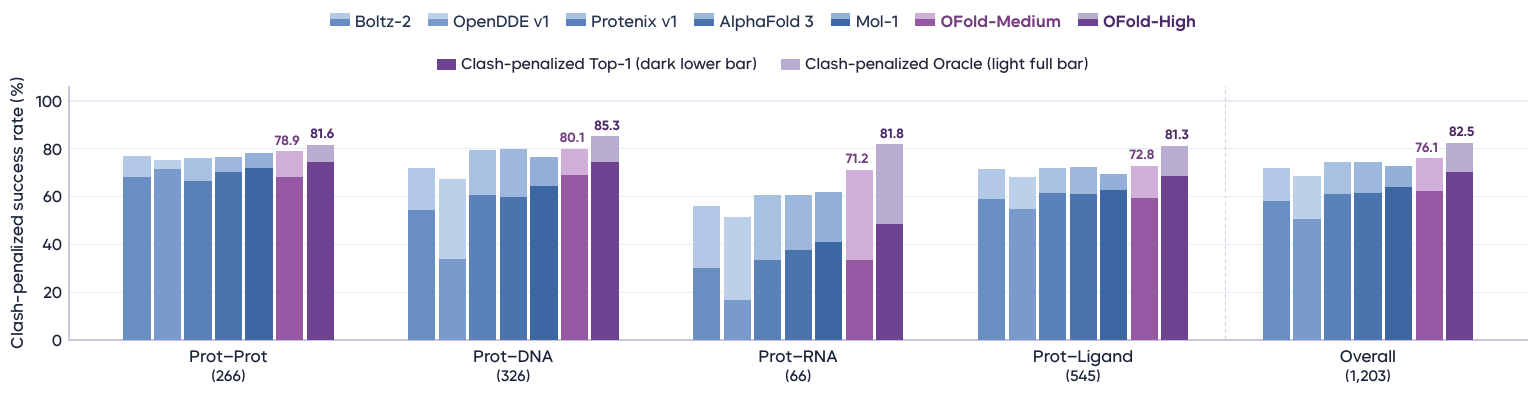}
    \caption{\textbf{Structure prediction performance across molecular modalities on FoldBench ($N = 1{,}203$ shared interfaces).}
    Success rates across four biomolecular interface classes and overall (\textbf{Overall}), requiring $\text{DockQ} \ge 0.23$ with zero OST~2.8 inter-chain heavy-atom clashes on polymer interfaces and joint $\text{RMSD} < 2\,\angstrom$ and $\text{lDDT-PLI} > 0.8$ on protein--ligand complexes. All seven predictors are evaluated on the identical shared subset of $1{,}203$ interfaces (out of $1{,}237$ official targets, excluding cases omitted due to out-of-memory errors or unsupported chemical components in one or more models). Dark and light bars represent Top-1 and Oracle success rates, respectively. Bold labels indicate the Oracle success rates of \ofoldmedium{} and \ofoldhigh{}.}
    \label{fig:foldbench_eval}
\end{figure}

\ofold{} achieves superior cross-modal interface prediction performance across FoldBench~v1.0~\citep{xu2026foldbench}.
As shown in Figure~\ref{fig:foldbench_eval}, \ofoldhigh{} achieves the highest Oracle and Top-1 success rates across all four interaction categories.
Across all $1{,}203$ shared interfaces, it reaches overall clash-penalized Oracle and Top-1 success rates of $82.5\%$ and $70.4\%$, outperforming the strongest competing baseline by $7.8$ and $6.4$ percentage points, respectively.
Notably, \ofoldmedium{} also outperforms all five competing methods in Oracle success rate across all four categories, achieving an overall success rate of $76.1\%$.

The improvements are particularly pronounced for protein--nucleic acid and protein--ligand interactions.
Compared with the strongest competing method for each task, \ofoldhigh{} improves Oracle success rates by $19.7$, $5.5$, and $9.0$ percentage points for protein--RNA, protein--DNA, and protein--ligand complexes, respectively.
Importantly, these gains are accompanied by a further improvement of $3.4$ percentage points in protein--protein structure prediction.
These results suggest that a unified model can simultaneously advance structure prediction across chemically diverse molecular systems, extending the empirical Pareto frontier across the four interaction categories evaluated.

Beyond structural accuracy, \ofold{} also exhibits improved steric validity across molecular interfaces (Appendix~\ref{app:foldbench_protocol}, Figure~\ref{fig:app_foldbench_clash}).
Enforcing the OST~2.8 polymer clash filter in Section~\ref{sec:eval_setup} reduces polymer Oracle success rates ($n = 658$) by $1.4$ and $1.5$ percentage points for \ofoldmedium{} and \ofoldhigh{} ($0.7$ and $0.8$ percentage points across all $1{,}203$ targets), compared with $3.2\text{--}10.9$ percentage points ($1.7\text{--}6.0$ overall) across external baselines.
Among Top-1 polymer predictions satisfying $\text{DockQ} \ge 0.23$, only $9.1\%$ (\ofoldmedium{}) and $8.2\%$ (\ofoldhigh{}) contain inter-chain clashes, versus $11.4\text{--}36.8\%$ for competing methods, consistent with fine-grained chemical specialization across OFormer layers (Section~\ref{sec:eval_moe_specialization}) and exact \texttt{FP32} coordinate denoising (Section~\ref{sec:precision}).
The improved steric validity may arise in part from the ability of different experts in OFormer to specialize in distinct chemical environments, enabling more accurate modeling of local atomic interactions across molecular modalities (Section~\ref{sec:eval_moe_specialization}).

\subsection{OFold generalizes to novel molecular environments}
\label{sec:eval_openbench}

\begin{figure}[!htb]
    \centering
    \includegraphics[width=\linewidth]{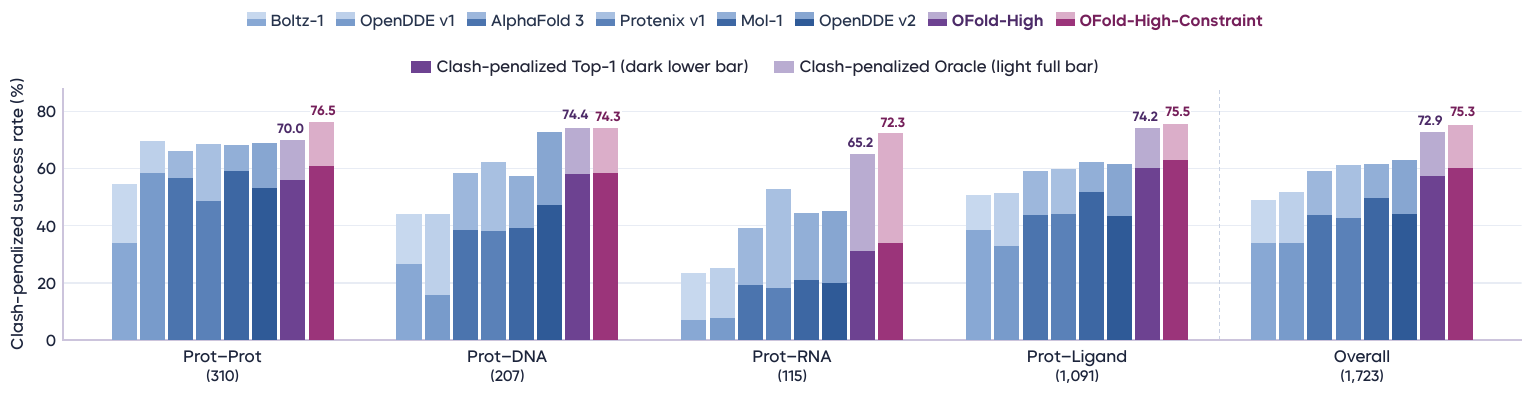}
    \caption{\textbf{Structure prediction performance across molecular modalities on OpenBench ($N = 1{,}723$ shared interfaces).}
    Clash-penalized Top-1 and Oracle success rates across four interaction categories and overall. All seven unconstrained predictors are scored on the identical shared set of $1{,}723$ interfaces (out of $1{,}762$ official targets, excluding cases failing in one or more baselines due to out-of-memory errors or unsupported chemical components; \ofoldhighconstraint{} covers $1{,}715$ of these shared interfaces, including $202$ protein--DNA and $112$ protein--RNA targets). Dark and light bars represent Top-1 and Oracle success rates, respectively. Bold labels indicate the Oracle success rates of \ofoldhigh{} and \ofoldhighconstraint{}.}
    \label{fig:openbench_eval}
\end{figure}

We next evaluate the generalization of \ofold{} on OpenBench~\citep{openbench2026,openddev2_2026} across $1{,}723$ shared molecular interfaces from recently released experimental structures.
Consistent with the results on FoldBench, unconstrained \ofoldhigh{} achieves the highest Oracle success rates among all unconstrained predictors across all four interaction categories (Figure~\ref{fig:openbench_eval}).
Overall, \ofoldhigh{} achieves clash-penalized Oracle and Top-1 success rates of $72.9\%$ and $57.4\%$, outperforming the strongest competing methods by $9.7$ and $7.8$ percentage points, respectively, with the largest Oracle gains observed on protein--RNA ($+12.2$ percentage points) and protein--ligand ($+11.8$ percentage points) complexes.
To assess performance when interface priors are specified, we additionally evaluate \ofoldhighconstraint{}, a constraint-finetuned variant conditioned at inference on reference-derived bilateral interface binding-site positions ($\le 4.5\,\angstrom$) and four farthest-point-sampled inter-chain anchor contacts per target interface.
Conditioning on these interface constraints further elevates overall clash-penalized Oracle and Top-1 success rates to $75.3\%$ and $60.2\%$ ($+2.4$ and $+2.8$ percentage points over \ofoldhigh{}), with particularly pronounced gains on multi-chain docking---lifting protein--RNA Oracle to $72.3\%$ ($+7.1$ percentage points) and protein--protein Oracle and Top-1 to $76.5\%$ and $61.0\%$ ($+6.5$ and $+4.8$ percentage points)---alongside consistent improvements on protein--ligand interfaces ($75.5\%$ Oracle and $63.1\%$ Top-1).

\begin{figure}[!htb]
    \centering
    \includegraphics[width=\linewidth]{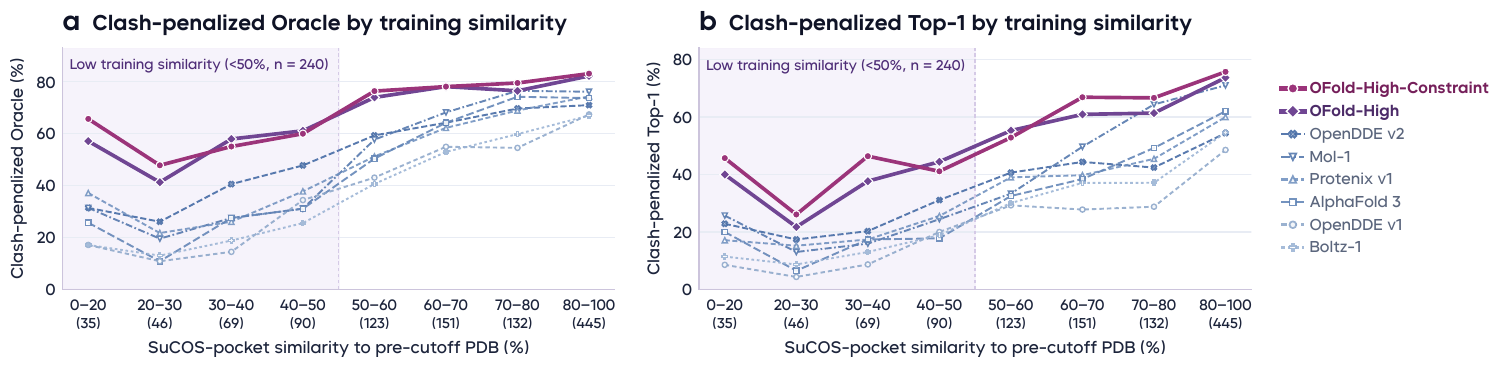}
    \caption{\textbf{Generalization to novel protein\textendash{}ligand binding environments ($n = 1{,}091$ shared interfaces).}
    \textbf{a}, Clash-penalized Oracle and \textbf{b}, Top-1 success rates ($\text{BiSyRMSD} < 2.0\,\angstrom$, $\text{lDDT-PLI} > 0.8$, and PoseBusters validity) stratified across eight Runs~N'~Poses~\citep{skrinjar2026generalization} SuCOS-pocket~\citep{leung2019sucos} similarity bins ($0\text{--}20\%$ through $80\text{--}100\%$ relative to pre-cutoff PDB complexes; shared bin sample counts across all eight predictors in parentheses, out of $1{,}129$ official targets). Shading highlights the low-similarity out-of-distribution regime ($< 50\%$, $n = 240$).}
    \label{fig:openbench_pl_sim}
\end{figure}

To further investigate generalization to novel chemical environments, we stratified all $1{,}091$ shared protein--ligand targets across eight SuCOS-pocket similarity bins~\citep{leung2019sucos,skrinjar2026generalization} in Figure~\ref{fig:openbench_pl_sim}.
Unconstrained \ofoldhigh{} achieves the highest Oracle success rate among unconstrained predictors across all eight similarity bins and the highest Top-1 success rate in seven of the eight bins, outperforming the strongest baseline in Oracle success rate by $6.1$ percentage points at high similarity ($80\text{--}100\%$), $16.6$ percentage points at low similarity ($< 50\%$), and $20.0$ percentage points in the lowest similarity bin ($0\text{--}20\%$).
Incorporating binding-site and sparse contact constraints in \ofoldhighconstraint{} yields its sharpest additional gains in novel, low-similarity binding pockets, raising clash-penalized Oracle and Top-1 success rates in the $0\text{--}20\%$ similarity bin to $65.7\%$ and $45.7\%$ while lifting overall low-similarity ($< 50\%$) Top-1 accuracy from $37.5\%$ to $40.4\%$.

The performance advantage of \ofold{} is further amplified when steric validity is taken into account (Appendix~\ref{app:foldbench_protocol}, Figure~\ref{fig:app_openbench_clash}).
Prior to clash filtering, \ofoldhigh{} and the top unfiltered baseline reach comparable nominal Top-1 rates of $68.0\%$ and $67.1\%$ (with \ofoldhighconstraint{} at $71.5\%$).
Clash checks, however, reject $34.3\%$ of that baseline's nominally successful Top-1 poses versus $15.5\%$ for \ofoldhigh{} and $15.8\%$ for \ofoldhighconstraint{}.
The gap is widest on protein--RNA interfaces, where $72.3\%$ of nominally successful Top-1 poses from the leading unfiltered baseline---and up to $86.2\%$ across other baselines---fail steric checks.
Beyond the potential contributions of the MoE architecture, one possible explanation lies in Early Diffusion Recycling (Section~\ref{sec:edr}).
By refining global intermolecular arrangements during the early stages of diffusion, \edr{} may allow subsequent denoising steps to focus on local atomic interactions, thereby reducing steric clashes at molecular interfaces.

\subsection{\texorpdfstring{OFold excels in protein\textendash{}macrocycle structure prediction}{OFold excels in protein-macrocycle structure prediction}}
\label{sec:eval_macrocycle}

Macrocycles occupy a unique chemical space between conventional small molecules and macromolecules, combining diverse chemical compositions with complex conformational constraints imposed by ring closure~\citep{driggers2008macrocycles,vinogradov2019macrocycles,yang2026macrocycle}.
Given the ability of \ofold{} to model diverse molecular interactions, we further investigate its predictive performance on molecular systems that span traditional modality boundaries.
Across $663$ shared protein--macrocycle complexes~\citep{yang2026macrocycle}, \ofoldhigh{} achieves the highest Oracle and Top-1 success rates among all nine evaluated models, reaching $46.3\%$ and $33.0\%$, respectively, outperforming the strongest competing methods by $6.3$ and $2.7$ percentage points (Figure~\ref{fig:macrocycle_eval}a; unfiltered versus clash-penalized comparisons in Appendix~\ref{app:foldbench_protocol}, Figure~\ref{fig:app_macrocycle_clash}).
These improvements extend to both nonpeptidic macrocycles and cyclic peptides, with Oracle success rates of $55.6\%$ and $23.4\%$, respectively.

\begin{figure}[!htb]
    \centering
    \includegraphics[width=\linewidth]{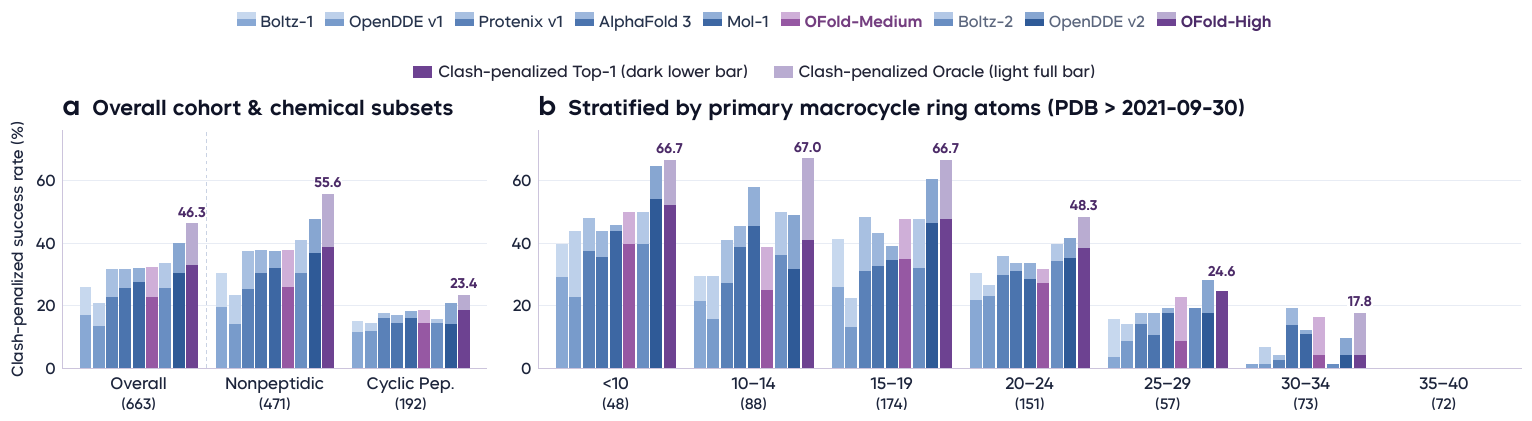}
    \caption{\textbf{Structure prediction performance on protein\textendash{}macrocycle complexes ($N = 663$ shared complexes).}
    Clash-penalized Top-1 (dark) and Oracle (light) success rates across $663$ shared post-2021 protein--macrocycle complexes (out of $683$ official complexes after excluding cases failing in one or more baselines due to out-of-memory or conformer-featurization errors), stratified by \textbf{a}, chemical class and \textbf{b}, primary ring size. All nine predictors are scored on the identical shared complexes; numbers in parentheses denote the evaluated sample count in each category. Bold labels indicate the Oracle success rates of \ofoldhigh{}.}
    \label{fig:macrocycle_eval}
\end{figure}

To further examine the influence of ring size on predictive accuracy, we stratify the benchmark according to the number of atoms in the primary ring (Figure~\ref{fig:macrocycle_eval}b).
\ofoldhigh{} achieves the highest Oracle success rates across all four ring-size groups below $25$ atoms, maintaining a relatively stable success rate of approximately $67\%$ for rings containing fewer than $20$ atoms.
Although predictive accuracy declines across all methods as ring size increases, \ofoldhigh{} continues to outperform competing methods in Top-1 success rate for macrocycles containing $25\text{--}29$ ring atoms, with an advantage of $5.3$ percentage points.
The performance of \ofold{} across both nonpeptidic macrocycles and cyclic peptides suggests that knowledge acquired through multimodal learning may extend to molecular systems that span conventional modality boundaries.

\subsection{OFold extends to emerging therapeutic modalities}
\label{sec:eval_emerging_modalities}

\begin{figure}[!ht]
    \centering
    \includegraphics[width=\linewidth]{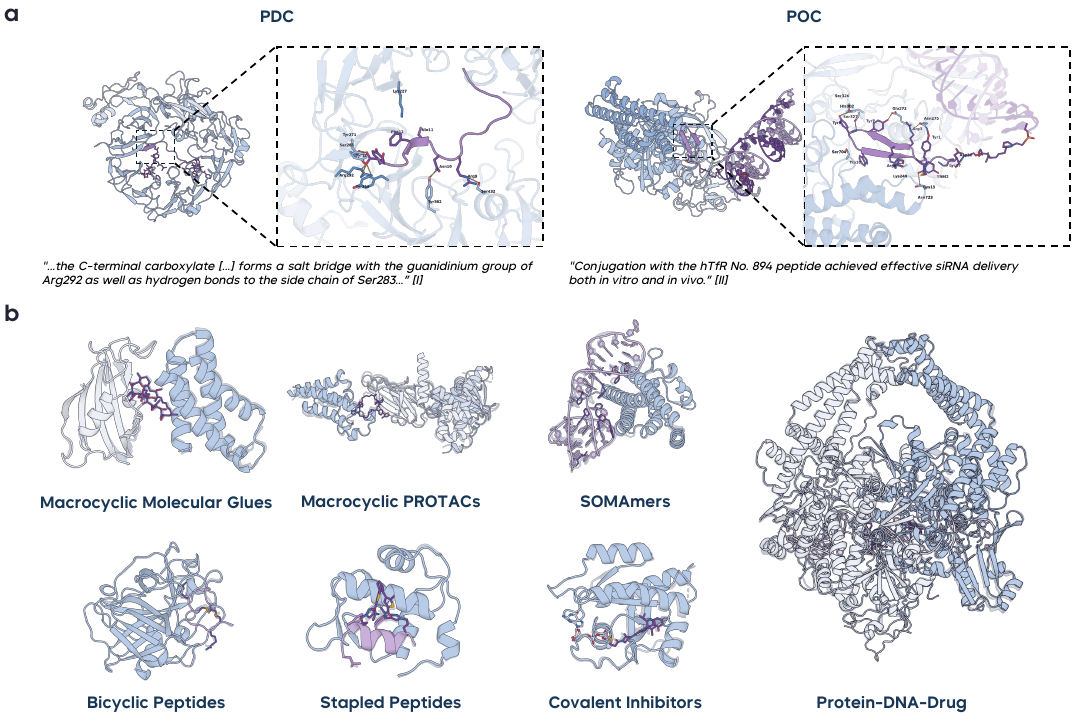}
    \caption{\textbf{Molecular recognition across therapeutic modalities.}
    \textbf{a}, Predicted binding sites of TH1902 on sortilin (left)~\citep{demeule2021th1902} and hTfR894\textendash{}siRNA on TfR1 (right).
    Callout {[I]} quotes Quistgaard et al.~\citep{quistgaard2009ligands} on neurotensin.
    Callout {[II]} quotes Fu et al.~\citep{fu2025tfr1} on siRNA delivery by the hTfR No.~894 peptide in vitro and in vivo.
    \textbf{b}, Seven predicted complexes illustrate target recognition by macrocycles, modified nucleic acids, constrained peptides and small molecules.}%
    \label{fig:emerging_modalities}
\end{figure}

Many emerging therapeutic modalities combine chemically distinct molecular components or incorporate noncanonical covalent constraints, increasingly blurring the boundaries between conventional molecular categories. For example, conjugating a targeting peptide to a small molecule or an oligonucleotide introduces additional chemical and conformational constraints that may influence its recognition of the target receptor. Accurately modeling such systems requires integrating structural knowledge across molecular modalities while capturing the interactions that emerge from their combination. We therefore investigate whether \ofold{} can capture molecular recognition across these increasingly complex therapeutic systems (Figure~\ref{fig:emerging_modalities}).

We first examine two representative conjugated therapeutics, the peptide--drug conjugate (PDC) TH1902~\citep{demeule2021th1902} and the peptide--oligonucleotide conjugate (POC) hTfR894--siRNA~\citep{fu2025tfr1}, for which experimental structures of the intact target-bound complexes remain unavailable (Figure~\ref{fig:emerging_modalities}a). In the predicted TH1902--sortilin complex, the C-terminal carboxylate of the targeting peptide occupies the neurotensin-binding pocket near Arg292 and Ser283, consistent with the binding site observed in the crystal structure of neurotensin-bound sortilin~\citep{quistgaard2009ligands}. In the predicted hTfR894--siRNA complex, the targeting peptide binds the apical domain of transferrin receptor~1 (TfR1), spatially separated from the transferrin-binding site identified in the experimental structure~\citep{cheng2004transferrin}. For emerging therapeutic modalities lacking experimentally resolved structures, \ofold{} can provide candidate binding poses to inform subsequent structure-based drug design and optimization.

We further evaluate \ofold{} on experimentally characterized complexes involving macrocyclic molecular glues, macrocyclic PROTACs, constrained peptides, modified nucleic acids, and covalent inhibitors, achieving complex RMSDs ranging from $0.87$ to $1.57\,\angstrom$ across the seven evaluated systems (Figure~\ref{fig:emerging_modalities}b). Detailed structural comparisons and analyses of native contact recovery are provided in Appendix~\ref{app:emerging_modalities}.

\subsection{Expert specialization extends beyond molecular modalities}
\label{sec:eval_moe_specialization}

A central motivation for introducing MoE into \ofold{} is to accommodate modality-specific structural knowledge while preserving the benefits of learning shared physicochemical principles.
To examine how these properties are reflected in expert utilization, we analyzed the routing patterns of \ofoldhigh{} across $72$ biomolecular complexes from OpenBench~\citep{openbench2026}.

\begin{figure}[!htb]
    \centering
    \includegraphics[width=\linewidth]{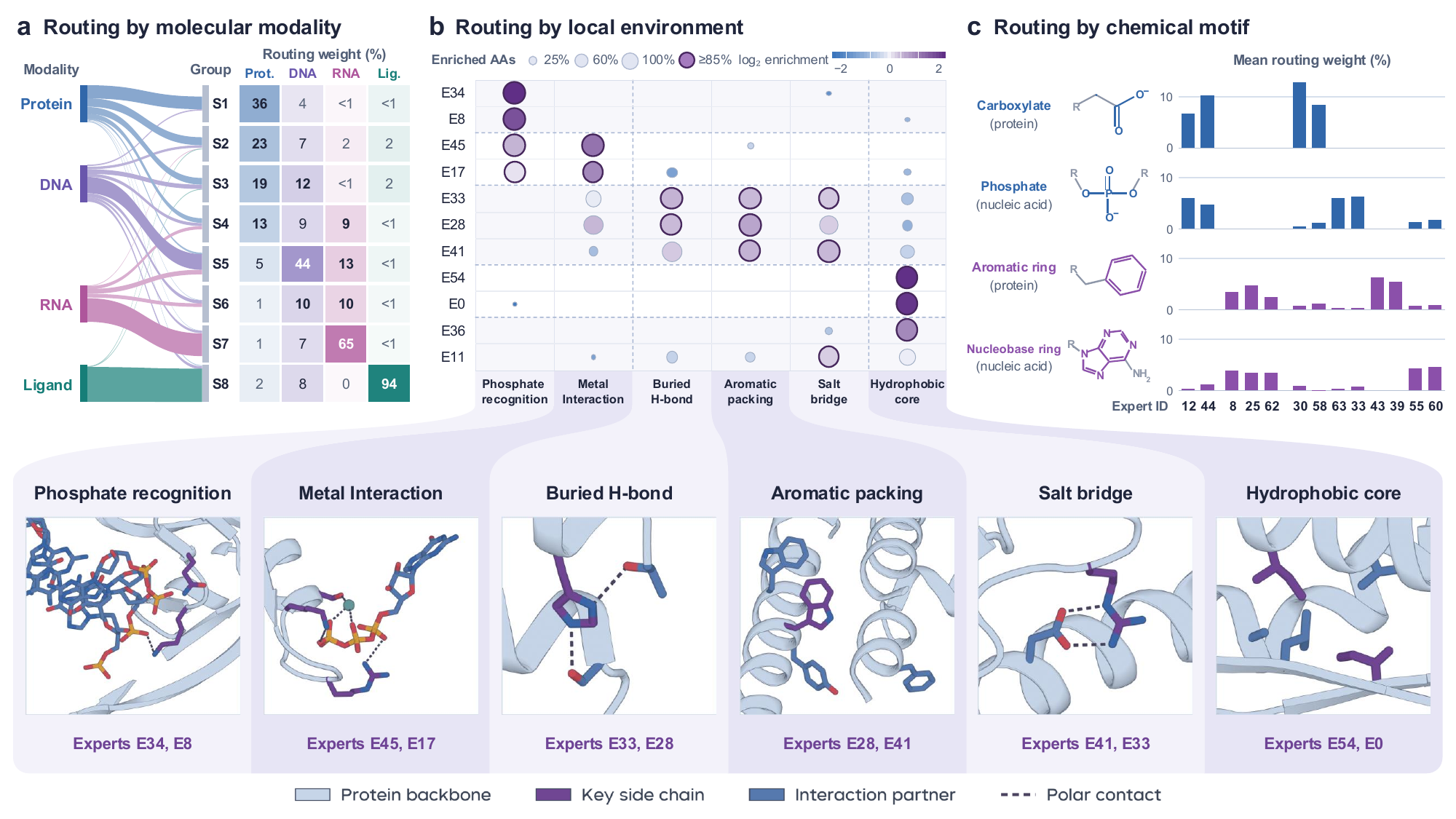}
    \caption{\textbf{Expert sharing and specialization across molecular modalities and chemical environments.}
    Expert routing patterns of \ofoldhigh{} across $72$ biomolecular complexes from OpenBench ($0$-indexed block indices; Table~\ref{tab:module_ledger}).
    \textbf{a,} Distribution of routing weights across eight routed-expert clusters and four molecular modalities in OFormer Single block~$16$.
    \textbf{b,} Expert preferences across six local chemical environments in Denoiser Token block~$6$. Bubble size and color indicate the fraction of amino acid types exhibiting positive enrichment and mean $\log_{2}$ enrichment, respectively. Representative molecular environments are illustrated below.
    \textbf{c,} Mean routing weights of selected routed experts across chemically related functional groups in Input Atom block~$2$, including anionic groups (blue) and aromatic rings (purple).}
    \label{fig:moe_specialization}
\end{figure}

As shown in Figure~\ref{fig:moe_specialization}a, proteins and small-molecule ligands exhibit distinct expert preferences, while DNA and RNA, which share considerable chemical and structural similarities, extensively utilize a common subset of experts.
In particular, DNA and RNA concentrate $61\%$ and $88\%$ of their routing weight, respectively, onto three co-utilized nucleic-acid-enriched clusters (S5--S7) while retaining distinct sub-preferences between deoxyribo- and ribonucleic backbones.

Interestingly, expert specialization extends beyond molecular modalities to the local chemical environments of individual residues (Figure~\ref{fig:moe_specialization}b).
Across $29{,}807$ protein residues, we observed that the same amino acid can exhibit distinct routing preferences depending on its surrounding chemical environment.
Conversely, chemically distinct amino acids can preferentially activate the same experts when participating in similar molecular interactions.
For example, all $20$ standard amino acid types exhibit increased routing towards E54 and E0 when located within hydrophobic cores, despite substantial differences in their intrinsic physicochemical properties.

Such sharing and specialization are also evident at the level of individual chemical motifs (Figure~\ref{fig:moe_specialization}c).
For example, carboxylate groups in proteins and phosphate groups in nucleic acids share a preference for E12 and E44, consistent with their common anionic character.
Similarly, aromatic rings in protein side chains and heteroaromatic rings in nucleobases preferentially activate a distinct subset of experts (E8, E25, and E62), which receive negligible routing weights from either carboxylates or phosphates.
Within each chemical class, additional experts exhibit preferences for individual motifs, suggesting a finer level of chemical differentiation across molecular modalities.

%% file: sections/07_conclusion.tex
\section{Conclusion, Limitations, and Future Directions}
\label{sec:conclusion}

In this work, we introduce \ofold{}, a geometric Mixture-of-Experts framework for unified biomolecular structure prediction.
Motivated by the shared physicochemical principles and distinct structural characteristics of diverse molecular systems, \ofold{} combines shared and dynamically routed experts across multiple levels of molecular representation.
Together with Adaptive Domain Rebalancing (\adr{}), Early Diffusion Recycling (\edr{}), and the \oops{}~\citep{chen2026oops} operator engine, \ofold{} scales to $2.5\text{B}$ parameters while activating only $536\text{M}$ parameters per position.

\ofold{} achieves state-of-the-art Oracle performance across all four evaluated interaction categories on both FoldBench~\citep{xu2026foldbench} and OpenBench~\citep{openbench2026}, with particularly pronounced improvements in protein--nucleic acid and protein--ligand structure prediction.
Its generalization to structurally dissimilar binding pockets and protein--macrocycle complexes~\citep{yang2026macrocycle} further highlights its potential for modeling emerging therapeutic modalities that span conventional molecular boundaries.
Beyond predictive performance, our analysis reveals that expert specialization extends beyond molecular modalities to local chemical environments.
Chemically related functional groups across distinct molecular modalities exhibit shared expert preferences, while identical amino acid types engage different experts depending on their surrounding interaction contexts.
These observations suggest that conditional computation allows molecular representations to be organized around both chemical identity and structural context, providing a natural framework for developing unified molecular foundation models.

\paragraph{Limitations.}
Despite these advances, several limitations remain:
(i)~\emph{Computational scalability.} While conditional computation and \oops{} substantially improve computational efficiency, the quadratic memory complexity of pair representations remains a bottleneck for modeling large biomolecular assemblies. Moreover, the numerical precision required for atomic coordinate refinement limits the acceleration achievable through low-precision computation.
(ii)~\emph{Conformational complexity.} Although \ofold{} achieves state-of-the-art performance in protein--macrocycle structure prediction, predictive accuracy declines with increasing ring size. More broadly, \ofold{} primarily learns from static experimental structures, limiting its ability to capture conformational heterogeneity and transitions between distinct functional states~\citep{lane2023alphafold,chakravarty2024alphafold3foldswitch}.

\paragraph{Future Directions.}
Looking forward, we aim to further extend the capabilities of \ofold{} in two directions:
(i)~\emph{Scaling to larger biomolecular systems.} Further advances in geometric computation and distributed training may enable \ofold{} to model increasingly large and complex biomolecular assemblies;
(ii)~\emph{Beyond static structure prediction.} By integrating molecular dynamics (MD) simulations with generative modeling~\citep{noe2019boltzmann,jing2024alphaflow,lewis2025bioemu}, we aim to extend \ofold{} beyond static structure prediction toward conformational ensemble generation, explicit modeling of solvent-mediated interactions and ion coordination, and the prediction of thermodynamic properties.

\section*{Author Contributions}
\label{sec:author_contributions}
Odin~Zhang conceived the study.
Gang~Du, Qinghan~Wang, Yuntao~Yu, and Zhiyuan~Chen designed and implemented the network, conducted the experiments, and analyzed the results.
Zhiyuan~Chen and Jiawei~Huang developed the computational infrastructure.
Zhenfeng~Deng prepared the data and conducted the initial experiments.
All authors discussed the results and revised the manuscript.

%% file: appendix/00_preface.tex
\begin{center}
    {\Large\sffamily\bfseries\color{valhallaprimary} Appendix}\\[4pt]
    {\large\sffamily\bfseries OFold: Scaling and Balancing Biomolecular Structure Prediction with~Geometric~MoE\par}
\end{center}

%% file: appendix/01_oops_catalog.tex
\section{\texorpdfstring{Supplementary \oops{} Operator, End-to-End, and Precision Benchmarks}{Supplementary OOps Operator, End-to-End, and Precision Benchmarks}}
\label{app:oops_catalog}

\subsection{Peer-Library Operator Benchmarks and Operator-Family Ablations}
\label{app:oops_design}

Table~\ref{tab:app_oops_design} reports single-operator inference and training benchmarks comparing \oops{} against native PyTorch SDPA and external biomolecular kernel libraries---\fpf{}~\citep{anthropic2026flashpairformer}, \cueq{}~\citep{nvidia2025cuequivariance}, DeepSpeed4Science~\citep{song2023ds4sci}, and OpenDDE-Kernel (\texttt{OpenDDE-K})~\citep{opendde2026}---across the uniform token-length grid $N \in \{512, 1{,}024, 2{,}048, 4{,}096\}$ (Section~\ref{sec:oops}), followed by operator-family addition and revert ablations on full-model \ofold{} training steps.

\begin{table}[htb]
    \centering
    \caption{\textbf{Peer-library operator benchmarks and \ofold{} operator-family ablations on an 80-GB NVIDIA A100 GPU.}
    \textbf{a,} Single-operator \textbf{inference} latency (ms) / incremental peak HBM (GiB) across $N \in \{512, 1{,}024, 2{,}048, 4{,}096\}$ (\texttt{BF16}, \texttt{TF32=off}; $c_z = 512, S = 16{,}384$; --: operator not implemented by library\iflatexml).
    \textbf{b,} Single-operator \textbf{training} (forward + VJP) latency (ms) / incremental peak HBM (GiB) across $N \in \{512, 1{,}024, 2{,}048, 4{,}096\}$ for all operators with external backward implementations (\fpf{} is forward-only; \texttt{PWA}, \texttt{OPM}, and dense \texttt{Transition} lack third-party backward kernels, with \oops{} vs.\ PyTorch training scaling reported in Table~\ref{tab:oops_contracts}a).
    \textbf{c,} Full-model \ofold{} ($2.5\text{B}$) training step time (s) and total peak allocated HBM (GiB) on GroEL 1AON ($S = 13{,}017$, forward + coordinate VJP, no CPU offload) under single-family additions from native PyTorch SDPA and single-family reverts from full \oops{}.\else; \textbf{b,} training and \textbf{c,} \ofold{} ablations on next page).\fi}
    \label{tab:app_oops_design}
    \footnotesize
    \setlength{\tabcolsep}{0pt}
    {\raggedright\textbf{a} \textbf{Single-operator inference: latency (ms) / incremental peak HBM (GiB) across $N \in \{512, 1{,}024, 2{,}048, 4{,}096\}$}\par}
    \begin{tabular*}{\linewidth}{@{\extracolsep{\fill}}l r r >{\columncolor{RowHighlight}}r r r r@{}}
        \toprule
        \textbf{Operator / Module} & \textbf{$N$} & \textbf{PyTorch} & \textbf{\oops{} (Ours)} & \textbf{\fpf{}} & \textbf{\cueq{}} & \textbf{OpenDDE-K} \\
        \midrule
        \multirow{4}{*}{Asymmetric \texttt{TriMul} ($c_z{=}512$)}
         & $512$     & $11.46 / 1.50$   & $\mathbf{3.22} / \mathbf{0.56}$    & -- & $4.71 / 1.25$   & $5.56 / 1.38$ \\
         & $1{,}024$ & $50.92 / 6.00$   & $\mathbf{13.23} / \mathbf{2.25}$   & -- & $18.76 / 5.00$  & $21.04 / 5.50$ \\
         & $2{,}048$ & $207.72 / 24.00$ & $\mathbf{53.15} / \mathbf{9.00}$   & -- & $75.82 / 20.00$ & $88.71 / 22.01$ \\
         & $4{,}096$ & OOM              & $\mathbf{267.35} / \mathbf{36.00}$ & -- & OOM             & OOM \\
        \addlinespace
        \multirow{4}{*}{\texttt{TriAttn} (core only)$^{\dagger}$}
         & $512$     & $4.22 / 1.13$    & $\mathbf{0.96} / \mathbf{0.06}$    & $0.97 / 0.12$            & $2.22 / 0.26$    & -- \\
         & $1{,}024$ & $33.48 / 8.52$   & $6.85 / \mathbf{0.25}$             & $\mathbf{5.78} / 0.50$   & $12.48 / 1.05$   & -- \\
         & $2{,}048$ & $293.14 / 66.06$ & $51.15 / \mathbf{1.00}$            & $\mathbf{36.09} / 2.00$  & $115.06 / 4.19$  & -- \\
         & $4{,}096$ & OOM              & $520.20 / \mathbf{4.00}$           & $\mathbf{278.19} / 8.00$ & $883.44 / 16.75$ & -- \\
        \addlinespace
        \multirow{4}{*}{Full \texttt{TriAttn} (w/ LN+proj)}
         & $512$     & $10.44 / 1.82$   & $\mathbf{3.07} / \mathbf{0.88}$    & $6.99 / 1.13$    & -- & $8.81 / 2.44$ \\
         & $1{,}024$ & $55.25 / 11.27$  & $\mathbf{14.84} / \mathbf{3.51}$   & $27.07 / 4.51$   & -- & $64.16 / 17.76$ \\
         & $2{,}048$ & OOM              & $\mathbf{80.68} / \mathbf{14.03}$  & $124.06 / 18.03$ & -- & OOM \\
         & $4{,}096$ & OOM              & $\mathbf{647.06} / \mathbf{56.13}$ & OOM              & -- & OOM \\
        \addlinespace
        \multirow{4}{*}{\texttt{PairBias Attn} ($c_s{=}384, B_d{=}4$)}
         & $512$     & $2.57 / 1.00$    & $\mathbf{0.76} / \mathbf{0.01}$    & -- & $3.14 / 1.00$   & -- \\
         & $1{,}024$ & $9.61 / 4.01$    & $\mathbf{1.94} / \mathbf{0.04}$    & -- & $10.58 / 4.01$  & -- \\
         & $2{,}048$ & $37.91 / 16.04$  & $\mathbf{6.74} / \mathbf{0.14}$    & -- & $38.66 / 16.04$ & -- \\
         & $4{,}096$ & OOM              & $\mathbf{22.15} / \mathbf{0.52}$   & -- & OOM             & -- \\
        \addlinespace
        \multirow{4}{*}{MSA \texttt{PWA} ($S{=}16\text{k}, c_m{=}64$)}
         & $512$     & $47.65 / 6.51$   & $9.82 / \mathbf{1.26}$             & $\mathbf{8.36} / 4.01$   & -- & -- \\
         & $1{,}024$ & $105.48 / 14.03$ & $23.15 / \mathbf{2.28}$            & $\mathbf{22.93} / 8.05$  & -- & -- \\
         & $2{,}048$ & $250.14 / 32.13$ & $\mathbf{65.41} / \mathbf{4.38}$   & $71.76 / 16.19$          & -- & -- \\
         & $4{,}096$ & OOM              & $\mathbf{214.36} / \mathbf{8.75}$  & $243.91 / 32.75$         & -- & -- \\
        \addlinespace
        \multirow{4}{*}{MSA \texttt{OPM} ($S{=}16\text{k}, c_{\text{opm}}{=}32$)$^{\ast}$}
         & $512$     & $66.61 / 5.50$   & $36.69 / \mathbf{1.50}$               & $\mathbf{34.33} / 1.77$   & -- & -- \\
         & $1{,}024$ & $213.90 / 16.00$ & $144.33 / \mathbf{3.25}$              & $\mathbf{143.75} / 5.03$  & -- & -- \\
         & $2{,}048$ & $752.47 / 52.00$ & $588.51 / \mathbf{8.25}$              & $\mathbf{583.63} / 16.07$ & -- & -- \\
         & $4{,}096$ & OOM              & $\mathbf{2{,}330.0} / \mathbf{24.25}$ & $2{,}350.4 / 56.16$       & -- & -- \\
        \addlinespace
        \multirow{4}{*}{Dense Pair \texttt{Transition} ($c_z{=}512$)}
         & $512$     & $50.74 / 18.00$  & $10.71 / 1.31$                     & $\mathbf{6.94} / \mathbf{1.00}$  & -- & -- \\
         & $1{,}024$ & $101.43 / 36.00$ & $21.24 / 2.31$                     & $\mathbf{12.79} / \mathbf{2.00}$ & -- & -- \\
         & $2{,}048$ & OOM              & $42.77 / 4.31$                     & $\mathbf{25.78} / \mathbf{4.00}$ & -- & -- \\
         & $4{,}096$ & OOM              & $85.60 / 8.31$                     & $\mathbf{51.83} / \mathbf{8.00}$ & -- & -- \\
        \bottomrule
    \end{tabular*}
    {\raggedright\scriptsize $^{\ast}$\fpf{} \texttt{OPM} values reflect tuned tile size \texttt{zt=256} (untuned default \texttt{zt=128}: $106.4, 433.7, 1{,}737.9, 6{,}972.4\,\text{ms}$ across $N \in \{512, 1{,}024, 2{,}048, 4{,}096\}$).
    $^{\dagger}$DeepSpeed4Science \texttt{EvoformerAttention} core exceeded the $480\,\text{s}$ per-case timeout across $N \in \{512, \dots, 4{,}096\}$.\par}
    \ValhallaTableContinue{\textbf{(continued) Peer-library operator benchmarks and \ofold{} operator-family ablations on an 80-GB NVIDIA A100 GPU.}
    \textbf{b,} Single-operator \textbf{training} (forward + VJP) latency (ms) / incremental peak HBM (GiB) across $N \in \{512, 1{,}024, 2{,}048, 4{,}096\}$ for all operators with external backward implementations (\fpf{} is forward-only; \texttt{PWA}, \texttt{OPM}, and dense \texttt{Transition} lack third-party backward kernels, with \oops{} vs.\ PyTorch training scaling reported in Table~\ref{tab:oops_contracts}a).
    \textbf{c,} Full-model \ofold{} ($2.5\text{B}$) training step time (s) and total peak allocated HBM (GiB) on GroEL 1AON ($S = 13{,}017$, forward + coordinate VJP, no CPU offload) under single-family additions from native PyTorch SDPA and single-family reverts from full \oops{}.}
    {\raggedright\textbf{b} \textbf{Single-operator training (forward + VJP): latency (ms) / incremental peak HBM (GiB) across $N \in \{512, 1{,}024, 2{,}048, 4{,}096\}$}\par}
    \begin{tabular*}{\linewidth}{@{\extracolsep{\fill}}l r r >{\columncolor{RowHighlight}}r r r@{}}
        \toprule
        \textbf{Operator / Module} & \textbf{$N$} & \textbf{PyTorch} & \textbf{\oops{} (Ours)} & \textbf{\cueq{}} & \textbf{OpenDDE-K} \\
        \midrule
        \multirow{4}{*}{Asymmetric \texttt{TriMul} ($c_z{=}512$)}
         & $512$     & $40.06 / 3.69$   & $\mathbf{11.50} / \mathbf{1.38}$   & $14.83 / 1.88$   & $32.74 / 2.01$ \\
         & $1{,}024$ & $200.54 / 14.77$ & $\mathbf{44.12} / \mathbf{5.51}$   & $58.13 / 7.51$   & $148.07 / 8.02$ \\
         & $2{,}048$ & $814.90 / 59.06$ & $\mathbf{189.91} / \mathbf{22.03}$ & $260.58 / 30.03$ & $607.33 / 32.07$ \\
         & $4{,}096$ & OOM              & OOM                                & OOM              & OOM \\
        \addlinespace
        \multirow{4}{*}{\texttt{TriAttn} (core only)}
         & $512$     & $14.00 / 3.25$   & $\mathbf{4.91} / \mathbf{0.40}$       & $9.39 / 0.71$       & -- \\
         & $1{,}024$ & $112.41 / 25.00$ & $\mathbf{30.82} / \mathbf{1.55}$      & $64.79 / 2.84$      & -- \\
         & $2{,}048$ & OOM              & $\mathbf{257.80} / \mathbf{6.22}$     & $529.25 / 11.38$    & -- \\
         & $4{,}096$ & OOM              & $\mathbf{2{,}323.5} / \mathbf{24.88}$ & $4{,}151.8 / 45.50$ & -- \\
        \addlinespace
        \multirow{4}{*}{Full \texttt{TriAttn} (w/ LN+proj)}
         & $512$     & $32.08 / 5.44$   & $\mathbf{13.57} / \mathbf{1.38}$   & -- & $27.08 / 4.94$ \\
         & $1{,}024$ & $183.45 / 33.76$ & $\mathbf{61.67} / \mathbf{5.51}$   & -- & $182.70 / 35.76$ \\
         & $2{,}048$ & OOM              & $\mathbf{379.54} / \mathbf{22.03}$ & -- & OOM \\
         & $4{,}096$ & OOM              & OOM                                & -- & OOM \\
        \addlinespace
        \multirow{4}{*}{\texttt{PairBias Attn} ($c_s{=}384, B_d{=}4$)}
         & $512$     & $6.69 / 1.52$    & $\mathbf{5.36} / \mathbf{0.30}$    & $7.88 / 1.52$   & -- \\
         & $1{,}024$ & $22.62 / 6.03$   & $\mathbf{8.48} / \mathbf{1.09}$    & $23.83 / 6.03$  & -- \\
         & $2{,}048$ & $89.07 / 24.06$  & $\mathbf{23.18} / \mathbf{4.22}$   & $92.46 / 24.07$ & -- \\
         & $4{,}096$ & OOM              & $\mathbf{90.41} / \mathbf{16.75}$  & OOM             & -- \\
        \bottomrule
    \end{tabular*}

    {\raggedright\textbf{c} \textbf{\ofold{} ($2.5\text{B}$) training step attribution by operator family on GroEL 1AON (forward + coordinate VJP)}\par}
    \begin{tabular*}{\linewidth}{@{\extracolsep{\fill}}l r r r r r@{}}
        \toprule
        & \multicolumn{3}{c}{\textbf{$N = 256$}} & \multicolumn{2}{c}{\textbf{$N = 512$}} \\
        \cmidrule(lr){2-4} \cmidrule(lr){5-6}
        \textbf{Operator-Family Configuration} & \textbf{Time (s)} & \textbf{Peak HBM (GiB)} & \textbf{Speedup} & \textbf{Time (s)} & \textbf{Peak HBM (GiB)} \\
        \midrule
        Native PyTorch SDPA (all families unfused) & $49.47$ & $50.79$ & $1.00\times$ & OOM & $>80$ \\
        \quad + \oops{} \texttt{MoE} kernels only & $19.87$ & $29.59$ & $2.49\times$ & -- & -- \\
        \quad + \oops{} \texttt{Triangle} kernels only & $42.75$ & $50.89$ & $1.16\times$ & -- & -- \\
        \quad + \oops{} \texttt{MSA} kernels only & $48.44$ & $50.80$ & $1.02\times$ & -- & -- \\
        \midrule
        \rowcolor{RowHighlight}
        \textbf{Full \oops{} (all families fused)} & $9.66$ & $29.08$ & $5.12\times$ & $32.94$ & $43.75$ \\
        \quad Revert \oops{} \texttt{MoE} to PyTorch & $39.71$ & $50.30$ & $1.25\times$ & OOM & $>80$ \\
        \quad Revert \oops{} \texttt{Triangle} to PyTorch & $16.84$ & $29.01$ & $2.94\times$ & $89.82$ & $48.72$ \\
        \quad Revert \oops{} \texttt{MSA} to PyTorch & $10.63$ & $29.08$ & $4.65\times$ & $32.32$ & $43.73$ \\
        \bottomrule
    \end{tabular*}
    {\raggedright\scriptsize At $N = 512$, -- denotes single-family additions not evaluated because the native PyTorch baseline exceeds $80\,\text{GiB}$ (only leave-one-out reverts from full \oops{} are run); across \ofold{}'s four checkpointed MSA blocks, streamed \oops{} \texttt{MSA} backward kernels add $<2\%$ recomputation overhead at $N = 512$ ($32.94$ vs.\ $32.32\,\text{s}$, within $<0.5\%$ run-to-run variance of Table~\ref{tab:model_backend_matrix}a; cf.\ Table~\ref{tab:oops_contracts}b) to bound $\Oo(SN)$ memory at longer contexts.\par}
\end{table}

\clearpage
\subsection{\texorpdfstring{End-to-End 6$\times$6 Model\textendash{}Backend A100 Benchmark Matrix}{End-to-End 6x6 Model-Backend A100 Benchmark Matrix}}
\label{app:cross_model_matrix}

Table~\ref{tab:model_backend_matrix} reports the complete $6 \times 6$ model--backend benchmark matrix across six \texttt{OFoldX}~\citep{chen2026ofoldx} model implementations (\ofold{}, AlphaFold~3~\citep{abramson2024alphafold3}, Boltz-2~\citep{passaro2025boltz2}, Protenix-v1~\citep{zhang2026protenixv1}, OpenDDE-v2~\citep{openddev2_2026}, and Mol-1~\citep{molence2026mol1}) and six GPU backends (PyTorch SDPA, \oops{}~\citep{chen2026oops}, DeepSpeed4Science~\citep{song2023ds4sci}, \fpf{}~\citep{anthropic2026flashpairformer}, \cueq{}~\citep{nvidia2025cuequivariance}, and OpenDDE-Kernel~\citep{opendde2026}) referenced in Sections~\ref{sec:memory_opt} and~\ref{sec:oops}.

\input{tables/model_backend_matrix.tex}

\clearpage
\subsection{Mixed-Precision and Diffusion Projection Audit}
\label{app:precision_audit}

\begin{figure}[htb]
    \centering
    \includegraphics[width=\linewidth]{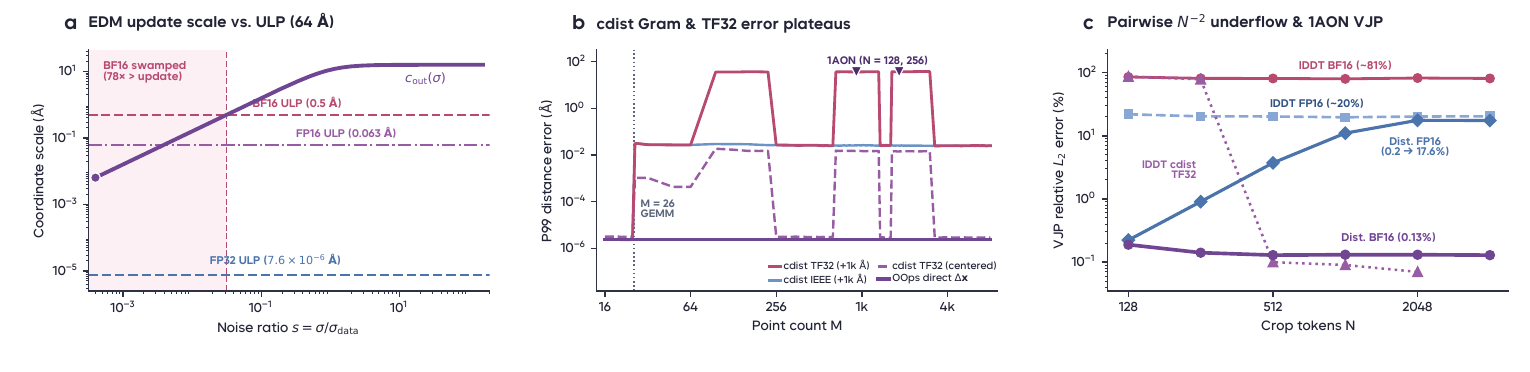}
    \caption{\textbf{Numerical precision across coordinate denoising, pairwise distances, and loss scaling.}
    \textbf{a,} EDM update scale $c_{\text{out}}(\sigma)$ ($\sigma_{\text{data}} = 16\,\angstrom$, $s = \sigma / \sigma_{\text{data}} \in [4\times 10^{-4}, 160]$) versus floating-point ULP grid spacing at $|\bm{x}| = 64\,\angstrom$.
    \textbf{b,} Off-diagonal P99 distance error of \texttt{torch.cdist} across $94$ point counts $M \in [16, 8{,}192]$ under centered and $+1{,}000\,\angstrom$-shifted point clouds, showing the $M = 25 \to 26$ Gram-GEMM switch and three CUTLASS \texttt{TF32} plateaus (under PyTorch default \texttt{TF32}) versus \oops{} direct \texttt{FP32} differences.
    \textbf{c,} VJP relative $L_2$ error across $N \in [128, 4{,}096]$ for \texttt{Distogram CE} and 1AON \texttt{Smooth-lDDT}.}
    \label{fig:precision_abi}
\end{figure}

Figure~\ref{fig:precision_abi} and Tables~\ref{tab:operator_precision}--\ref{tab:diffusion_precision} report the numerical precision audit across trunk operators, pairwise losses, native \ofold{} submodules, $150$-run 1AON EDM coordinate-loss VJPs, and \texttt{SM80} \texttt{TF32}$\times$3 projection microprobes referenced in Sections~\ref{sec:precision} and~\ref{sec:hw_suggestions}.

\input{tables/operator_precision.tex}

\input{tables/diffusion_precision_ablation.tex}

%% file: tables/model_backend_matrix.tex
\begin{table}[htb]
    \centering
    \caption{\textbf{End-to-end 6$\times$6 model\textendash{}backend A100 benchmark matrix on GroEL 1AON ($13{,}017$-row input MSA, \texttt{BF16}, \texttt{TF32=off}, no CPU offload).}
    \textbf{a,} Full-model \textbf{Training} forward + coordinate VJP ($1$ sample, excluding loss and optimizer step) across $N \in \{128, 256, 512, 1024\}$ (at $N \ge 2048$, all models exceed $80\,\text{GB}$ in training without CPU offload).
    \iflatexml\textbf{b,} Full-model \textbf{Inference} ($5$ diffusion samples, $200$ denoising steps) across $N \in \{128, 256, 512, 1024, 2048\}$ (at $N = 4096$, all models exceed $80\,\text{GB}$ without CPU offload). Each cell reports synchronized host median wall time (\textbf{s}) / total PyTorch peak allocated HBM (\textbf{GiB}) on a single 80-GB NVIDIA A100 GPU.\else Each cell reports synchronized host median wall time (\textbf{s}) / total PyTorch peak allocated HBM (\textbf{GiB}) on a single 80-GB NVIDIA A100 GPU (\textbf{b,} full-model \textbf{Inference} on next page).\fi
    Bold marks the fastest time and lowest peak HBM in each row.}
    \label{tab:model_backend_matrix}
    \footnotesize
    \setlength{\tabcolsep}{0pt}
    {\raggedright\textbf{a} \textbf{Full-model training: latency (s) / peak allocated HBM (GiB) across $N \in \{128, 256, 512, 1024\}$}\par}
    \begin{tabular*}{\linewidth}{@{\extracolsep{\fill}}c l r >{\columncolor{RowHighlight}}r r r r r@{}}
        \toprule
        \textbf{$N$} & \textbf{Model (Params)} & \textbf{PyTorch} & \textbf{\oops{} (Ours)} & \textbf{DS4Science} & \textbf{\fpf{}$^{\dagger}$} & \textbf{\cueq{}} & \textbf{OpenDDE-K$^{\dagger}$} \\
        \midrule
        \multirow{6}{*}{\textbf{128}}
         & \ofold{} (2.5B)    & $29.79 / 33.82$ & $\mathbf{5.50} / \mathbf{23.24}$ & error$^{\ddagger}$ & $30.18 / 33.82$ & $30.90 / 33.82$ & $30.02 / 33.81$ \\
         & AF3 (368M)         & $4.18 / 3.67$   & $3.93 / \mathbf{3.20}$           & $\mathbf{3.69} / 3.58$ & $4.15 / 3.67$ & $4.90 / 3.54$   & $4.02 / 3.67$ \\
         & Boltz-2 (507M)     & $3.24 / 9.96$   & $\mathbf{2.93} / \mathbf{5.63}$  & $3.03 / 9.95$   & $3.32 / 9.96$   & $3.60 / 9.99$   & $3.17 / 9.96$ \\
         & Protenix-v1 (369M) & $5.29 / 9.28$   & $\mathbf{4.21} / \mathbf{5.48}$  & $4.43 / 9.28$   & $5.20 / 9.28$   & $5.60 / 9.30$   & $5.04 / 9.29$ \\
         & OpenDDE-v2 (1.0B) & $8.86 / 30.94$  & $\mathbf{4.18} / \mathbf{12.92}$ & $4.80 / 22.31$  & $8.91 / 30.94$  & $5.30 / 18.37$  & $8.83 / 30.94$ \\
         & Mol-1 (577M)       & $12.53 / 23.58$ & $\mathbf{7.06} / \mathbf{10.02}$ & $8.30 / 23.59$  & $12.51 / 23.58$ & $10.97 / 23.72$ & $12.29 / 23.59$ \\
        \midrule
        \multirow{6}{*}{\textbf{256}}
         & \ofold{} (2.5B)    & $49.68 / 50.79$ & $\mathbf{9.66} / \mathbf{29.08}$  & error$^{\ddagger}$ & $49.90 / 50.79$ & $45.20 / 50.81$ & $49.83 / 50.81$ \\
         & AF3 (368M)         & $13.24 / 7.90$  & $\mathbf{3.91} / \mathbf{4.59}$   & $4.87 / 6.24$   & $13.24 / 7.90$  & $4.95 / 5.72$   & $13.02 / 7.91$ \\
         & Boltz-2 (507M)     & $8.91 / 18.04$  & $\mathbf{3.15} / \mathbf{7.20}$   & $4.76 / 17.14$  & $8.91 / 18.04$  & $4.26 / 16.87$  & $8.77 / 18.04$ \\
         & Protenix-v1 (369M) & $15.75 / 16.24$ & $\mathbf{4.50} / \mathbf{7.55}$   & $6.96 / 16.23$  & $15.76 / 16.24$ & $7.49 / 16.26$  & $15.37 / 16.24$ \\
         & OpenDDE-v2 (1.0B) & OOM             & $\mathbf{9.55} / \mathbf{37.15}$  & $18.37 / 72.16$ & OOM             & $17.40 / 57.60$ & OOM \\
         & Mol-1 (577M)       & $58.32 / 43.98$ & $\mathbf{12.75} / \mathbf{15.52}$ & $23.00 / 43.98$ & $58.31 / 43.98$ & $24.11 / 44.15$ & $57.83 / 43.99$ \\
        \midrule
        \multirow{6}{*}{\textbf{512}}
         & \ofold{} (2.5B)    & OOM             & $\mathbf{33.09} / \mathbf{43.75}$ & error$^{\ddagger}$ & OOM          & OOM             & OOM \\
         & AF3 (368M)         & $89.62 / 32.19$ & $\mathbf{6.94} / \mathbf{11.09}$  & $21.58 / 17.53$ & $89.62 / 32.19$ & $14.28 / 15.50$ & $88.73 / 32.19$ \\
         & Boltz-2 (507M)     & $52.14 / 43.83$ & $\mathbf{7.16} / \mathbf{17.61}$  & $18.28 / 34.50$ & $52.15 / 43.83$ & $12.08 / 33.34$ & $51.64 / 43.83$ \\
         & Protenix-v1 (369M) & $94.94 / 30.71$ & $\mathbf{10.05} / \mathbf{12.49}$ & $27.39 / 30.70$ & $94.91 / 30.71$ & $21.83 / 30.76$ & $93.70 / 30.70$ \\
         & OpenDDE-v2 (1.0B) & OOM             & OOM                               & OOM             & OOM             & OOM             & OOM \\
         & Mol-1 (577M)       & OOM             & $\mathbf{44.02} / \mathbf{31.08}$ & OOM             & OOM             & OOM             & OOM \\
        \midrule
        \multirow{6}{*}{\textbf{1024}}
         & \ofold{} (2.5B)    & OOM & OOM                               & OOM              & OOM & OOM             & OOM \\
         & AF3 (368M)         & OOM & $\mathbf{32.88} / \mathbf{34.59}$ & $120.04 / 62.12$ & OOM & $65.20 / 53.99$ & OOM \\
         & Boltz-2 (507M)     & OOM & $\mathbf{30.06} / \mathbf{55.33}$ & OOM              & OOM & $50.37 / 75.55$ & OOM \\
         & Protenix-v1 (369M) & OOM & $\mathbf{43.29} / \mathbf{27.87}$ & $138.99 / 61.96$ & OOM & $89.67 / 62.09$ & OOM \\
         & OpenDDE-v2 (1.0B) & OOM & OOM                               & OOM              & OOM & OOM             & OOM \\
         & Mol-1 (577M)       & OOM & OOM                               & error$^{\ddagger}$ & OOM & OOM           & OOM \\
        \bottomrule
    \end{tabular*}
    {\raggedright\scriptsize All six \texttt{OFoldX} model implementations are evaluated with initialized weights, identical 1AON crops and random seeds within each $(N, \text{model})$ pair, non-target providers disabled (unsupported operators fall back strictly to native PyTorch SDPA), and zero CPU offload.
    $^{\dagger}$\fpf{} and OpenDDE-Kernel provide forward-only inference kernels without backward implementations ($100\%$ PyTorch SDPA fallback in training).
    $^{\ddagger}$Statuses distinguish explicit CUDA allocator \texttt{OOM}, per-cell wall-clock \texttt{timeout} ($>30\,\text{min}$), and non-OOM third-party kernel execution \texttt{error} (observed exclusively in DeepSpeed4Science).\par}
    \ValhallaTableContinue{\textbf{(continued) End-to-end 6$\times$6 model\textendash{}backend A100 benchmark matrix on GroEL 1AON.}
    \textbf{b,} Full-model \textbf{Inference} ($5$ diffusion samples, $200$ denoising steps) across $N \in \{128, 256, 512, 1024, 2048\}$ (at $N = 4096$, all models exceed $80\,\text{GB}$ without CPU offload).
    Each cell reports synchronized host median wall time (\textbf{s}) / total PyTorch peak allocated HBM (\textbf{GiB}).}
    {\raggedright\textbf{b} \textbf{Full-model inference: latency (s) / peak allocated HBM (GiB) across $N \in \{128, 256, 512, 1024, 2048\}$}\par}
    \begin{tabular*}{\linewidth}{@{\extracolsep{\fill}}c l r >{\columncolor{RowHighlight}}r r r r r@{}}
        \toprule
        \textbf{$N$} & \textbf{Model (Params)} & \textbf{PyTorch} & \textbf{\oops{} (Ours)} & \textbf{DS4Science} & \textbf{\fpf{}} & \textbf{\cueq{}} & \textbf{OpenDDE-K} \\
        \midrule
        \multirow{6}{*}{\textbf{128}}
         & \ofold{} (2.5B)    & $85.13 / 10.54$ & $\mathbf{17.59} / \mathbf{10.25}$ & $84.89 / 10.54$ & $84.38 / 10.54$ & $88.82 / 10.54$ & $83.64 / 10.54$ \\
         & AF3 (368M)         & $10.82 / 1.77$  & $10.92 / \mathbf{1.65}$           & $11.54 / 1.77$  & $\mathbf{10.46} / 1.90$ & $11.44 / 1.77$ & $10.86 / 1.77$ \\
         & Boltz-2 (507M)     & $9.30 / 4.75$   & $9.06 / \mathbf{2.68}$            & $10.81 / 4.75$  & $9.36 / 5.09$   & $9.34 / 4.75$   & $\mathbf{8.95} / 4.75$ \\
         & Protenix-v1 (369M) & $10.66 / 3.70$  & $10.74 / \mathbf{2.51}$           & $11.57 / 3.70$  & $\mathbf{10.13} / 2.96$ & $11.02 / 3.70$ & $10.80 / 3.70$ \\
         & OpenDDE-v2 (1.0B) & $19.81 / 6.68$  & $\mathbf{13.11} / \mathbf{4.51}$  & $16.00 / 4.52$  & $16.75 / 4.62$  & $16.47 / 4.52$  & $19.02 / 6.68$ \\
         & Mol-1 (577M)       & $17.50 / 8.84$  & $\mathbf{13.88} / \mathbf{4.72}$  & $15.13 / 8.84$  & $17.40 / 9.01$  & $15.75 / 8.84$  & $16.93 / 8.84$ \\
        \midrule
        \multirow{6}{*}{\textbf{256}}
         & \ofold{} (2.5B)    & $106.60 / 12.05$ & $\mathbf{19.86} / \mathbf{11.41}$ & $102.03 / 11.57$ & $102.57 / 12.05$ & $106.39 / 12.05$ & $104.81 / 12.05$ \\
         & AF3 (368M)         & $23.71 / 2.68$   & $\mathbf{12.37} / \mathbf{1.95}$  & $15.48 / 2.20$   & $15.11 / 2.22$   & $16.06 / 2.20$   & $22.43 / 2.68$ \\
         & Boltz-2 (507M)     & $13.26 / 5.31$   & $\mathbf{8.76} / \mathbf{3.43}$   & $11.15 / 5.31$   & $9.52 / 5.65$    & $9.86 / 5.31$    & $12.59 / 5.31$ \\
         & Protenix-v1 (369M) & $24.02 / 4.31$   & $\mathbf{12.29} / \mathbf{3.12}$  & $16.24 / 4.31$   & $15.83 / 4.33$   & $16.89 / 4.31$   & $22.67 / 4.31$ \\
         & OpenDDE-v2 (1.0B) & $66.56 / 23.00$  & $\mathbf{26.82} / \mathbf{6.50}$  & $38.06 / 7.56$   & $41.44 / 7.69$   & $40.11 / 6.54$   & $62.60 / 23.00$ \\
         & Mol-1 (577M)       & $61.95 / 10.41$  & $\mathbf{20.26} / \mathbf{6.28}$  & $30.09 / 10.41$  & $61.04 / 10.57$  & $31.53 / 10.41$  & $57.53 / 10.41$ \\
        \midrule
        \multirow{6}{*}{\textbf{512}}
         & \ofold{} (2.5B)    & $221.75 / 19.42$ & $\mathbf{36.64} / \mathbf{14.16}$ & $174.56 / 18.50$ & $181.72 / 18.50$ & $186.40 / 18.50$ & $216.56 / 19.42$ \\
         & AF3 (368M)         & $103.56 / 8.96$  & $\mathbf{22.96} / \mathbf{3.21}$  & $39.72 / 3.52$   & $34.83 / 3.73$   & $38.05 / 3.52$   & $98.15 / 8.96$ \\
         & Boltz-2 (507M)     & $43.66 / 10.32$  & $\mathbf{11.30} / \mathbf{5.09}$  & $19.16 / 9.88$   & $14.76 / 6.73$   & $16.41 / 6.39$   & $41.59 / 10.32$ \\
         & Protenix-v1 (369M) & $99.67 / 10.30$  & $\mathbf{24.20} / \mathbf{5.08}$  & $41.73 / 8.45$   & $36.92 / 7.46$   & $41.18 / 7.03$   & $94.20 / 10.30$ \\
         & OpenDDE-v2 (1.0B) & OOM              & $\mathbf{70.55} / \mathbf{14.38}$ & $129.95 / 27.63$ & $135.92 / 28.14$ & $124.13 / 14.55$ & OOM \\
         & Mol-1 (577M)       & $326.51 / 30.92$ & $\mathbf{57.18} / \mathbf{10.80}$ & $108.62 / 23.45$ & $318.28 / 31.32$ & $95.37 / 18.17$  & $305.64 / 30.92$ \\
        \midrule
        \multirow{6}{*}{\textbf{1024}}
         & \ofold{} (2.5B)    & timeout$^{\ddagger}$ & $\mathbf{113.12} / \mathbf{27.03}$ & timeout$^{\ddagger}$ & timeout$^{\ddagger}$ & timeout$^{\ddagger}$ & timeout$^{\ddagger}$ \\
         & AF3 (368M)         & timeout$^{\ddagger}$ & $\mathbf{62.96} / \mathbf{8.19}$   & $143.89 / 9.43$      & $101.76 / 8.73$      & $118.99 / 9.43$      & timeout$^{\ddagger}$ \\
         & Boltz-2 (507M)     & $261.25 / 59.48$     & $\mathbf{28.83} / \mathbf{9.65}$   & $70.90 / 59.48$      & $41.98 / 11.80$      & $49.85 / 11.46$      & $249.38 / 59.48$ \\
         & Protenix-v1 (369M) & timeout$^{\ddagger}$ & $\mathbf{67.41} / \mathbf{12.59}$  & $152.38 / 47.09$     & $109.48 / 15.31$     & $130.54 / 15.07$     & timeout$^{\ddagger}$ \\
         & OpenDDE-v2 (1.0B) & OOM                  & $\mathbf{248.39} / \mathbf{45.84}$ & OOM                  & OOM                  & timeout$^{\ddagger}$ & OOM \\
         & Mol-1 (577M)       & OOM                  & $\mathbf{212.42} / \mathbf{28.96}$ & error$^{\ddagger}$   & OOM                  & $373.98 / 37.65$     & OOM \\
        \midrule
        \multirow{5}{*}{\textbf{2048}}
         & \ofold{} (2.5B)    & OOM & OOM                                & timeout$^{\ddagger}$ & OOM              & OOM                  & OOM \\
         & AF3 (368M)         & OOM & $\mathbf{242.87} / \mathbf{23.69}$ & timeout$^{\ddagger}$ & $363.72 / 24.01$ & timeout$^{\ddagger}$ & OOM \\
         & Boltz-2 (507M)     & OOM & $\mathbf{110.11} / \mathbf{23.39}$ & OOM                  & $152.20 / 24.88$ & $209.47 / 26.41$     & OOM \\
         & Protenix-v1 (369M) & OOM & $\mathbf{251.48} / \mathbf{37.10}$ & OOM                  & $394.71 / 40.37$ & timeout$^{\ddagger}$ & OOM \\
         & OpenDDE-v2 / Mol-1 & OOM & OOM                                & OOM                  & OOM              & OOM                  & OOM \\
        \bottomrule
    \end{tabular*}
    {\raggedright\scriptsize $^{\ddagger}$\texttt{OOM}: explicit CUDA allocator out-of-memory ($>80\,\text{GB}$); \texttt{timeout}: per-cell wall-clock $>30\,\text{min}$; \texttt{error}: non-OOM third-party kernel failure.\par}
\end{table}

%% file: tables/operator_precision.tex
\begin{table}[htb]
    \centering
    \caption{\textbf{Mixed-precision audit across trunk operators, pairwise losses, 1AON 3D geometry, and native \ofold{} submodules on A100-80GB.}
    Relative $L_2$ errors (\%) are measured against strict IEEE-754 \texttt{FP32} (\texttt{TF32=off}) for trunk/MSA ($N = 512, S = 16{,}384$), $64$-bin \texttt{Distogram CE}, and PDB 1AON \texttt{Smooth-lDDT} ($B_d = 4$), and against native \texttt{FP64} for initialized \ofold{} submodules ($N = 192, A = 1{,}537$; coordinate-loss VJP storage-versus-arithmetic audit in Table~\ref{tab:diffusion_precision}a).}
    \label{tab:operator_precision}
    \footnotesize
    \setlength{\tabcolsep}{0pt}
    \begin{tabular*}{\linewidth}{@{\extracolsep{\fill}}l r r r r r r r@{}}
        \toprule
        & & \multicolumn{2}{c}{\textbf{\texttt{BF16} (\texttt{FP32} acc.)}} & \multicolumn{2}{c}{\textbf{\texttt{FP16} (\texttt{FP32} acc.)}} & \multicolumn{2}{c}{\textbf{\texttt{FP32} (\texttt{TF32=on})}} \\
        \cmidrule(lr){3-4} \cmidrule(lr){5-6} \cmidrule(lr){7-8}
        \textbf{Operator / Submodule} & \textbf{Scale} & \textbf{Fwd} & \textbf{VJP} & \textbf{Fwd} & \textbf{VJP} & \textbf{Fwd} & \textbf{VJP} \\
        \midrule
        Asymmetric \texttt{TriMul} ($c_z{=}512$) & $N{=}512$ & $0.60$ & $0.32\text{--}0.91$ & -- & -- & $0.11$ & $0.04\text{--}0.08$ \\
        MSA \texttt{OPM} ($c_{\text{opm}}{=}32$) & $N{=}512$ & $0.47$ & $0.45\text{--}0.67$ & -- & -- & $0.22$ & $0.14\text{--}0.18$ \\
        MSA \texttt{PWA} ($c_m{=}64$) & $N{=}512$ & $0.65$ & $0.27\text{--}0.76$ & -- & -- & $0.10$ & $0.04\text{--}0.07$ \\
        \texttt{Distogram CE} ($64$ bins) & $N{=}128$  & $0.19$ & $\mathbf{0.19}$ & $0.04$ & $0.22$ & $0.00$ & $0.00$ \\
        \texttt{Distogram CE} ($64$ bins) & $N{=}4096$ & $0.15$ & $\mathbf{0.13}$ & $0.02$ & $\mathbf{17.48}$ & $0.00$ & $0.00$ \\
        \midrule
        \texttt{Smooth-lDDT} (PyTorch \texttt{cdist}) & $N{=}128, 256$ & $3.2\text{--}3.7$ & $81.4\text{--}116.0$ & $0.10$ & $20.4\text{--}32.1$ & $\mathbf{14.8\text{--}18.1}$ & $\mathbf{78.5\text{--}143.8}$ \\
        {\bfseries \texttt{Smooth-lDDT} (\oops{} $\Delta\bm{x}$)} & $N{=}128\text{--}4096$ & $3.2\text{--}3.8$ & $79.9\text{--}116.0$ & $0.10\text{--}0.14$ & $19.7\text{--}32.2$ & $\mathbf{0.00}$ & $\mathbf{0.00}$ \\
        \midrule
        \texttt{Trunk Block} ($1\times$ dense)$^{\ast}$ & $N{=}192$ & $0.286$ & $0.416$ & $0.036$ & $0.052$ & $0.026$ & $0.037$ \\
        \texttt{Atom Windows} ($3\times$ enc.)$^{\ast}$ & $A{=}1{,}537$ & $0.044$ & $\mathbf{0.803}$ & $0.006$ & $0.100$ & $0.004$ & $0.065$ \\
        \texttt{Token Refiner} ($24\times$ diff.)$^{\ast}$ & $N{=}192$ & $0.179$ & $\mathbf{0.758}$ & $0.022$ & $0.095$ & $0.017$ & $0.062$ \\
        \bottomrule
    \end{tabular*}
    {\raggedright\scriptsize $^{\ast}$Submodule probes vs.\ \texttt{FP64} ($B_d = 2$, maximum relative $L_2$ error over $3$ random seeds); strict IEEE \texttt{FP32} (\texttt{TF32=off}) stays within $0.000007\%\text{--}0.000085\%$ of \texttt{FP64} across all three submodules.\par}
\end{table}

%% file: tables/diffusion_precision_ablation.tex
\begin{table}[htb]
    \centering
    \caption{\textbf{Extended coordinate-loss VJP storage-versus-arithmetic decomposition and three-pass \texttt{TF32}$\times$3 projection microprobes on an NVIDIA A100-SXM4-80GB GPU.}
    \textbf{a,} Relative $L_2$ coordinate-gradient error (\%) of production \texttt{edm\_denoising\_loss} ($\sigma^{-2} + \sigma_{\text{data}}^{-2}$ weighting, detached forward Kabsch SVD, $3{,}750$ observed PDB 1AON atoms, $150$ runs) against an \texttt{FP64} oracle across centered and $+128\,\angstrom$-translated coordinates.
    \textbf{b,} Synchronized unprofiled latencies, traced Nsight Systems GPU kernel-duration splits (\texttt{Proj GEMM}, \texttt{QK+PV}, \texttt{Non-GEMM}), and worst relative $L_2$ errors against \texttt{FP64} for an isolated $251{,}392 \times 512 \times 512$ projection versus three native \texttt{Atom Window} blocks ($A = 1{,}537, B_d = 2$, $48$ intercepted \texttt{F.linear} calls).}
    \label{tab:diffusion_precision}
    \label{tab:precision_microprobes}
    \footnotesize
    \setlength{\tabcolsep}{0pt}
    {\raggedright\textbf{a} \textbf{Production EDM coordinate-loss VJP relative $L_2$ error vs.\ \texttt{FP64} (\%, 1AON, $A = 3{,}750$ atoms)}\par}
    \begin{tabular*}{\linewidth}{@{\extracolsep{\fill}}l r r r r r r r@{}}
        \toprule
        & \multicolumn{3}{c}{\textbf{Centered ($\|\Delta\bm{R}\| = 0\,\angstrom$)}} & \multicolumn{3}{c}{\textbf{Translated ($\|\Delta\bm{R}\| = 128\,\angstrom$)}} & \\
        \cmidrule(lr){2-4} \cmidrule(lr){5-7}
        \textbf{EDM Loss VJP Mode} & $\sigma{=}0.0064$ & $\sigma{=}1.01$ & $\sigma{=}160$ & $\sigma{=}0.0064$ & $\sigma{=}1.01$ & $\sigma{=}160$ & \textbf{Fixed $0.05\,\angstrom^{\ast}$} \\
        \midrule
        {\bfseries \texttt{FP32} coords + \oops{} (\texttt{TF32=off}, default)} & $\mathbf{0.091}$ & $\mathbf{0.00047}$ & $0.000007$ & $0.123$ & $\mathbf{0.00069}$ & $0.000008$ & $0.0130$ \\
        \texttt{FP32} coords + \texttt{FP32} eager (\texttt{TF32=off}) & $0.097$ & $0.00053$ & $\mathbf{0.000006}$ & $\mathbf{0.119}$ & $\mathbf{0.00069}$ & $\mathbf{0.000007}$ & $\mathbf{0.0111}$ \\
        \texttt{FP32} coords + outer \texttt{BF16 autocast} & $0.097$ & $0.00053$ & $\mathbf{0.000006}$ & $\mathbf{0.119}$ & $\mathbf{0.00069}$ & $\mathbf{0.000007}$ & $\mathbf{0.0111}$ \\
        \texttt{BF16} coords + \texttt{FP32} loss (vs.\ \texttt{FP64}) & $385.9$ & $6.82$ & $0.173$ & $\mathbf{572.1}$ & $19.20$ & $0.204$ & $112.9$ \\
        \texttt{BF16} coords + \texttt{FP32} loss (vs.\ rounded \texttt{FP64}) & $0.0200$ & $0.00054$ & $0.000006$ & $0.0158$ & $0.00063$ & $0.000005$ & $0.0063$ \\
        \bottomrule
    \end{tabular*}

    {\raggedright\textbf{b} \textbf{Standalone linear projection vs.\ $3\times$ \texttt{Atom Window} block \texttt{TF32}$\times$3 emulation (\texttt{SM80} A100)}\par}
    \begin{tabular*}{\linewidth}{@{\extracolsep{\fill}}l l r r r r@{}}
        \toprule
        \textbf{Scope} & \textbf{GEMM Precision Policy} & \textbf{Fwd (ms)} & \textbf{Fwd+VJP (ms)} & \textbf{NSYS Split (ms)}$^{\dagger}$ & \textbf{Max Rel.\ $L_2$} \\
        \midrule
        \multirow{4}{*}{\makecell[l]{Isolated GEMM\\{\scriptsize($251\text{k}{\times}512{\times}512$)}}}
        & cuBLAS IEEE \texttt{FP32} (SIMT) & $7.38\text{--}8.53$ & $21.41\text{--}25.91$ & --- & $2.12 \times 10^{-6}$ \\
        & cuBLAS / Triton $1{\times}$\texttt{TF32} & $\mathbf{1.20\text{--}1.21}$ / $3.15$ & $\mathbf{3.48\text{--}3.54}$ / $8.89$ & --- & $2.94\text{--}7.90 \times 10^{-4}$ \\
        & Triton IEEE \texttt{FP32} (fixed) & $7.67\text{--}8.94$ & $44.27\text{--}52.63$ & --- & $1.58 \times 10^{-6}$ \\
        & {\bfseries Triton \texttt{TF32}${\times}$3} ($48$ \texttt{mma}) & $5.63\text{--}6.00$ & $\mathbf{17.33\text{--}17.43}$ & --- & $\bm{3.32 \times 10^{-7}}$ \\
        \addlinespace
        \multirow{4}{*}{\makecell[l]{$3\times$ \texttt{Atom Window}\\{\scriptsize($A{=}1{,}537, B_d{=}2$)}}}
        & cuBLAS IEEE \texttt{FP32} & $11.30\text{--}12.53$ & $\mathbf{36.34\text{--}37.56}$ & $23.89, 2.52, 6.07$ ($18.7\%$) & $1.01 \times 10^{-6}$ \\
        & Triton IEEE \texttt{FP32} (fixed) & $28.24\text{--}34.16$ & $47.53\text{--}47.70$ & $45.81, 2.53, 7.26$ ($13.1\%$) & $1.08 \times 10^{-6}$ \\
        & Triton $1{\times}$\texttt{TF32} ($16$ \texttt{mma}) & $\mathbf{8.12\text{--}8.57}$ & $36.90\text{--}37.60$ & $9.48, 2.53, 7.23$ ($37.6\%$) & $4.45 \times 10^{-3}$ \\
        & {\bfseries Triton \texttt{TF32}${\times}$3} ($48$ \texttt{mma}) & $8.52\text{--}8.85$ & $37.56\text{--}37.69$ & $17.56, 2.52, 7.27$ ($26.6\%$) & $\bm{8.46 \times 10^{-7}}$ \\
        \bottomrule
    \end{tabular*}
    {\raggedright\scriptsize $^{\ast}$Holds coordinate perturbation fixed at $0.05\,\angstrom$ across $\sigma \in [0.0064, 160]\,\angstrom$; absolute \texttt{FP32} gradient RMS scales from $3.87\times 10^{-12}$ to $2.40\times 10^{-5}$ while relative $L_2$ error stays invariant.
    $^{\dagger}$Summed GPU kernel durations (\texttt{Proj GEMM}, \texttt{QK+PV GEMM}, \texttt{Non-GEMM}, with non-GEMM share in parentheses, including split-$K$ \texttt{dW} merge) from one warm NSYS capture per arm; non-projection attention and gating ops remain strict IEEE \texttt{FP32} (\texttt{BF16}$\times$9 not measured on \texttt{SM80}).\par}
\end{table}

%% file: appendix/02_foldbench_protocol.tex
\clearpage
\suppressfloats[t]
\section{Benchmark Cohorts and Steric-Clash Evaluation Details}
\label{app:foldbench_protocol}

\subsection{Benchmark Cohorts and Evaluation Protocols}
\label{app:cohort_protocols}

\paragraph{OpenStructure~2.8 Inter-Chain Steric-Clash Penalty.}
Following default \texttt{Molck} preparation (stripping hydrogens, terminal \texttt{OXT}, and unknown atoms), inter-chain nonbonded heavy-atom pairs (\texttt{C, N, O, P, S}, excluding small molecules, ions, and waters) strictly between the two predicted polymer chains mapped to the reference interface are tested against OpenStructure~2.8 element radii~\citep{biasini2013openstructure}: any interatomic distance strictly below $(r_A + r_B - 1.5\,\angstrom)$---or below $1.03\,\angstrom$ for candidate disulfide bonds---flags an interface clash and penalizes the candidate as a failure ($0$ score; strictly inter-chain scope, excluding intra-chain atom pairs and any third chain in multi-chain assemblies).
Chain correspondences follow DockQv2~\citep{basu2016dockq,mirabello2024dockq} for protein--DNA and protein--RNA interfaces and OpenStructure \texttt{dockq} for protein--protein interfaces.
Unresolved or ambiguous chain mappings or missing clash records count as failures without fallback to lower-ranked candidates under Top-1 selection.

\paragraph{FoldBench 1,203-Interface Shared Cohort.}
Figure~\ref{fig:foldbench_eval} evaluates all seven predictors---\allowbreak AlphaFold~3~\citep{abramson2024alphafold3}, OpenDDE~v1~\citep{opendde2026}, Protenix Base v1.0.0~\citep{zhang2026protenixv1}, Mol-1~\citep{molence2026mol1}, Boltz-2~\citep{passaro2025boltz2}, \ofoldmedium{}, and \ofoldhigh{} (both \ofold{} models evaluated with high-noise \edr{} depth $D = 2$ at $\sigma \ge 16\,\angstrom$)---on the identical shared subset of $N = 1{,}203$ FoldBench~v1.0 interface targets~\citep{xu2026foldbench} ($266$ of $279$ protein--protein, $326$ of $330$ protein--DNA, $66$ of $70$ protein--RNA, and $545$ of $558$ protein--ligand targets, excluding $34$ targets where one or more predictors failed due to out-of-memory errors or unsupported chemical components).
Each model generates $5 \times 5 = 25$ candidates per target ($5$ random seeds $\times$ $5$ diffusion samples, $10$ trunk recycles, $200$ denoising steps).
For FoldBench protein--ligand interfaces ($n = 545$), success follows FoldBench's native criterion requiring joint ligand $\text{RMSD} < 2.0\,\angstrom$ and $\text{lDDT-PLI} > 0.8$ on the same candidate.

\paragraph{OpenBench 1,723-Interface Shared Cohort and PoseBusters Ligand Overlap Gate.}
Figures~\ref{fig:openbench_eval}--\ref{fig:openbench_pl_sim} evaluate eight predictors---\allowbreak AlphaFold~3~\citep{abramson2024alphafold3}, Boltz-1~\citep{wohlwend2024boltz1}, Protenix Base v1.0.0~\citep{zhang2026protenixv1}, OpenDDE~v1~\citep{opendde2026}, OpenDDE~v2~\citep{openddev2_2026}, Mol-1~\citep{molence2026mol1}, \ofoldhigh{}, and interaction-constrained \ofoldhighconstraint{} (a constraint-finetuned checkpoint conditioned at inference on reference-derived bilateral $\le 4.5\,\angstrom$ interface binding-site positions and four farthest-point-sampled inter-chain anchor contacts per interface)---across the identical shared subset of $N = 1{,}723$ OpenBench~v1.0.0~\citep{openbench2026} interface targets completed by all seven unconstrained predictors out of $1{,}762$ official post-cutoff interfaces ($310$ of $310$ protein--protein, $207$ of $208$ protein--DNA, $115$ of $115$ protein--RNA, and $1{,}091$ of $1{,}129$ protein--ligand targets; \ofoldhighconstraint{} covers $1{,}715$ of these shared interfaces, including $202$ protein--DNA and $112$ protein--RNA targets; \hyperlink{overview}{panel~b on page~1} compares unconstrained \ofoldhigh{} against OpenDDE~v2 across the four interface tasks).
Polymer interfaces require $\text{DockQ} \ge 0.23$ (ranked at Top-1 by $s_{\text{rank}}$ in Eq.~\eqref{eq:confidence_rank}, or each baseline's native ranking score) plus zero OST~2.8 inter-chain clashes under clash-penalized protocols; protein--ligand targets follow Runs~N'~Poses~\citep{skrinjar2026generalization,openbench2026}, requiring joint symmetry-aware $\text{BiSyRMSD} < 2.0\,\angstrom$ and $\text{lDDT-PLI} > 0.8$ (ranked at Top-1 by ligand--protein chain-pair $\text{iPTM}$) plus PoseBusters intermolecular receptor minimum-distance and volume-overlap checks~\citep{buttenschoen2024posebusters}, and are further stratified across eight SuCOS-pocket~\citep{leung2019sucos,skrinjar2026generalization} training-similarity bins ($0\text{--}20\%$ through $80\text{--}100\%$ relative to pre-cutoff PDB systems).

\paragraph{Protein\textendash Macrocycle Benchmark Post-2021 663-Complex Shared Cohort and PoseBusters Clash Gate.}
Figure~\ref{fig:macrocycle_eval} evaluates all nine predictors---\allowbreak\ofoldmedium{}, \ofoldhigh{}, Mol-1 (+Template)~\citep{molence2026mol1}, AlphaFold~3~\citep{abramson2024alphafold3}, Protenix Base v1.0.0~\citep{zhang2026protenixv1}, Boltz-1~\citep{wohlwend2024boltz1}, Boltz-2 (+Template)~\citep{passaro2025boltz2}, OpenDDE~v1.2.0~\citep{opendde2026}, and OpenDDE~v2~\citep{openddev2_2026}---across the identical shared subset of $N = 663$ Protein--Macrocycle Benchmark test complexes~\citep{yang2026macrocycle} completed by all nine models out of $683$ official post-2021 complexes ($\text{PDB} > \text{2021-09-30}$: $471$ of $486$ nonpeptidic macrocycles and $192$ of $197$ cyclic peptides; ring-size bins of $48, 88, 174, 151, 57, 73,$ and $72$ complexes; see \hyperlink{overview}{panels~a and~c on page~1}), all evaluated under uniform all-atom small-molecule ligand featurization (with centered and randomly rotated unprotonated reference conformers and $\le \text{2021-09-30}$ template date filtering).
OpenStructure~2.8 (\texttt{SCRMSDScorer} and \texttt{LDDTPLIScorer}, \texttt{add\_mdl\_contacts=False}) evaluates joint $\text{BiSyRMSD} < 2.0\,\angstrom$ and $\text{lDDT-PLI} > 0.8$ on the same candidate across seven primary ring-size bins ($< 10$, $10\text{--}14$, $15\text{--}19$, $20\text{--}24$, $25\text{--}29$, $30\text{--}34$, and $35\text{--}40$ ring atoms).
Under clash-penalized metrics (\textbf{clash-penalized Top-1} and \textbf{clash-penalized Oracle}), candidate poses must additionally pass both OpenBench PoseBusters~\citep{buttenschoen2024posebusters} intermolecular clash gates (\texttt{dock.yml}): (i) minimum ligand--protein heavy-atom distance $d \ge 0.75\,(r_{\text{vdW},1} + r_{\text{vdW},2})$, and (ii) van der Waals volume overlap with the receptor $\le 7.5\%$ of ligand volume at $0.8\,r_{\text{vdW}}$ (ignoring hydrogens, waters, and cofactors).

\subsection{Unfiltered versus Clash-Penalized Top-1 and Oracle Comparisons}
\label{app:clash_impact}

\begin{figure}[!htb]
    \centering
    \includegraphics[width=\linewidth]{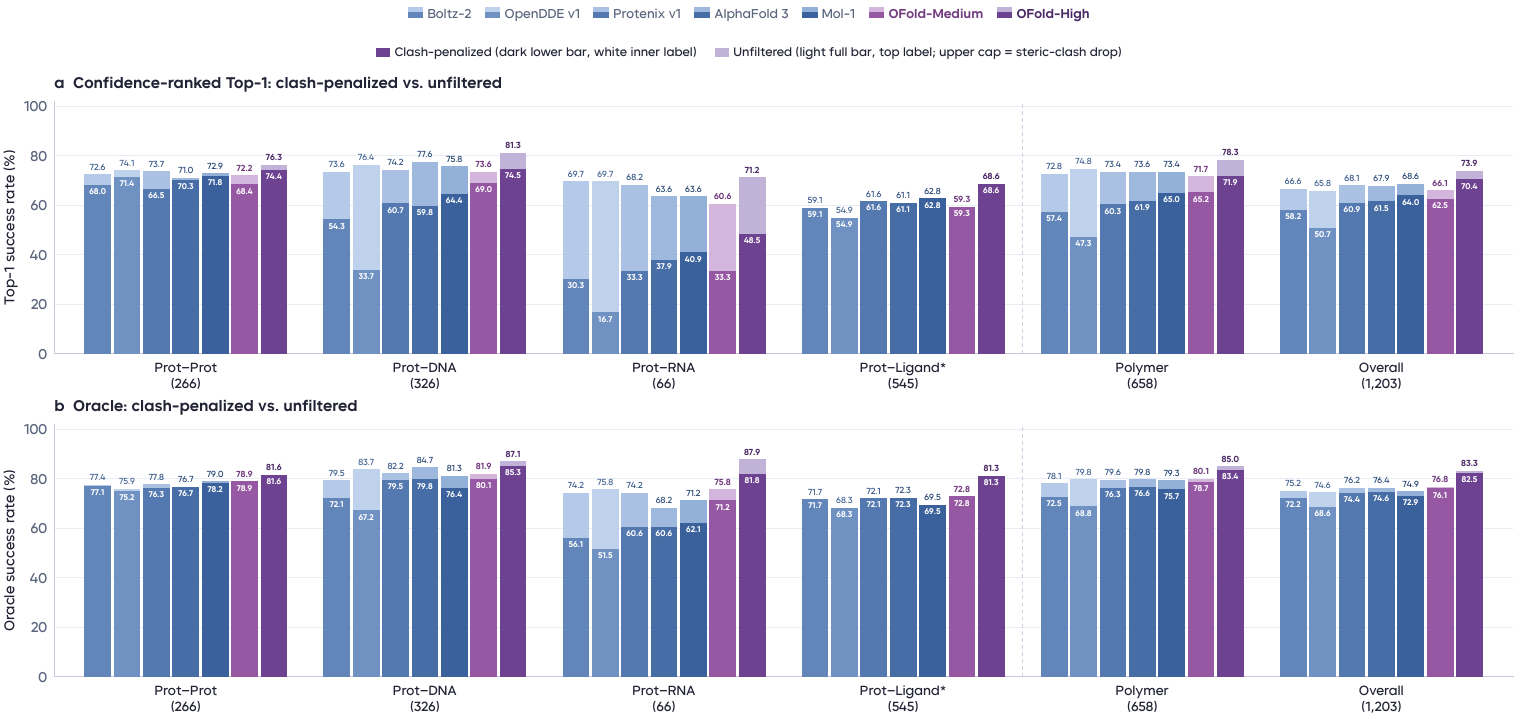}
    \vspace{-4pt}
    \caption{\textbf{FoldBench v1.0 clash-penalized versus unfiltered Top-1 and Oracle evaluation ($N = 1{,}203$ shared interfaces).}
    \textbf{a}, Confidence-ranked Top-1 and \textbf{b}, Oracle success rates across four interface tasks, the combined polymer cohort (\textbf{Polymer}, $n = 658$ shared across protein--protein, protein--DNA, and protein--RNA interfaces screened by OpenStructure~2.8 inter-chain heavy-atom clash checks, out of $679$ official polymer targets), and \textbf{Overall} ($N = 1{,}203$ shared out of $1{,}237$ official interfaces). All seven predictors are scored on the identical shared targets.
    Dark lower bars (bold white inner labels) report clash-penalized success rates and light full bars (top labels) report unfiltered $\text{DockQ} \ge 0.23$ (or ligand pose) success rates; upper light segments represent nominally accurate poses rejected due to inter-chain steric clashes. ($^*$FoldBench's native protein--ligand protocol evaluates joint $\text{RMSD} < 2.0\,\angstrom$ and $\text{lDDT-PLI} > 0.8$ without PoseBusters clash filtering.)}
    \label{fig:app_foldbench_clash}
\end{figure}

\begin{figure}[!htb]
    \centering
    \includegraphics[width=\linewidth]{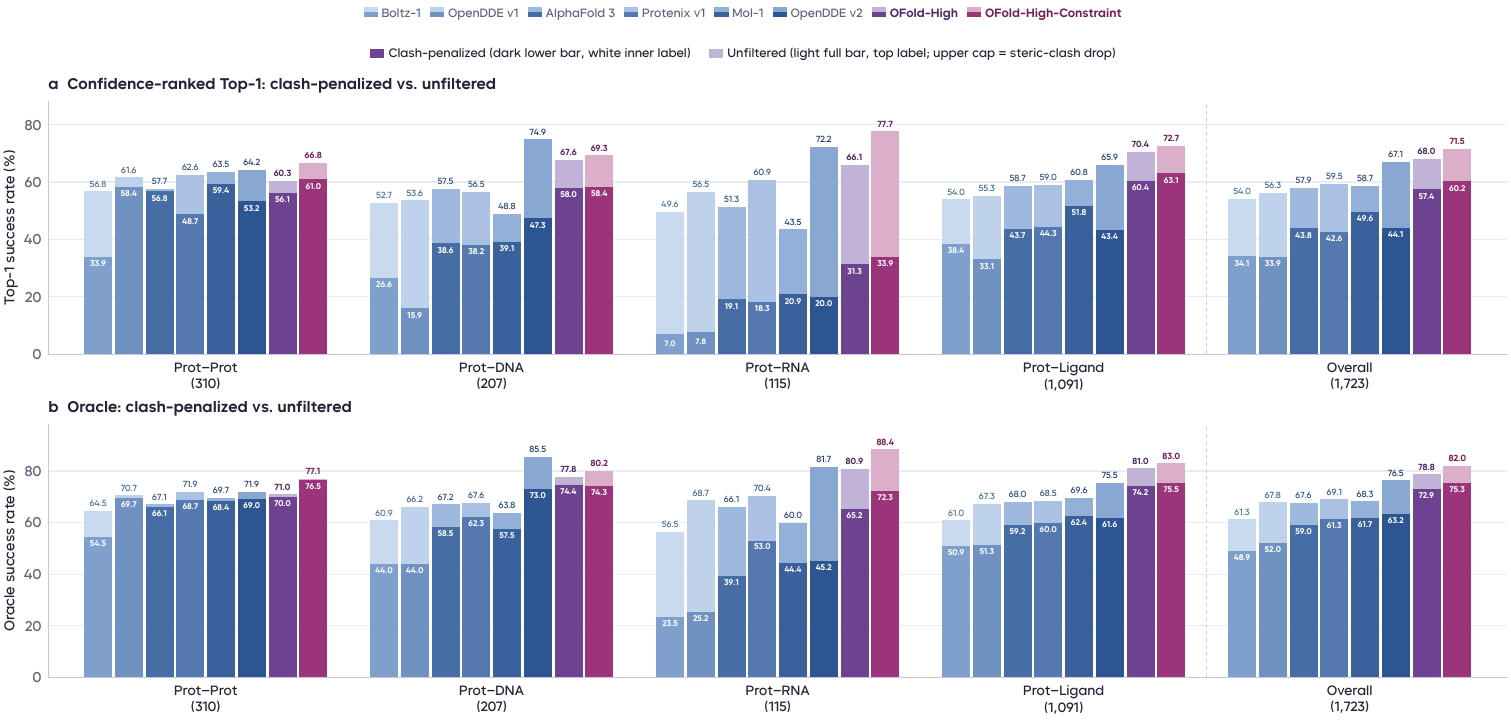}
    \vspace{-4pt}
    \caption{\textbf{OpenBench v1.0.0 clash-penalized versus unfiltered Top-1 and Oracle evaluation ($N = 1{,}723$ shared interfaces).}
    \textbf{a}, Confidence-ranked Top-1 and \textbf{b}, Oracle success rates across four unseen interaction tasks and \textbf{Overall} ($N = 1{,}723$ shared interfaces across all seven unconstrained predictors out of $1{,}762$ official targets; $1{,}715$ evaluated for \ofoldhighconstraint{}, including $202$ protein--DNA and $112$ protein--RNA interfaces).
    Dark lower bars (bold white inner labels) report clash-penalized success rates enforcing zero OpenStructure~2.8 inter-chain heavy-atom clashes on polymer interfaces ($\text{DockQ} \ge 0.23$) and PoseBusters intermolecular receptor-distance and volume-overlap validity on protein--ligand complexes ($\text{BiSyRMSD} < 2.0\,\angstrom$ and $\text{lDDT-PLI} > 0.8$); light full bars (top labels) report unfiltered superposition success rates, with upper light segments indicating steric-clash losses.}
    \label{fig:app_openbench_clash}
\end{figure}

\begin{figure}[!htb]
    \centering
    \includegraphics[width=\linewidth]{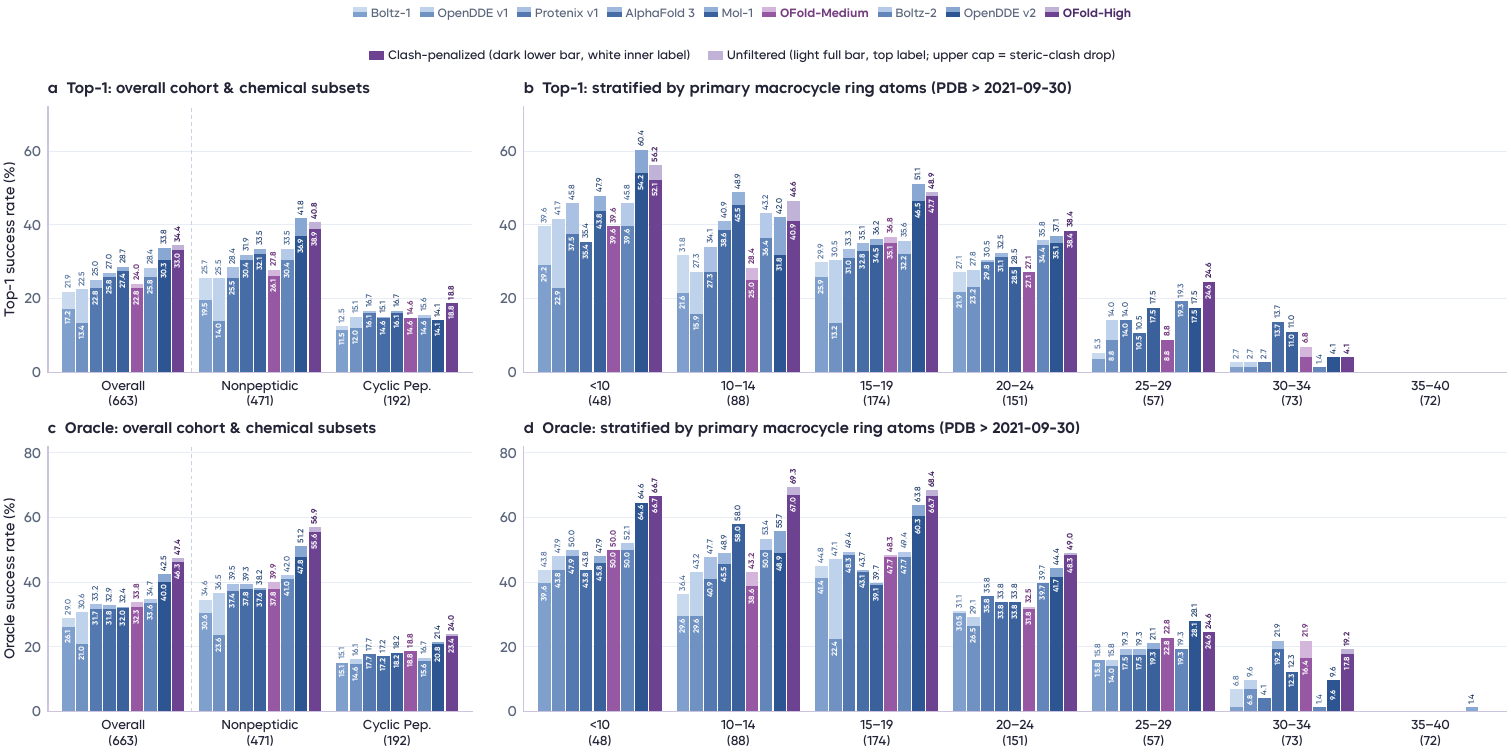}
    \vspace{-4pt}
    \caption{\textbf{Protein\textendash{}Macrocycle Benchmark clash-penalized versus unfiltered Top-1 and Oracle evaluation ($N = 663$ shared complexes).}
    \textbf{a},~\textbf{b}, Confidence-ranked Top-1 and \textbf{c},~\textbf{d}, Oracle success rates across the overall shared cohort and chemical-class subsets (\textbf{a},~\textbf{c}: nonpeptidic macrocycles, $n = 471$; cyclic peptides, $n = 192$; out of $683$ official post-2021 complexes) and across seven primary macrocycle ring-size bins (\textbf{b},~\textbf{d}: $< 10$ to $35\text{--}40$ ring atoms, $\text{PDB} > \text{2021-09-30}$). All nine predictors are scored on the identical shared complexes.
    Dark lower bars (bold white inner labels) report clash-penalized success rates passing PoseBusters intermolecular receptor-distance and van der Waals volume-overlap gates alongside joint $\text{BiSyRMSD} < 2.0\,\angstrom$ and $\text{lDDT-PLI} > 0.8$; light full bars (top labels) report unfiltered pose success rates.}
    \label{fig:app_macrocycle_clash}
\end{figure}

To quantify the empirical impact of steric verification across biomolecular modalities, Figures~\ref{fig:app_foldbench_clash}--\ref{fig:app_macrocycle_clash} decompose each benchmark evaluation into separate confidence-ranked Top-1 and Oracle layered bar charts, comparing clash-penalized success rates (dark lower bars) against unfiltered superposition success rates (light full bars, where the upper light segment measures nominally accurate predictions rejected due to inter-chain heavy-atom collisions or receptor volume overlap).

\paragraph{FoldBench Steric-Clash Analysis.}
As shown in Figure~\ref{fig:app_foldbench_clash}, steric collisions disproportionately penalize competing predictors on nucleic-acid interfaces while having minimal effect on \ofold{}.
Across all $1{,}203$ shared FoldBench~v1.0 interfaces, \ofoldmedium{} and \ofoldhigh{} incur the two smallest overall Oracle steric-clash penalties among all seven predictors at $0.7$ percentage points ($76.8\% \to 76.1\%$) and $0.8$ percentage points ($83.3\% \to 82.5\%$), respectively, compared with $1.7$ to $6.0$ percentage points across external baselines ($76.4\% \to 74.6\%$ for AlphaFold~3 down to $74.6\% \to 68.6\%$ for OpenDDE~v1; Figure~\ref{fig:app_foldbench_clash}b).
Across the $658$ shared polymer interfaces screened for OpenStructure~2.8 inter-chain heavy-atom clashes (\textbf{Polymer}: protein--protein, protein--DNA, and protein--RNA), \ofoldmedium{} and \ofoldhigh{} likewise record the lowest relative Top-1 clash-rejection rates among nominally accurate poses at $9.1\%$ ($71.7\% \to 65.2\%$) and $8.2\%$ ($78.3\% \to 71.9\%$), compared with $11.4\%$ to $36.8\%$ across competing methods (Figure~\ref{fig:app_foldbench_clash}a).
The gap is most pronounced on protein--RNA ($n = 66$) and protein--DNA ($n = 326$) interfaces, where competing baselines lose up to $53.0$ percentage points ($69.7\% \to 16.7\%$, or $76.1\%$ relative rejection) and $42.6$ percentage points ($76.4\% \to 33.7\%$, or $55.8\%$ relative rejection) of their unfiltered Top-1 hits to inter-chain collisions.

\paragraph{OpenBench Steric-Clash Analysis.}
Comparing unfiltered and clash-penalized predictions across OpenBench~v1.0.0 further demonstrates how steric verification reshapes cross-model rankings on unseen post-cutoff complexes (Figure~\ref{fig:app_openbench_clash}).
Before steric filtering, the strongest nominal baseline (OpenDDE~v2) approaches \ofoldhigh{} in raw superposition accuracy across all $1{,}723$ shared interfaces, reaching $76.5\%$ versus $78.8\%$ in unfiltered Oracle and $67.1\%$ versus $68.0\%$ in unfiltered Top-1---and even exceeds \ofoldhigh{} in raw unfiltered scores on protein--DNA ($74.9\%$ vs.\ $67.6\%$ Top-1) and protein--RNA ($72.2\%$ vs.\ $66.1\%$ Top-1).
However, geometric screening (OpenStructure~2.8 inter-chain clash checks on polymers and PoseBusters receptor-clash checks on protein--ligand targets) rejects $34.3\%$ ($23.0$ percentage points, $67.1\% \to 44.1\%$) of that baseline's nominal Top-1 hits overall, and on densely charged protein--RNA interfaces ($n = 115$) OpenDDE~v2 loses $72.3\%$ of its nominal Top-1 hits ($72.2\% \to 20.0\%$), with OpenDDE~v1 and Boltz-1 losing $86.2\%$ ($56.5\% \to 7.8\%$) and $86.0\%$ ($49.6\% \to 7.0\%$) to severe atomic interpenetration (Figure~\ref{fig:app_openbench_clash}a).
By contrast, \ofoldhigh{} achieves the lowest overall relative Oracle clash-rejection rate across OpenBench at $7.5\%$ ($78.8\% \to 72.9\%$, vs.\ $9.6\%$ to $23.4\%$ across baselines; Figure~\ref{fig:app_openbench_clash}b) and ties with Mol-1 for the lowest relative Top-1 rejection rate at $15.5\%$ ($68.0\% \to 57.4\%$, vs.\ $24.3\%$ to $39.8\%$ across remaining baselines), expanding its net clash-penalized lead over the second-best unconstrained method to $9.7$ Oracle and $7.8$ Top-1 percentage points, while \ofoldhighconstraint{} preserves similarly low relative clash-rejection rates ($8.1\%$ Oracle, $82.0\% \to 75.3\%$; $15.8\%$ Top-1, $71.5\% \to 60.2\%$).

\paragraph{Protein\textendash Macrocycle Steric-Clash Analysis.}
Across the $663$ shared test complexes of the Protein--Macrocycle Benchmark, PoseBusters intermolecular checks confirm that \ofoldhigh{} preserves high steric fidelity even on conformationally constrained macrocyclic ligands (Figure~\ref{fig:app_macrocycle_clash}).
Overall, \ofoldhigh{} achieves the lowest relative Top-1 clash-rejection rate among nominally accurate poses across all nine predictors at $4.0\%$ ($34.4\% \to 33.0\%$), compared with $4.2\%\text{--}40.3\%$ across external baselines ($5.0\%$ for \ofoldmedium{} [$24.0\% \to 22.8\%$]; $4.2\%$ for Mol-1 [$28.7\% \to 27.5\%$], $10.3\%$ for OpenDDE~v2 [$33.8\% \to 30.3\%$], $9.1\%$ for Boltz-2 [$28.4\% \to 25.8\%$], $21.4\%$ for Boltz-1 [$21.9\% \to 17.2\%$], and $40.3\%$ for OpenDDE~v1.2.0 [$22.5\% \to 13.4\%$]; Figure~\ref{fig:app_macrocycle_clash}a), while keeping severe receptor van der Waals volume-overlap violations ($> 7.5\%$ of ligand volume) below $0.15\%$.
In Oracle evaluation, \ofoldhigh{} similarly maintains a $2.2\%$ relative clash-rejection rate ($47.4\% \to 46.3\%$), compared with $6.0\%$ for OpenDDE~v2 ($42.5\% \to 40.0\%$) and $31.5\%$ for OpenDDE~v1 ($30.6\% \to 21.0\%$; Figure~\ref{fig:app_macrocycle_clash}c).
Stratified across primary macrocycle ring sizes (Figure~\ref{fig:app_macrocycle_clash}b,d), baseline PoseBusters rejections concentrate on compact and medium-sized rings ($< 10$ to $19$ ring atoms) tightly embedded within deep receptor pockets, whereas \ofoldhigh{} sustains minimal clash losses across all populated ring-size regimes.
\FloatBarrier

\FloatBarrier

%% file: appendix/04_emerging_modalities.tex
\clearpage
\section{Structural comparisons for emerging therapeutic modalities}%
\label{app:emerging_modalities}

\begingroup
\setlength{\intextsep}{6pt}
\begin{figure}[H]
    \centering
    \includegraphics[width=0.90\linewidth]{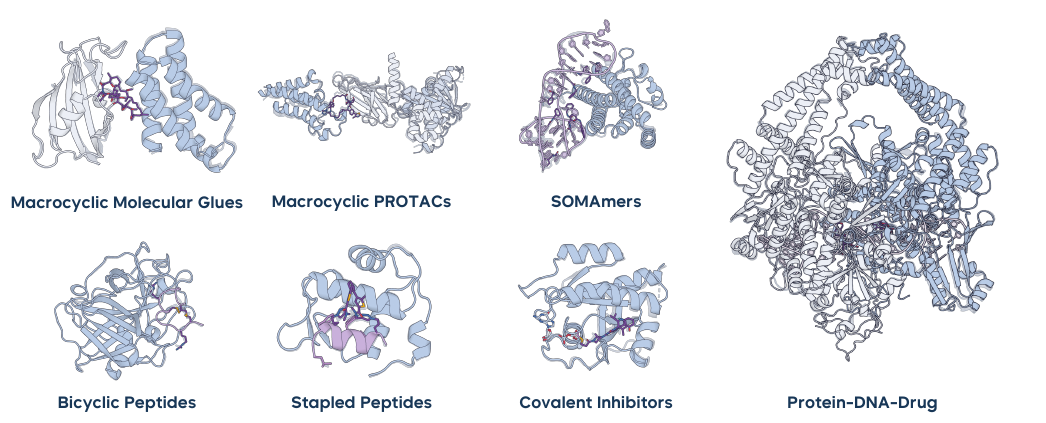}
    \caption{\textbf{Seven therapeutic complexes.} Experimental structures are shown in gray and \ofoldhigh{} Top-1 predictions in blue and purple.}
    \label{fig:app_emerging_modalities}
\end{figure}

\small
For each \ofoldhigh{} Top-1 prediction, we superpose the receptor C$\alpha$ atoms on the experimental structure and compute heavy-atom RMSDs for both the bound ligand or peptide and the entire complex in that same frame.
We report DockQ~\citep{basu2016dockq,mirabello2024dockq} for each indicated polymer interface and the fraction of native contacts recovered ($f_{\mathrm{nat}}$), defining a native contact as an interacting residue--residue (or residue--ligand) pair with at least one inter-partner heavy-atom distance $< 5\,\angstrom$.

\begin{itemize}[leftmargin=1.5em, itemsep=4pt, topsep=3pt, parsep=0pt]
    \item \textbf{Macrocyclic Molecular Glues (PDB:~1FAP).}
    Rapamycin bridges FKBP12 and the FRB domain of mTOR, contacting Asp37 and Gln53 on FKBP12 and Thr2098 and Tyr2105 on FRB~\citep{choi1996rapamycin}.
    The rapamycin and complex RMSDs are $0.32\,\angstrom$ and $1.25\,\angstrom$, respectively. The FKBP12\textendash{}FRB interface has a DockQ score of $0.950$ ($f_{\mathrm{nat}}=94.1\%$).

    \item \textbf{Macrocyclic PROTACs (PDB:~8YMB).}
    The macrocyclic degrader SHD931 bridges the second bromodomain of BRD4 and the VHL ubiquitin ligase complex, contacting Asn433 on BRD4 and Tyr98, Ser111 and His115 on VHL~\citep{li2024macrocyclic}.
    The SHD931 and complex RMSDs are $1.20\,\angstrom$ and $1.57\,\angstrom$, respectively. The BRD4\textendash{}VHL interface has a DockQ score of $0.853$ ($f_{\mathrm{nat}}=83.3\%$).

    \item \textbf{SOMAmers (PDB:~4NI7).}
    The slow off-rate modified DNA aptamer SL1025 binds interleukin-6 (IL-6), whose Arg16 and Lys27 contact aptamer nucleotide G29 and the phosphate of A13, respectively~\citep{gelinas2014interleukin}.
    The aptamer and complex RMSDs are $1.48\,\angstrom$ and $1.24\,\angstrom$, respectively. The IL-6\textendash{}DNA interface has a DockQ score of $0.876$ ($f_{\mathrm{nat}}=93.5\%$).

    \item \textbf{Protein\textendash{}DNA\textendash{}Drug Complexes (PDB:~3QX3).}
    Two etoposide molecules intercalate at the DNA cleavage sites of human topoisomerase~II$\beta$, each contacting protein residues Asp479 and Arg503 and DNA base G13~\citep{wu2011etoposide}.
    The ligand RMSD across both intercalation sites is $0.41\,\angstrom$, and the complex RMSD is $1.20\,\angstrom$. The interface between the two topoisomerase~II$\beta$ subunits has a DockQ score of $0.919$ ($f_{\mathrm{nat}}=88.9\%$).

    \item \textbf{Bicyclic Peptides (PDB:~4OS5).}
    UK603 is a disulfide-bridged bicyclic peptide inhibitor of urokinase-type plasminogen activator (uPA) cyclized via a noncanonical dithiol amino acid~\citep{chen2014dithiol}. Two disulfide bonds close the peptide loops; within the uPA catalytic pocket, peptide Arg6 contacts Ser190 while peptide Glu9 contacts His57 and Ser195.
    The peptide and complex RMSDs are $3.31\,\angstrom$ and $1.41\,\angstrom$, respectively. The uPA\textendash{}UK603 interface has a DockQ score of $0.749$ ($f_{\mathrm{nat}}=90.0\%$).

    \item \textbf{Stapled Peptides (PDB:~6Y4Q).}
    The diarylethene-stapled p53 mimic Ac-LTFGEYWAQLAS binds MDM2 through contacts between peptide residues Phe3 and Trp7 and MDM2 pocket residues Gln72 and Leu54, respectively~\citep{strizhak2020diarylethene}.
    Heavy-atom RMSDs are $0.94\,\angstrom$ for the peptide chain alone ($0.96\,\angstrom$ including the diarylethene staple) and $0.87\,\angstrom$ across the full MDM2\textendash{}peptide complex, with $\text{DockQ} = 0.980$ ($f_{\text{nat}} = 97.4\%$) across the MDM2\textendash{}peptide interface.

    \item \textbf{Covalent Inhibitors (PDB:~6OIM).}
    Sotorasib (AMG~510) forms a covalent bond with Cys12 of GDP-bound KRAS~G12C and contacts Arg68 and Tyr96 on KRAS~\citep{canon2019kras}.
    The drug and complex RMSDs are $1.14\,\angstrom$ and $1.46\,\angstrom$, respectively. For this single-chain protein\textendash{}ligand complex, we report recovery of 20 of 22 native KRAS\textendash{}sotorasib contacts ($f_{\mathrm{nat}}=90.9\%$) in place of an interchain DockQ score.
\end{itemize}
\endgroup

%% file: references.bib
@article{jumper2021alphafold,
  title   = {Highly accurate protein structure prediction with {AlphaFold}},
  author  = {Jumper, John and Evans, Richard and Pritzel, Alexander and Green, Tim and Figurnov, Michael and Ronneberger, Olaf and Tunyasuvunakool, Kathryn and Bates, Russ and {\v{Z}}{\'\i}dek, Augustin and Potapenko, Anna and others},
  journal = {Nature},
  volume  = {596},
  number  = {7873},
  pages   = {583--589},
  year    = {2021},
  doi     = {10.1038/s41586-021-03819-2}
}

@article{evans2021multimer,
  title   = {Protein complex prediction with {AlphaFold-Multimer}},
  author  = {Evans, Richard and O'Neill, Michael and Pritzel, Alexander and Antropova, Natasha and Senior, Andrew and Green, Tim and {\v{Z}}{\'\i}dek, Augustin and Bates, Russ and Blackwell, Sam and Yim, Jason and others},
  journal = {bioRxiv},
  year    = {2021},
  doi     = {10.1101/2021.10.04.463034}
}

@article{baek2021rosettafold,
  title   = {Accurate prediction of protein structures and interactions using a three-track neural network},
  author  = {Baek, Minkyung and DiMaio, Frank and Anishchenko, Ivan and Dauparas, Justas and Ovchinnikov, Sergey and Lee, Gyu Rie and Wang, Jue and Cong, Qian and Kinch, Lisa N. and Schaeffer, R. Dustin and others},
  journal = {Science},
  volume  = {373},
  number  = {6557},
  pages   = {871--876},
  year    = {2021},
  doi     = {10.1126/science.abj8754}
}

@article{trott2010autodock,
  title   = {{AutoDock Vina}: Improving the speed and accuracy of docking with a new scoring function, efficient optimization, and multithreading},
  author  = {Trott, Oleg and Olson, Arthur J.},
  journal = {Journal of Computational Chemistry},
  volume  = {31},
  number  = {2},
  pages   = {455--461},
  year    = {2010},
  doi     = {10.1002/jcc.21334}
}

@article{kozakov2017cluspro,
  title   = {The {ClusPro} web server for protein--protein docking},
  author  = {Kozakov, Dima and Hall, David R. and Xia, Bing and Porter, Kathryn A. and Padhorny, Dzmitry and Yueh, Christine and Beglov, Dmitri and Vajda, Sandor},
  journal = {Nature Protocols},
  volume  = {12},
  number  = {2},
  pages   = {255--278},
  year    = {2017},
  doi     = {10.1038/nprot.2016.169}
}

@article{abramson2024alphafold3,
  title   = {Accurate structure prediction of biomolecular interactions with {AlphaFold 3}},
  author  = {Abramson, Josh and Adler, Jonas and Dunger, Jack and Evans, Richard and Green, Tim and Pritzel, Alexander and Ronneberger, Olaf and Willmore, Lindsay and Ballard, Andrew J. and Bambrick, Joshua and others},
  journal = {Nature},
  volume  = {630},
  number  = {8016},
  pages   = {493--500},
  year    = {2024},
  doi     = {10.1038/s41586-024-07487-w}
}

@article{krishna2024rfaa,
  title   = {Generalized biomolecular modeling and design with {RoseTTAFold All-Atom}},
  author  = {Krishna, Rohith and Wang, Jue and Ahern, Woody and Sturmfels, Pascal and Venkatesh, Preetham and Kalvet, Indrek and Lee, Gyu Rie and Morey-Burrows, Felix S. and Anishchenko, Ivan and Humphreys, Ian R. and others},
  journal = {Science},
  volume  = {384},
  number  = {6693},
  pages   = {eadl2528},
  year    = {2024},
  doi     = {10.1126/science.adl2528}
}

@article{buttenschoen2024posebusters,
  title   = {{PoseBusters}: {AI}-based docking methods fail to generate physically valid poses or generalise to novel sequences},
  author  = {Buttenschoen, Martin and Morris, Garrett M. and Deane, Charlotte M.},
  journal = {Chemical Science},
  volume  = {15},
  number  = {9},
  pages   = {3130--3139},
  year    = {2024},
  doi     = {10.1039/D3SC04185A}
}

@article{xu2026foldbench,
  title   = {Benchmarking all-atom biomolecular structure prediction with {FoldBench}},
  author  = {Xu, Sheng and Feng, Qiantai and Qiao, Lifeng and Wu, Hao and Shen, Tao and Cheng, Yu and Zheng, Shuangjia and Sun, Siqi},
  journal = {Nature Communications},
  volume  = {17},
  number  = {1},
  eid     = {442},
  year    = {2026},
  doi     = {10.1038/s41467-025-67127-3}
}

@article{wohlwend2024boltz1,
  title   = {{Boltz-1}: Democratizing biomolecular interaction modeling},
  author  = {Wohlwend, Jeremy and Corso, Gabriele and Passaro, Saro and Getz, Noah and Reveiz, Mateo and Leidal, Ken and Swiderski, Wojtek and Atkinson, Liam and Portnoi, Tally and Chinn, Itamar and Silterra, Jacob and Jaakkola, Tommi and Barzilay, Regina},
  journal = {bioRxiv},
  year    = {2024},
  doi     = {10.1101/2024.11.19.624167}
}

@article{passaro2025boltz2,
  title   = {{Boltz-2}: Towards accurate and efficient binding affinity prediction},
  author  = {Passaro, Saro and Corso, Gabriele and Wohlwend, Jeremy and Reveiz, Mateo and Thaler, Stephan and Somnath, Vignesh Ram and Getz, Noah and Portnoi, Tally and Roy, Julien and Stark, Hannes and Kwabi-Addo, David and Beaini, Dominique and Jaakkola, Tommi and Barzilay, Regina},
  journal = {bioRxiv},
  year    = {2025},
  doi     = {10.1101/2025.06.14.659707}
}

@article{molence2026mol1,
  title   = {{Mol-1}: Open frontier biomolecular intelligence},
  author  = {{Molence Research Team}},
  journal = {arXiv preprint arXiv:2612.08103},
  year    = {2026}
}

@article{zhou2025seedfold,
  title   = {{SeedFold}: Scaling biomolecular structure prediction},
  author  = {Zhou, Yi and Lu, Chan and Ma, Yiming and Qu, Wei and Ye, Fei and Zhang, Kexin and Wang, Lan and Gui, Minrui and Gu, Quanquan},
  journal = {arXiv preprint arXiv:2512.24354},
  year    = {2025}
}

@article{bytedance2025protenix,
  title   = {{Protenix} -- {Advancing} structure prediction through a comprehensive {AlphaFold3} reproduction},
  author  = {{ByteDance AML AI4Science Team} and Chen, Xinshi and Zhang, Yuxuan and Lu, Chan and Ma, Wenzhi and Guan, Jiaqi and Gong, Chengyue and Yang, Jincai and Zhang, Hanyu and Zhang, Ke and Wu, Shenghao and Zhou, Kuangqi and Yang, Yanping and Liu, Zhenyu and Wang, Lan and Shi, Bo and Shi, Shaochen and Xiao, Wenzhi},
  journal = {bioRxiv},
  year    = {2025},
  doi     = {10.1101/2025.01.08.631967}
}

@article{zhang2026protenixv1,
  title   = {{Protenix-v1}: Toward high-accuracy open-source biomolecular structure prediction},
  author  = {Zhang, Yuxuan and Gong, Chengyue and Zhang, Hanyu and Ma, Wenzhi and Liu, Zhenyu and Chen, Xinshi and Guan, Jiaqi and Wang, Lan and Yang, Yanping and Xia, Yu and Xiao, Wenzhi},
  journal = {bioRxiv},
  year    = {2026},
  doi     = {10.64898/2026.02.05.703733}
}

@article{bytedance2026protenixv2,
  title   = {{Protenix-v2}: Broadening the reach of structure prediction and biomolecular design},
  author  = {Zhang, Yuxuan and Gong, Chengyue and Sun, Jinyuan and Guan, Jiaqi and Ren, Milong and Xue, Song and Zhang, Hanyu and Ma, Wenzhi and Liu, Zhenyu and Chen, Xinshi and Xiao, Wenzhi},
  journal = {bioRxiv},
  year    = {2026},
  doi     = {10.64898/2026.04.10.717613}
}

@misc{nvidia2025cuequivariance,
  title        = {{NVIDIA cuEquivariance}},
  author       = {{NVIDIA Corporation}},
  howpublished = {NVIDIA Developer Software Documentation},
  year         = {2025},
  url          = {https://developer.nvidia.com/cuequivariance}
}

@misc{anthropic2026flashpairformer,
  title        = {How {Claude} is uplifting biomolecular modeling},
  author       = {{Anthropic}},
  howpublished = {Anthropic Research Technical Report and Kernel Release},
  year         = {2026},
  url          = {https://www.anthropic.com/research/claude-uplifts-biomolecular-modeling}
}

@misc{chen2026oops,
  title        = {{OOps}},
  author       = {Chen, Zhiyuan},
  howpublished = {Software repository},
  year         = {2026},
  url          = {https://github.com/OTeam-AI4S/OOps}
}

@misc{chen2026ofoldx,
  title        = {{OFoldX}},
  author       = {Chen, Zhiyuan},
  howpublished = {Software repository},
  year         = {2026},
  url          = {https://github.com/OTeam-AI4S/OFoldX}
}

@misc{chen2026danling,
  title        = {{DanLing}},
  author       = {Chen, Zhiyuan},
  howpublished = {Software repository},
  year         = {2026},
  url          = {https://github.com/ZhiyuanChen/DanLing}
}

@misc{jordan2024muon,
  title        = {{Muon}: An optimizer for hidden layers in neural networks},
  author       = {Jordan, Keller and Jin, Yuchen and Boza, Vlado and You, Jiacheng and Cesista, Franz and Newhouse, Laker and Bernstein, Jeremy},
  howpublished = {Online technical article},
  year         = {2024},
  url          = {https://kellerjordan.github.io/posts/muon/}
}

@article{liu2025muonscaling,
  title   = {{Muon} is scalable for {LLM} training},
  author  = {Liu, Jingyuan and Su, Jianlin and Yao, Xingcheng and Jiang, Zhejun and Lai, Guokun and Du, Yulun and Qin, Yidao and Xu, Weixin and Lu, Enzhe and Yan, Junjie and others},
  journal = {arXiv preprint arXiv:2502.16982},
  year    = {2025}
}

@inproceedings{dai2024deepseekmoe,
  title     = {{DeepSeekMoE}: Towards ultimate expert specialization in mixture-of-experts language models},
  author    = {Dai, Damai and Deng, Chengqi and Zhao, Chenggang and Xu, R. X. and Gao, Huazuo and Chen, Deli and Li, Jiashi and Zeng, Wangding and Yu, Xingkai and Wu, Y. and Xie, Zhenda and Li, Y. K. and Huang, Panpan and Luo, Fuli and Ruan, Chong and Sui, Zhifang and Liang, Wenfeng},
  booktitle = {Proceedings of the 62nd Annual Meeting of the Association for Computational Linguistics (Volume 1: Long Papers)},
  pages     = {1280--1297},
  year      = {2024},
  doi       = {10.18653/v1/2024.acl-long.70}
}

@article{wang2024noaux,
  title   = {Auxiliary-loss-free load balancing strategy for mixture-of-experts},
  author  = {Wang, Lean and Gao, Huazuo and Zhao, Chenggang and Sun, Xu and Dai, Damai},
  journal = {arXiv preprint arXiv:2408.15664},
  year    = {2024}
}

@article{liu2024deepseekv3,
  title   = {{DeepSeek-V3} technical report},
  author  = {{DeepSeek-AI}},
  journal = {arXiv preprint arXiv:2412.19437},
  year    = {2024}
}

@inproceedings{shazeer2017moe,
  title     = {Outrageously Large Neural Networks: The Sparsely-Gated Mixture-of-Experts Layer},
  author    = {Shazeer, Noam and Mirhoseini, Azalia and Maziarz, Krzysztof and Davis, Andy and Le, Quoc and Hinton, Geoffrey and Dean, Jeff},
  booktitle = {International Conference on Learning Representations},
  year      = {2017},
  url       = {https://openreview.net/forum?id=B1ckMDqlg}
}

@inproceedings{lepikhin2021gshard,
  title     = {{GShard}: Scaling Giant Models with Conditional Computation and Automatic Sharding},
  author    = {Lepikhin, Dmitry and Lee, HyoukJoong and Xu, Yuanzhong and Chen, Dehao and Firat, Orhan and Huang, Yanping and Krikun, Maxim and Shazeer, Noam and Chen, Zhifeng},
  booktitle = {International Conference on Learning Representations},
  year      = {2021},
  url       = {https://openreview.net/forum?id=qrwe7XHTmYb}
}

@article{fedus2022switch,
  title   = {{Switch Transformers}: Scaling to trillion parameter models with simple and efficient sparsity},
  author  = {Fedus, William and Zoph, Barret and Shazeer, Noam},
  journal = {Journal of Machine Learning Research},
  volume  = {23},
  number  = {120},
  pages   = {1--39},
  year    = {2022}
}

@article{salmani2025vaerma,
  title   = {Sampling and loss weights in multi-domain training},
  author  = {Salmani, Mahdi and Worah, Pratik and Razaviyayn, Meisam and Mirrokni, Vahab},
  journal = {arXiv preprint arXiv:2511.06913},
  year    = {2025}
}

@inproceedings{karras2022edm,
  title     = {Elucidating the Design Space of Diffusion-Based Generative Models},
  author    = {Karras, Tero and Aittala, Miika and Aila, Timo and Laine, Samuli},
  booktitle = {Advances in Neural Information Processing Systems},
  volume    = {35},
  pages     = {26565--26577},
  year      = {2022},
  url       = {https://openreview.net/forum?id=k7FuTOWMOc7}
}

@inproceedings{dao2024flashattention2,
  title     = {{FlashAttention-2}: Faster Attention with Better Parallelism and Work Partitioning},
  author    = {Dao, Tri},
  booktitle = {International Conference on Learning Representations},
  year      = {2024},
  url       = {https://openreview.net/forum?id=mZn2Xyh9Ec}
}

@inproceedings{loshchilov2019adamw,
  title     = {Decoupled Weight Decay Regularization},
  author    = {Loshchilov, Ilya and Hutter, Frank},
  booktitle = {International Conference on Learning Representations},
  year      = {2019},
  url       = {https://openreview.net/forum?id=Bkg6RiCqY7}
}

@article{kabsch1976rotation,
  title   = {A solution for the best rotation to relate two sets of vectors},
  author  = {Kabsch, Wolfgang},
  journal = {Acta Crystallographica Section A},
  volume  = {32},
  number  = {5},
  pages   = {922--923},
  year    = {1976},
  doi     = {10.1107/S0567739476001873}
}

@article{zhang2004tmscore,
  title   = {Scoring function for automated assessment of protein structure template quality},
  author  = {Zhang, Yang and Skolnick, Jeffrey},
  journal = {Proteins: Structure, Function, and Bioinformatics},
  volume  = {57},
  number  = {4},
  pages   = {702--710},
  year    = {2004},
  doi     = {10.1002/prot.20264}
}

@article{mariani2013lddt,
  title   = {{lDDT}: a local superposition-free score for comparing protein structures and models using distance difference tests},
  author  = {Mariani, Valerio and Biasini, Marco and Barbato, Alessandro and Schwede, Torsten},
  journal = {Bioinformatics},
  volume  = {29},
  number  = {21},
  pages   = {2722--2728},
  year    = {2013},
  doi     = {10.1093/bioinformatics/btt473}
}

@article{basu2016dockq,
  title   = {{DockQ}: A quality measure for protein-protein docking models},
  author  = {Basu, Sankar and Wallner, Bj{\"o}rn},
  journal = {PLOS ONE},
  volume  = {11},
  number  = {8},
  pages   = {e0161879},
  year    = {2016},
  doi     = {10.1371/journal.pone.0161879}
}

@article{mirabello2024dockq,
  title   = {{DockQ v2}: improved automatic quality measure for protein multimers, nucleic acids, and small molecules},
  author  = {Mirabello, Claudio and Wallner, Bj{\"o}rn},
  journal = {Bioinformatics},
  volume  = {40},
  number  = {10},
  pages   = {btae586},
  year    = {2024},
  doi     = {10.1093/bioinformatics/btae586}
}

@article{opendde2026,
  title   = {Folding, reasoning, and scaling with {Open-source Drug Discovery Engine}},
  author  = {{Aureka AI OpenDDE project}},
  journal = {arXiv preprint arXiv:2607.03787},
  year    = {2026}
}

@misc{openddev2_2026,
  title        = {{OpenDDE-v2}: Closing the loop for recursive learning on biologics at scale},
  author       = {{Aureka AI Research}},
  howpublished = {Technical report},
  year         = {2026},
  url          = {https://github.com/aurekaresearch/OpenDDE/blob/main/assets/OpenDDE_v2.pdf}
}

@misc{openbench2026,
  title        = {{OpenBench}},
  author       = {{Aureka AI Research Team}},
  howpublished = {Benchmark dataset and evaluation software, version 1.0.0},
  year         = {2026},
  url          = {https://github.com/aurekaresearch/OpenBench/releases/tag/v1.0.0}
}

@article{berman2000pdb,
  title   = {The {Protein Data Bank}},
  author  = {Berman, Helen M. and Westbrook, John and Feng, Zukang and Gilliland, Gary and Bhat, T. N. and Weissig, Helge and Shindyalov, Ilya N. and Bourne, Philip E.},
  journal = {Nucleic Acids Research},
  volume  = {28},
  number  = {1},
  pages   = {235--242},
  year    = {2000},
  doi     = {10.1093/nar/28.1.235}
}

@inproceedings{peebles2023dit,
  title     = {Scalable diffusion models with transformers},
  author    = {Peebles, William and Xie, Saining},
  booktitle = {Proceedings of the IEEE/CVF International Conference on Computer Vision},
  pages     = {4195--4205},
  year      = {2023},
  doi       = {10.1109/ICCV51070.2023.00387}
}

@article{liu2025bindingdb,
  title   = {{BindingDB} in 2024: a {FAIR} knowledgebase of protein-small molecule binding data},
  author  = {Liu, Tiqing and Hwang, Linda and Burley, Stephen K. and Nitsche, Carmen I. and Southan, Christopher and Walters, W. Patrick and Gilson, Michael K.},
  journal = {Nucleic Acids Research},
  volume  = {53},
  number  = {D1},
  pages   = {D1633--D1644},
  year    = {2025},
  doi     = {10.1093/nar/gkae1075}
}

@article{richardson2023mgnify,
  title   = {{MGnify}: the microbiome sequence data analysis resource in 2023},
  author  = {Richardson, Lorna and Allen, Ben and Baldi, Germana and Beracochea, Martin and Bileschi, Maxwell L. and Burdett, Tony and Burgin, Josephine and Caballero-P{\'e}rez, Juan and Cochrane, Guy and Colwell, Lucy J. and others},
  journal = {Nucleic Acids Research},
  volume  = {51},
  number  = {D1},
  pages   = {D753--D759},
  year    = {2023},
  doi     = {10.1093/nar/gkac1080}
}

@article{varadi2024afdb,
  title   = {{AlphaFold Protein Structure Database} in 2024: providing structure coverage for over 214 million protein sequences},
  author  = {Varadi, Mihaly and Bertoni, Damian and Magana, Paulyna and Paramval, Urmila and Pidruchna, Ivanna and Radhakrishnan, Malarvizhi and Tsenkov, Maxim and Nair, Sreenath and Mirdita, Milot and Yeo, Jingi and others},
  journal = {Nucleic Acids Research},
  volume  = {52},
  number  = {D1},
  pages   = {D368--D375},
  year    = {2024},
  doi     = {10.1093/nar/gkad1011}
}

@misc{openfold3preview2_2026,
  title        = {{OpenFold3-preview2} technical report},
  author       = {{The OpenFold3 Team}},
  howpublished = {Technical report},
  year         = {2026},
  url          = {https://portal.openfold.io/reports/of3p2_technical_report.pdf}
}

@article{song2023ds4sci,
  title   = {{DeepSpeed4Science} {Initiative}: Enabling large-scale scientific discovery through sophisticated {AI} system technologies},
  author  = {Song, Shuaiwen Leon and Kruft, Bonnie and Zhang, Minjia and Li, Conglong and Chen, Shiyang and Zhang, Chengming and Tanaka, Masahiro and Wu, Xiaoxia and Rasley, Jeff and Awan, Ammar Ahmad and others},
  journal = {arXiv preprint arXiv:2310.04610},
  year    = {2023}
}

@article{biasini2013openstructure,
  title   = {{OpenStructure}: an integrated software framework for computational structural biology},
  author  = {Biasini, Marco and Schmidt, Tobias and Bienert, Stefan and Mariani, Valerio and Studer, Gabriel and Haas, J{\"u}rgen and Johner, Nicolas and Schenk, Andreas D. and Philippsen, Ansgar and Schwede, Torsten},
  journal = {Acta Crystallographica Section D: Biological Crystallography},
  volume  = {69},
  number  = {5},
  pages   = {701--709},
  year    = {2013},
  doi     = {10.1107/S0907444913007051}
}

@article{yang2026macrocycle,
  title   = {Evaluating cofolding methods for protein--macrocycle structure prediction},
  author  = {Yang, Yanqing and Wang, Zhanfeng and Zhang, Wangzixi and Zheng, Hang and Zou, Rongfeng},
  journal = {ChemRxiv},
  year    = {2026},
  doi     = {10.26434/chemrxiv.15012755/v1}
}

@article{ozaki2012error,
  title   = {Error-free transformations of matrix multiplication by using fast routines of matrix multiplication and its applications},
  author  = {Ozaki, Katsuhisa and Ogita, Takeshi and Oishi, Shin'ichi and Rump, Siegfried M.},
  journal = {Numerical Algorithms},
  volume  = {59},
  number  = {1},
  pages   = {95--118},
  year    = {2012},
  doi     = {10.1007/s11075-011-9478-1}
}

@article{ootomo2022recovering,
  title   = {Recovering single precision accuracy from {Tensor Cores} while surpassing the {FP32} theoretical peak performance},
  author  = {Ootomo, Hiroyuki and Yokota, Rio},
  journal = {The International Journal of High Performance Computing Applications},
  volume  = {36},
  number  = {4},
  pages   = {475--491},
  year    = {2022},
  doi     = {10.1177/10943420221090256}
}

@article{skrinjar2026generalization,
  title   = {Evaluating generalization in protein--ligand cofolding methods},
  author  = {{\v{S}}krinjar, Peter and Eberhardt, J{\'e}r{\^o}me and Studer, Gabriel and Tauriello, Gerardo and Schwede, Torsten and Durairaj, Janani},
  journal = {Nature Structural \& Molecular Biology},
  volume  = {33},
  number  = {5},
  pages   = {782--794},
  year    = {2026},
  doi     = {10.1038/s41594-026-01797-5}
}

@inproceedings{sener2018multitask,
  title     = {Multi-task learning as multi-objective optimization},
  author    = {Sener, Ozan and Koltun, Vladlen},
  booktitle = {Advances in Neural Information Processing Systems},
  volume    = {31},
  pages     = {525--536},
  year      = {2018}
}

@inproceedings{rajbhandari2022deepspeedmoe,
  title     = {{DeepSpeed-MoE}: Advancing mixture-of-experts inference and training to power next-generation {AI} scale},
  author    = {Rajbhandari, Samyam and Li, Conglong and Yao, Zhewei and Zhang, Minjia and Aminabadi, Reza Yazdani and Awan, Ammar Ahmad and Rasley, Jeff and He, Yuxiong},
  booktitle = {Proceedings of the 39th International Conference on Machine Learning},
  volume    = {162},
  pages     = {18332--18346},
  year      = {2022}
}

@article{jiang2024mixtral,
  title   = {{Mixtral} of experts},
  author  = {Jiang, Albert Q. and Sablayrolles, Alexandre and Roux, Antoine and Mensch, Arthur and Savary, Blanche and Bamford, Chris and Chaplot, Devendra Singh and de las Casas, Diego and Bou Hanna, Emma and Bressand, Florian and others},
  journal = {arXiv preprint arXiv:2401.04088},
  year    = {2024}
}

@article{shannon1948mathematical,
  title   = {A mathematical theory of communication},
  author  = {Shannon, Claude E.},
  journal = {The Bell System Technical Journal},
  volume  = {27},
  number  = {3},
  pages   = {379--423},
  year    = {1948},
  doi     = {10.1002/j.1538-7305.1948.tb01338.x}
}

@article{hill1973diversity,
  title   = {Diversity and evenness: A unifying notation and its consequences},
  author  = {Hill, M. O.},
  journal = {Ecology},
  volume  = {54},
  number  = {2},
  pages   = {427--432},
  year    = {1973},
  doi     = {10.2307/1934352}
}

@article{polyak1992acceleration,
  title   = {Acceleration of stochastic approximation by averaging},
  author  = {Polyak, Boris T. and Juditsky, Anatoli B.},
  journal = {SIAM Journal on Control and Optimization},
  volume  = {30},
  number  = {4},
  pages   = {838--855},
  year    = {1992},
  doi     = {10.1137/0330046}
}

@inproceedings{rao2021msatransformer,
  title     = {{MSA Transformer}},
  author    = {Rao, Roshan M. and Liu, Jason and Verkuil, Robert and Meier, Joshua and Canny, John F. and Abbeel, Pieter and Sercu, Tom and Rives, Alexander},
  booktitle = {Proceedings of the 38th International Conference on Machine Learning},
  volume    = {139},
  pages     = {8844--8856},
  year      = {2021}
}

@article{steinegger2017mmseqs2,
  title   = {{MMseqs2} enables sensitive protein sequence searching for the analysis of massive data sets},
  author  = {Steinegger, Martin and S{\"o}ding, Johannes},
  journal = {Nature Biotechnology},
  volume  = {35},
  number  = {11},
  pages   = {1026--1028},
  year    = {2017},
  doi     = {10.1038/nbt.3988}
}

@misc{landrum2024rdkit,
  title        = {{RDKit}: Open-source cheminformatics},
  author       = {Landrum, Greg and Tosco, Paolo and Rodriguez, Ricardo and Kelley, Brian and Cosgrove, David and Vianello, Riccardo and sriniker and Gedeck, Peter and Jones, Gareth and others},
  howpublished = {Zenodo},
  year         = {2026},
  doi          = {10.5281/zenodo.24569577},
  url          = {https://www.rdkit.org}
}

@inproceedings{xie2023doremi,
  title     = {{DoReMi}: Optimizing Data Mixtures Speeds Up Language Model Pretraining},
  author    = {Xie, Sang Michael and Pham, Hieu and Dong, Xuanyi and Du, Nan and Liu, Hanxiao and Lu, Yifeng and Liang, Percy and Le, Quoc V. and Ma, Tengyu and Yu, Adams Wei},
  booktitle = {Advances in Neural Information Processing Systems},
  volume    = {36},
  pages     = {69798--69818},
  year      = {2023},
  url       = {https://openreview.net/forum?id=lXuByUeHhd}
}

@article{neyman1934allocation,
  title   = {On the two different aspects of the representative method: The method of stratified sampling and the method of purposive selection},
  author  = {Neyman, Jerzy},
  journal = {Journal of the Royal Statistical Society},
  volume  = {97},
  number  = {4},
  pages   = {558--625},
  year    = {1934},
  doi     = {10.2307/2342192}
}

@inproceedings{loshchilov2017sgdr,
  title     = {{SGDR}: Stochastic Gradient Descent with Warm Restarts},
  author    = {Loshchilov, Ilya and Hutter, Frank},
  booktitle = {International Conference on Learning Representations},
  year      = {2017},
  url       = {https://openreview.net/forum?id=Skq89Scxx}
}

@article{chen2016checkpointing,
  title   = {Training deep nets with sublinear memory cost},
  author  = {Chen, Tianqi and Xu, Bing and Zhang, Chiyuan and Guestrin, Carlos},
  journal = {arXiv preprint arXiv:1604.06174},
  year    = {2016}
}

@inproceedings{hoffmann2022chinchilla,
  title     = {An empirical analysis of compute-optimal large language model training},
  author    = {Hoffmann, Jordan and Borgeaud, Sebastian and Mensch, Arthur and Buchatskaya, Elena and Cai, Trevor and Rutherford, Eliza and de las Casas, Diego and Hendricks, Lisa Anne and Welbl, Johannes and Clark, Aidan and Hennigan, Tom and Noland, Eric and Millican, Katherine and van den Driessche, George and Damoc, Bogdan and Guy, Aurelia and Osindero, Simon and Simonyan, Karen and Elsen, Erich and Vinyals, Oriol and Rae, Jack William and Sifre, Laurent},
  booktitle = {Advances in Neural Information Processing Systems},
  volume    = {35},
  pages     = {30016--30030},
  year      = {2022},
  url       = {https://openreview.net/forum?id=iBBcRUlOAPR}
}

@article{leung2019sucos,
  title   = {{SuCOS} is better than {RMSD} for evaluating fragment elaboration and docking poses},
  author  = {Leung, Susan H. and Bodkin, Michael and von Delft, Frank and Brennan, Paul and Morris, Garrett M.},
  journal = {ChemRxiv},
  year    = {2019},
  doi     = {10.26434/chemrxiv.8100203.v1}
}

@article{driggers2008macrocycles,
  title   = {The exploration of macrocycles for drug discovery---an underexploited structural class},
  author  = {Driggers, Edward M. and Hale, Stephen P. and Lee, Jinbo and Terrett, Nicholas K.},
  journal = {Nature Reviews Drug Discovery},
  volume  = {7},
  number  = {7},
  pages   = {608--624},
  year    = {2008},
  doi     = {10.1038/nrd2590}
}

@article{vinogradov2019macrocycles,
  title   = {Macrocyclic peptides as drug candidates: Recent progress and remaining challenges},
  author  = {Vinogradov, Alexander A. and Yin, Yizhen and Suga, Hiroaki},
  journal = {Journal of the American Chemical Society},
  volume  = {141},
  number  = {10},
  pages   = {4167--4181},
  year    = {2019},
  doi     = {10.1021/jacs.8b13178}
}

@article{lane2023alphafold,
  title   = {Protein structure prediction has reached the single-structure frontier},
  author  = {Lane, Thomas J.},
  journal = {Nature Methods},
  volume  = {20},
  number  = {2},
  pages   = {170--173},
  year    = {2023},
  doi     = {10.1038/s41592-022-01760-4}
}

@article{chakravarty2024alphafold3foldswitch,
  title   = {{AlphaFold} predictions of fold-switched conformations are driven by structure memorization},
  author  = {Chakravarty, Devlina and Schafer, Joseph W. and Chen, Ethan A. and Thole, Joseph F. and Ronish, Leslie A. and Lee, Myeongsang and Porter, Lauren L.},
  journal = {Nature Communications},
  volume  = {15},
  number  = {1},
  eid     = {7296},
  year    = {2024},
  doi     = {10.1038/s41467-024-51801-z}
}

@article{noe2019boltzmann,
  title   = {{Boltzmann} generators: Sampling equilibrium states of many-body systems with deep learning},
  author  = {No{\'e}, Frank and Olsson, Simon and K{\"o}hler, Jonas and Wu, Hao},
  journal = {Science},
  volume  = {365},
  number  = {6457},
  pages   = {eaaw1147},
  year    = {2019},
  doi     = {10.1126/science.aaw1147}
}

@inproceedings{jing2024alphaflow,
  title     = {{AlphaFold} Meets Flow Matching for Generating Protein Ensembles},
  author    = {Jing, Bowen and Berger, Bonnie and Jaakkola, Tommi},
  booktitle = {Proceedings of the 41st International Conference on Machine Learning},
  volume    = {235},
  pages     = {22277--22303},
  year      = {2024},
  url       = {https://openreview.net/forum?id=rs8Sh2UASt}
}

@article{lewis2025bioemu,
  title   = {Scalable emulation of protein equilibrium ensembles with generative deep learning},
  author  = {Lewis, Sarah and Hempel, Tim and Jim{\'e}nez-Luna, Jos{\'e} and Gastegger, Michael and Xie, Yu and Foong, Andrew Y. K. and Garc{\'\i}a Satorras, Victor and Abdin, Osama and Veeling, Bastiaan S. and Zaporozhets, Iryna and others},
  journal = {Science},
  volume  = {389},
  number  = {6761},
  pages   = {eadv9817},
  year    = {2025},
  doi     = {10.1126/science.adv9817}
}

@article{quistgaard2009ligands,
  title   = {Ligands bind to {Sortilin} in the tunnel of a ten-bladed {$\beta$}-propeller domain},
  author  = {Quistgaard, Esben M. and Madsen, Peder and Gr{\o}ftehauge, Morten K. and Nissen, Poul and Petersen, Claus M. and Thirup, S{\o}ren S.},
  journal = {Nature Structural \& Molecular Biology},
  volume  = {16},
  number  = {1},
  pages   = {96--98},
  year    = {2009},
  doi     = {10.1038/nsmb.1543}
}

@article{choi1996rapamycin,
  title   = {Structure of the {FKBP12}--rapamycin complex interacting with binding domain of human {FRAP}},
  author  = {Choi, Jungwon and Chen, Jie and Schreiber, Stuart L. and Clardy, Jon},
  journal = {Science},
  volume  = {273},
  number  = {5272},
  pages   = {239--242},
  year    = {1996},
  doi     = {10.1126/science.273.5272.239}
}

@article{li2024macrocyclic,
  title   = {Structure-based design of ``head-to-tail'' macrocyclic {PROTACs}},
  author  = {Li, Chungen and Chen, Yihan and Huang, Weixue and Qiu, Yudi and Huang, Shengjie and Zhou, Yang and Zhou, Fengtao and Xu, Jian and Ren, Xiaomei and Zhang, Jinwei and Wang, Zhen and Ding, Ming and Ding, Ke},
  journal = {JACS Au},
  volume  = {4},
  number  = {12},
  pages   = {4866--4882},
  year    = {2024},
  doi     = {10.1021/jacsau.4c00831}
}

@article{chen2014dithiol,
  title   = {Dithiol amino acids can structurally shape and enhance the ligand-binding properties of polypeptides},
  author  = {Chen, Shiyu and Gopalakrishnan, Ranganath and Schaer, Tifany and Marger, Fabrice and Hovius, Ruud and Bertrand, Daniel and Pojer, Florence and Heinis, Christian},
  journal = {Nature Chemistry},
  volume  = {6},
  number  = {11},
  pages   = {1009--1016},
  year    = {2014},
  doi     = {10.1038/nchem.2043}
}

@article{strizhak2020diarylethene,
  title   = {Diarylethene moiety as an enthalpy--entropy switch: photoisomerizable stapled peptides for modulating {p53/MDM2} interaction},
  author  = {Strizhak, Aleksandr V. and Babii, Oleg and Afonin, Sergii and Bakanovich, Iuliia and Pantelejevs, Teodors and Xu, Wenshu and Fowler, Elaine and Eapen, Rohan S. and Sharma, Krishna and Platonov, Maxim O. and Hurmach, Vasyl V. and Itzhaki, Laura S. and Hyv{\"o}nen, Marko and Ulrich, Anne S. and Spring, David R. and Komarov, Igor V.},
  journal = {Organic \& Biomolecular Chemistry},
  volume  = {18},
  number  = {28},
  pages   = {5359--5369},
  year    = {2020},
  doi     = {10.1039/D0OB00831A}
}

@article{demeule2021th1902,
  title   = {{TH1902}, a new docetaxel--peptide conjugate for the treatment of sortilin-positive triple-negative breast cancer},
  author  = {Demeule, Michel and Charfi, Cyndia and Currie, Jean-Christophe and Larocque, Alain and Zgheib, Alain and Kozelko, Sophie and B{\'e}liveau, Richard and Marsolais, Christian and Annabi, Borhane},
  journal = {Cancer Science},
  volume  = {112},
  number  = {10},
  pages   = {4317--4334},
  year    = {2021},
  doi     = {10.1111/cas.15086}
}

@article{fu2025tfr1,
  title   = {{TfR1}-binding peptide conjugation facilitates robust and specific {siRNA} delivery to the central nervous system},
  author  = {Fu, Tiancheng and Fan, Fushun and Lin, Yingying and Mo, Zhenxian and Zhou, Minhua and Ye, Xiaolan and Cai, Xiong and Zhang, Zaijun and Qian, Changgeng and Liu, Xinjian},
  journal = {Bioconjugate Chemistry},
  volume  = {36},
  number  = {7},
  pages   = {1377--1383},
  year    = {2025},
  doi     = {10.1021/acs.bioconjchem.5c00225}
}

@article{cheng2004transferrin,
  title   = {Structure of the human transferrin receptor--transferrin complex},
  author  = {Cheng, Yifan and Zak, Olga and Aisen, Philip and Harrison, Stephen C. and Walz, Thomas},
  journal = {Cell},
  volume  = {116},
  number  = {4},
  pages   = {565--576},
  year    = {2004},
  doi     = {10.1016/S0092-8674(04)00130-8}
}

@article{wu2011etoposide,
  title   = {Structural basis of type {II} topoisomerase inhibition by the anticancer drug etoposide},
  author  = {Wu, C. C. and Li, T. K. and Farh, L. and Lin, L. Y. and Lin, T. S. and Yu, Y. J. and Yen, T. J. and Chiang, C. W. and Chan, N. L.},
  journal = {Science},
  volume  = {333},
  number  = {6041},
  pages   = {459--462},
  year    = {2011},
  doi     = {10.1126/science.1204117}
}

@article{gelinas2014interleukin,
  title   = {Crystal structure of interleukin-6 in complex with a modified nucleic acid ligand},
  author  = {Gelinas, A. D. and Davies, D. R. and Edwards, T. E. and Rohloff, J. C. and Carter, J. D. and Zhang, C. and Gupta, S. and Ishikawa, Y. and Hirota, M. and Nakaishi, Y. and Jarvis, T. C. and Janjic, N.},
  journal = {Journal of Biological Chemistry},
  volume  = {289},
  number  = {12},
  pages   = {8720--8734},
  year    = {2014},
  doi     = {10.1074/jbc.M113.532697}
}

@article{canon2019kras,
  title   = {The clinical {KRAS(G12C)} inhibitor {AMG 510} drives anti-tumour immunity},
  author  = {Canon, J. and Rex, K. and Saiki, A. Y. and Mohr, C. and Cooke, K. and Bagal, D. and Gaida, K. and Holt, T. and Knutson, C. G. and Koppada, N. and Lanman, B. A. and Werner, J. and Rapaport, A. S. and San Miguel, T. and Ortiz, R. and Osgood, T. and Sun, J. R. and Zhu, X. and McCarter, J. D. and Volak, L. P. and Houk, B. E. and Fakih, M. G. and O'Neil, B. H. and Price, T. J. and Falchook, G. S. and Desai, J. and Kuo, J. and Govindan, R. and Hong, D. S. and Ouyang, W. and Henary, H. and Arvedson, T. and Cee, V. J. and Lipford, J. R.},
  journal = {Nature},
  volume  = {575},
  number  = {7781},
  pages   = {217--223},
  year    = {2019},
  doi     = {10.1038/s41586-019-1694-1}
}
